\documentclass[referee,sn-basic,Numbered]{sn-jnl}

\usepackage{graphicx}%
\usepackage{multirow}%
\usepackage{amsmath,amssymb,amsfonts}%
\usepackage{amsthm}%
\usepackage{mathrsfs}%
\usepackage[title]{appendix}%
\usepackage{xcolor}%
\usepackage{textcomp}%
\usepackage{manyfoot}%
\usepackage{booktabs}%
\usepackage{algorithm}%
\usepackage{algorithmicx}%
\usepackage{algpseudocode}%
\usepackage{listings}%
\usepackage{array}

\theoremstyle{thmstyleone}%
\theoremstyle{thmstyletwo}%

\theoremstyle{thmstylethree}%

\graphicspath{{figures/}}

\begin{document}

\title[Article Title]{Iris Texture Inpainting and Synthesis for the Design of 3D-printed Artificial Eyes}


\author*[1,2]{\fnm{Johann} \sur{Reinhard}}\email{johann.reinhard@igd.fraunhofer.de}
\author[1,2]{\fnm{Arjan} \sur{Kuijper}}\email{arjan.kuijper@igd.fraunhofer.de}



\affil*[1]{\orgname{Fraunhofer IGD}, \orgaddress{\street{Fraunhoferstr. 5}, \city{Darmstadt}, \postcode{64283}, \state{Hesse}, \country{Germany}}}
\affil[2]{\orgdiv{Computer Science}, \orgname{TU Darmstadt}, \orgaddress{\street{Karolinenpl. 5}, \city{Darmstadt}, \postcode{64289}, \state{Hesse}, \country{Germany}}}


\abstract{Millions of people worldwide have lost an eye and need a prosthesis to participate in society.
While the manufacturing of these prostheses is traditionally a manual process, automated digital production processes using additive manufacturing have recently emerged.
These processes require image data for the design of the prosthesis, in particular to create a perceptually matching iris.
These data can be incomplete, particularly due to occlusion of the eye, and may lack information about the iris topography or structure.
We present an approach to generate the missing iris color information using convolutional neural networks based on Partial Convolution.
Optimizations to the network architecture and loss function reduce the number of parameters from over 25 million to 612 thousand while improving the output quality, as measured by the Learned Perceptual Image Patch Similarity (LPIPS) and Fréchet inception distance (FID).
We also show that a similar network architecture with just 470 thousand parameters can be used to plausibly synthesize the iris topography from the color texture, despite a data set of just 429 samples that exhibits intrinsic alignment errors.
Our findings enable the creation of digital artificial eyes from partial data, making the process more robust and more comfortable for patients. They also allow ocularists to capture eyes with simpler imaging devices, making the overall process more accessible.}

\keywords{Inpainting, Texture Synthesis, Convolutional Networks, Ocular Prosthesis}



\maketitle

\newcommand{\TODO}{\textcolor{red}{\textbf{TODO }}}

\newcommand{\vct}[1]{\mathbf{#1}}

\newcommand{\norm}[2]{\left\| #1 \right\|_{#2}}
\newcommand{\conv}{\ast}
\newcommand{\Norm}[2]{{\left\lVert #1 \right\rVert}_{#2}}

\newcommand{\R}[1]{\mathbb{R}^{#1}}
\newcommand{\Z}[1]{\mathbb{Z}^{#1}}
\newcommand{\N}[1]{\mathbb{N}^{#1}}

\newcommand{\set}[1]{\mathcal{#1}}
\newcommand{\lst}[1]{\textbf{\mbox{#1}}}

\newcommand{\mathspace}[1]{\mathbf{\set{#1}}}

\newcommand{\Layer}[1]{\mathrm{#1}}

\newcommand{\Conv}[1]{\Layer{Conv}({#1})}
\newcommand{\ConvK}[2]{\Layer{Conv}_{#2}({#1})}
\newcommand{\ConvKF}[3]{\Layer{Conv}_{#2}^{#3}({#1})}
\newcommand{\ConvPW}[1]{\ConvK{#1}{1 \times 1}}
\newcommand{\ConvPWf}[2]{\ConvKF{#1}{1 \times 1}{#2}}
\newcommand{\ConvDW}[1]{\Layer{Conv}_{3\times3}({#1})}
\newcommand{\Cat}[1]{\mathrm{Cat}({#1})}
\newcommand{\Concat}[2]{{#1}||{#2}}
\newcommand{\ConcatTri}[3]{{#1}||{#2}||{#3}}

\newcommand{\AvgPool}[1]{\Layer{Pool}_\mathrm{Avg}({#1})}
\newcommand{\PoolAvg}[1]{\Layer{Pool}_\mathrm{Avg}({#1})}
\newcommand{\PoolAvgK}[2]{\Layer{Pool}_\mathrm{Avg}^{#2}({#1})}
\newcommand{\MaxPool}[1]{\Layer{Pool}_\mathrm{Max}({#1})}
\newcommand{\MaskedAvgPool}[2]{\Layer{MHP}_\mathrm{Avg}({#1},{#2})}

\newcommand{\PConv}[1]{\Layer{PConv}({#1})}
\newcommand{\PConvKF}[4]{\Layer{PConv}_{{#3}}^{{#4}}({#1}, {#2})}

\newcommand{\Sigmoid}[1]{\mathbf{\sigma}({#1})}
\newcommand{\Softmax}[1]{\sigma_\mathrm{sm}({#1})}
\newcommand{\FuseSigmoid}{\Layer{F}_\sigma}

\newcommand{\Up}[1]{\Layer{Up}({#1})}
\newcommand{\Resize}[2]{\Layer{R}_{#2}({#1})}
\newcommand{\SE}[1]{\Layer{SE}({#1})}
\newcommand{\Transpose}[1]{{#1}^\mathrm{T}}

\newcommand{\Model}[1]{\mathrm{#1}}

\newcommand{\DiscGlobal}{\Model{D}_\mathrm{G}}
\newcommand{\DiscLocal}{\Model{D}_\mathrm{L}}
\newcommand{\DiscDisp}{\Model{D}_\mathrm{D}}

\newcommand{\ModelED}[3]{$\Model{#1}_{{#2}|{#3}}$}

\newcommand{\Base}{$\Model{Base}$}
\newcommand{\BaseED}[2]{\ModelED{Base}{#1}{#2}}
\newcommand{\BaseA}{\ModelED{Base}{32}{64}}
\newcommand{\BaseB}{\ModelED{Base}{64}{128}}
\newcommand{\OursA}{Ours$_{32|64}$}
\newcommand{\OursB}{Ours$_{64|128}$}
\newcommand{\Ours}[2]{\ModelED{Ours}{#1}{#2}}

\newcommand{\Disp}{$\Model{Disp}$}
\newcommand{\DispA}{Disp$_{32|64}$}
\newcommand{\DispB}{Disp$_{64|128}$}

\newcommand{\Matrix}[1]{\mathbf{#1}}
\newcommand{\MatrixX}[2]{\Matrix{#1}_\mathrm{#2}}

\newcommand{\Texture}[1]{\Matrix{T}_\mathrm{#1}}
\newcommand{\TexColor}{\Texture{C}}
\newcommand{\TexDisp}{\Texture{D}}
\newcommand{\texOutput}{T_\mathrm{O}}

\newcommand{\X}[1]{\MatrixX{X}{#1}}
\newcommand{\Y}[1]{\MatrixX{Y}{#1}}
\newcommand{\Mask}[1]{\MatrixX{M}{#1}}
\newcommand{\MaskValid}{\Mask{V}}

\newcommand{\OutDisp}{\Matrix{H}}

\newcommand{\loss}{\mathcal{L}}
\newcommand{\LossL}{\mathcal{L}_1}
\newcommand{\LossHole}{\mathcal{L}_\mathrm{Hole}}
\newcommand{\LossValid}{\mathcal{L}_\mathrm{Valid}}
\newcommand{\LossSW}{\mathcal{L}_\mathrm{SW}}
\newcommand{\LossTV}{\mathcal{L}_\mathrm{TV}}
\newcommand{\LossPerc}{\mathcal{L}_\mathrm{Perceptual}}
\newcommand{\LossGram}{\mathcal{L}_\mathrm{Style}}
\newcommand{\LossGAN}{\mathcal{L}_\mathrm{GAN}}
\newcommand{\LossDisc}{\mathcal{L}_\mathrm{Disc}}
\newcommand{\LossDisp}{\mathcal{L}_\mathrm{Disp}}
\newcommand{\LossInpaint}{\mathcal{L}_\mathrm{Inpaint}}

\newcommand{\mm}{\,\mathrm{mm}}

\section{Introduction}
Technological advances increasingly enable the digital transformation and automation of traditional manufacturing workflows; for example, the design and manufacture of artificial eyes.
While humans have their experience and imagination to work with incomplete or missing data, machines oftentimes have very rigid requirements for input data and their quality.
In the case of the automatic design of artificial eyes, a partially occluded iris can render the data unsuitable for processing.
Thanks to advances in statistical machine learning, it has become easier to train models to generate missing data.
In this work, we present an approach utilizing efficient convolutional neural networks for inpainting of incomplete color data or synthesis of missing surface structures for use in a digital, automated design process of artificial eyes.


Eyes are the perceptually most dominant feature of a human face \cite{diego2020influence}.
The appearance of the iris is biologically determined by its color from the pigmentation and by its structure from the fibers forming features such as the crypts of Fuchs.
The iris is separated into an inner pupillary and outer ciliary region with the collarette, where the fibers and muscles overlap and the iris is thickest \cite{iovino2022imaging}, as the boundary. The limbus is the boundary region between the iris and the sclera, the white part of the eyeball.

Like any other part of the body, an eye can be damaged, and because of cancer it is sometimes necessary to enucleate (surgically remove) it. In such cases an artificial eye, or more generally, an ocular prosthesis is needed.
It is estimated that up to one in 1,000 people need an ocular prosthesis because of a missing or damaged eye \cite{pine2012biosocial}. An artificial eye is a shell-like prosthesis that sits in the eye socket, usually on top of an orbital implant \cite{rokohl2025prosthetic}; while it does not restore vision, it restores the appearance of the patient's face.
Like the natural eye, it has an iris and pupil replica, with a transparent cornea dome on top.
Traditionally these prostheses are manufactured manually by highly skilled and trained ocularists.

Advances in additive manufacturing, in particular the accurate replication of color and appearance using PolyJet multi-material 3D printers \cite{brunton2023cuttlefish, nindel2021gradient}, have opened new pathways for manufacturing prostheses such as artificial eyes \cite{groot2021three} or dental restorations \cite{simon2025color}.
An automated, digital workflow for the design and manufacture of ocular prostheses has been published and trialed \cite{reinhard2024}; it offers benefits for both the patients and the ocularists treating them, in particular time savings and consistent, repeatable output.

The automated digital design of bespoke ocular prostheses requires image data of the patient's iris to create a realistic appearance and matching color.
Acquisition and processing of the iris data pose domain-specific challenges, in addition to the required color characterization, that motivate this work.
Addressing these challenges makes the acquisition process more comfortable and robust, while simultaneously allowing to use data from a wider range of input devices. This makes the overall automated digital design process of prostheses more appealing and accessible.

\begin{figure}%
\includegraphics[width=\columnwidth]{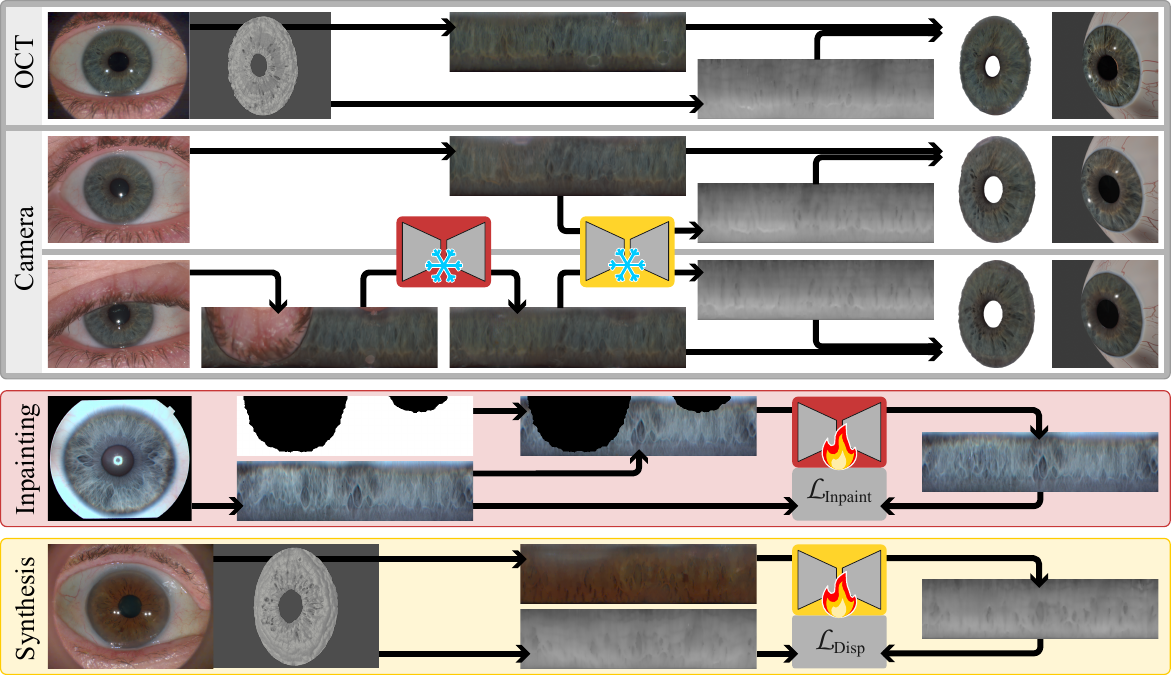}%
\caption{
Overview of the iris texture inpainting and synthesis approach.
Designing a realistic iris for a bespoke digital artificial eye requires color and surface topography data.
OCT devices with an integrated color camera can capture this information, which can be represented as texture maps (gray - top).
Other imaging devices capture only color images, we use a neural network (green) to synthesize a displacement map from the color texture to create a matching surface structure (gray - center).
The network is trained on pairs of iris images and geometries provided by the OCT device, comparing the predicted displacement map to the displacement map extracted from the mesh (green).
To process incomplete data, especially due to occlusion by the eyelids, we introduce a neural network (orange) to inpaint the missing area of the texture (gray - bottom).
We train the inpainting network using synthetic masks applied to the unwrapped iris texture (orange).
}%
\label{fig:overview}%
\end{figure}

When capturing images of the eye the iris is oftentimes affected by specular highlights or occlusion of the eyelids, since some patients, in particular elderly patients who are the main demographic, cannot open their eyes wide enough. Forcing the eyelids open during the image capture is both uncomfortable and can introduce other issues such as unwanted movement. In very rare cases, the iris might also be affected by holes or defects due to conditions such as a coloboma.
This necessitates a method to generate perceptually similar data for the occluded area, i.e. to predict the missing color information of the iris via inpainting.
The dense occlusion by the eyelids makes simple inter- or extrapolation infeasible since the center of the area covered by the eyelid is at the boundary and can be far away from visible iris information.

Unless complex imaging setups \cite{berard2014high} or specialized imaging devices, such as optical coherence tomography (OCT) devices \cite{hara2024casia2}, are used, only the color of the iris is captured, without information of the surface topography. Being able to replicate these structures instead of drawing on a flat iris disk is one advantage of the additive manufacturing process. This creates the need for a mechanism to synthesize such topography information from the color data.

Convolutional neural networks have been successfully used for inpainting tasks \cite{iizuka2017globally, liu2018, yu2018generative, yu2019free}. While such models have become more powerful for some time, these improvements oftentimes come at the cost of an increased demand of computational resources and longer training time. We want to limit the model size to reduce the computation costs and storage requirements for efficient integration into a containerized application without dedicated acceleration hardware.
Another challenge is that complex models often require large data sets to learn without overfitting, while our data sets consist of 840 and 429 examples, respectively.
Furthermore, the limited available data also contains several artifacts, that we do not want to replicate; for the color image data these are gaps, specular highlights, and eyelids and eyelashes. We propose data augmentations, modified loss functions, and a two-stage training process to reduce their impact.
Moreover, the surface geometry exhibits intrinsic alignment issues that make it poor ground-truth data, a perfect synthesis algorithm should generate a slightly different output that better aligns with the color data.

The main contributions in this work are:
\begin{itemize}
	\item A lightweight, optimized \textbf{iris texture inpainting} model that generates matching color information for occluded parts of a color texture (section \ref{sec:inpainting}). We use a mask generation that simulates occlusion by eyelids and propose several general and domain-specific improvements to an established approach.
	\item A \textbf{displacement map synthesis} model that generates the iris topography from a color texture to improve the appearance of a digital iris replica (section \ref{sec:displacement}). We demonstrate the feasibility of this approach despite intrinsic alignment issues of the training data.
\end{itemize}
Together, these methods form a processing pipeline that can be integrated into the automated design process of artificial eyes.

A prerequisite for these contributions is the preparation of the used data sets, for which we present our pipeline first (section \ref{sec:data}). To verify our findings and investigate another application of the inpainting network, we test a inpainting based super-resolution approach as a form of lossy compression to protect biometric data (section \ref{sec:excursion}).	

\section{Related work}

While digital models of eyes are a novel concept for the design of ocular prostheses, creating realistic digital models of eyes has been an area of research in the domain of animation \cite{berard2016lightweight,schwartz2020eyes}.
Within this use case issues like iris occlusion are commonly dealt with by capturing more data, for example using several gaze directions, and do not consider the question of synthesizing the iris structure.
One notable related work concerns the inpainting of eyes in photos of faces for image retouching \cite{dolhansky2018eye}, however it does not guarantee color or appearance consistency and does not consider the iris structure.

\paragraph{Image inpainting}
Image inpainting, filling regions in pictures without or with undesired content, has been a research topic of digital image processing for decades. Historically inpainting algorithms were neighborhood- or exemplar-based approaches \cite{telea2004image, criminisi2004region}. 
With the advent of convolutional neural networks (CNNs), originating from the area of image classification, their application to image inpainting and synthesis have attracted substantial interest. CNN-based approaches have the advantage that they can generate features that are not present in the image and are able to deal with images where a large fraction is missing.

Such networks commonly employ encoder-decoder architectures \cite{iizuka2017globally,liu2018,yu2018generative} that encode an image to a latent space representation and decode it again into an image, a design also referred to as an autoencoder. An extension of this is the idea of the variational autoencoder (VAE) \cite{kingma2013auto}, which introduce randomness to map images to distributions instead of points in the latent space and have also been used for inpainting \cite{peng2021generating}.

Early CNN-based inpainting approaches use standard convolution or dilated convolution \cite{iizuka2017globally} for the encoding and decoding of the latent features.
To propagate the mask, indicating the missing pixels, various improvements in the encoder convolution mechanism have been proposed.
Partial convolutions \cite{liu2018} consider and update the binary mask by weighting the convolution.
Gated Convolutions \cite{yu2019free} replace the hard binary mask with a learnable soft mask at the expense of additional parameters, which have been reduced by Lightweight Gated Convolutions \cite{yi2020contextual}.
Another approach replaces the convolution with mask-aware pixel-shuffle downsampling \cite{chen2024hint}.

Improvements to the network architecture have been a two-stage inpainting process \cite{yu2018generative}, where a coarse model first fills the holes and a fine model adds details.
Other approaches \cite{liu2018} proposed an architecture inspired by U-Net \cite{ronneberger2015u} and introduced skip links between encoders and decoders, to allow the decoders to utilize corresponding features of the input.

The use of contextual attention mechanisms \cite{yu2018generative, yu2019free} has been proposed to match features at distant spatial locations. These can also be implemented in the skip links or on residuals of a high-resolution input image, to add details to a low-resolution inpainting of the image \cite{yi2020contextual}.

Training of inpainting networks usually involves masking an image to compare the inpainted output with the original (unmasked) image.
Since it is oftentimes impossible, nor necessarily required or desired, to create a pixel-perfect replication of the missing area, standard metrics like the L1 and L2 norm are insufficient for the training.
One common approach is to use generative adversarial networks (GANs) with a dedicated discriminator network, trained in parallel, and an adversarial loss.
Proposed solutions employ global and local discriminators \cite{iizuka2017globally}, W-GAN \cite{yu2018generative,yi2020contextual}, or spectral normalized GANs (SN-GAN) \cite{yu2019free} to guide the generator network towards plausible results. Balancing the networks and losses can be difficult and makes training GANs challenging.
Inspired by the area of style transfer, where one image is altered to match the style of another but to keep its content, the use of perceptual and style loss terms has been proposed \cite{liu2018}, using pretrained image classification networks to compare extracted features.


Further improvements have come at an increased computational and memory cost, for example an iterative or multi-stage partial convolution inpainting process \cite{li2024multi}, using 275.4 million parameters and requiring a long training time, or a transformer-based approach \cite{chen2024hint} with 139 million parameters.
More recently generative models based on diffusion models \cite{dhariwal2021diffusion} have led to significant improvements of image synthesis at the cost of using almost a billion parameters. Denoising Diffusion GANs (DD-GANs) \cite{xiao2021tackling} attempt to solve the shortcomings of each, by improving the denoise sampling. Patch based approaches have been proposed to perform stable diffusion inpainting on high-resolution images \cite{zhang2025ultra}.

\paragraph{Displacement texture synthesis}

Texture synthesis is a special case of image synthesis, i.e. the generation of a novel image, with textures or maps representing properties of the surface of a 3D object.
CNNs have been employed for the task of texture synthesis, for example to create perceptually similar textures based on one example \cite{gatys2015texture} or to generate Spatially Varying Bidirectional Reflectance Distribution Function (SVBRDF) maps from an image \cite{aittala2016reflectance}. It has been shown that the Sliced Wasserstein Distance can be utilized as an effective loss function \cite{heitz2021sliced} for texture synthesis.
CNNs and GANs have also been proposed for other image-to-image conversions \cite{isola2017image}, to convert for example satellite images to cartographic maps.
More recently diffusion models have been proposed for material generation \cite{vecchio2024matfuse} for physically based rendering, allowing to inpaint SVBRDF textures and to generate SVBRDF textures from text prompts, and for vector displacement map synthesis from images \cite{yang2025genvdm}.

A displacement or height map encodes the spatial displacement of the surface along the normal at a given point. They are commonly used to add fine geometric details to a 3D mesh representation, since they are more storage-efficient compared to a high-resolution mesh.
One example of using a CNN for the synthesis of displacement maps from images is a model for facial expression capture \cite{feng2021learning}, which uses a ResNet-50 network as the encoder; the training uses features of pretrained models to compute the loss terms instead of a GAN approach with adversarial term. One notable requirement for the input images is that the face images may not contain shadows or reflections, as such color variations affect the output.

\paragraph{Use of neural networks in ophthalmology}

The recent developments in the area of generative models have also resulted in a few applications in the field of ophthalmology. Most of these are in the area of image classification or diagnosis \cite{anton2022comprehensive,goodman2024utility}.
One such is to use a diffusion model for inpainting of gray-scale near-infrared (NIR) iris images \cite{li2024i3fdm}; as typical for diffusion models, the data set and model are quite large and their training and use computationally expensive.
Other use cases are the creation of synthetic data sets, such as the synthesis of images for the iris recognition of infants \cite{bhuiyan2025iris} or to create synthetic AS-OCT cornea images \cite{ersari2025denoising}.

\section{Data sets and preparation}
\label{sec:data}

\begin{figure}%
\setlength\tabcolsep{0.2em}
\begin{tabular}{c c c c c}
\includegraphics[width=0.18\columnwidth]{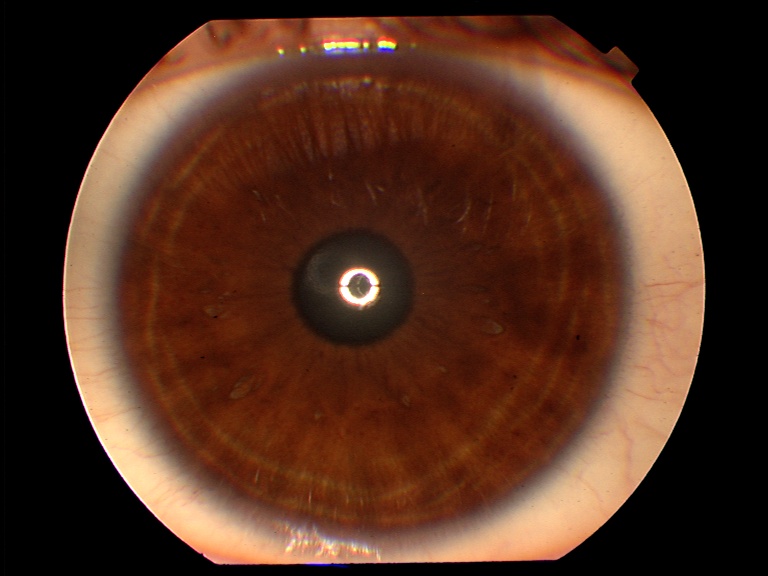} &
\includegraphics[width=0.18\columnwidth]{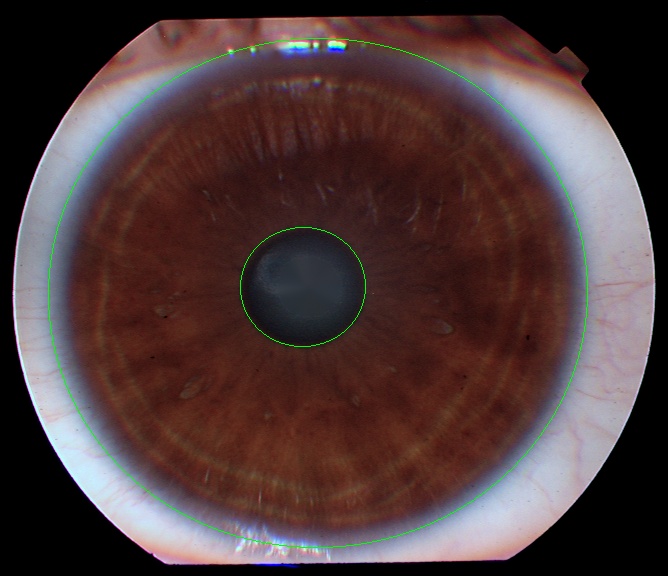} &
\includegraphics[width=0.56\columnwidth]{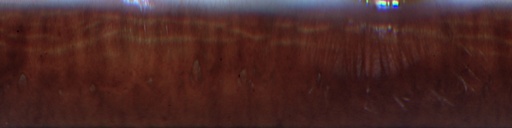} \\
\includegraphics[width=0.18\columnwidth]{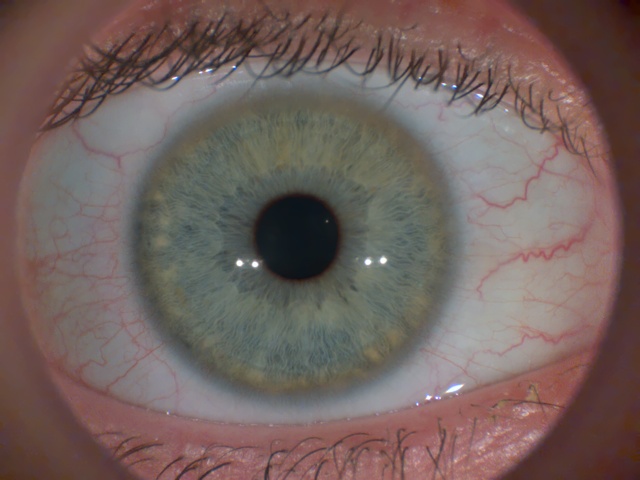} &
\includegraphics[width=0.18\columnwidth]{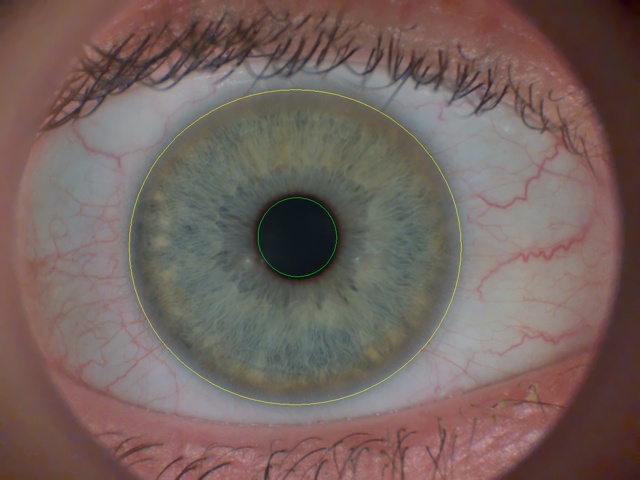} &
\includegraphics[width=0.56\columnwidth]{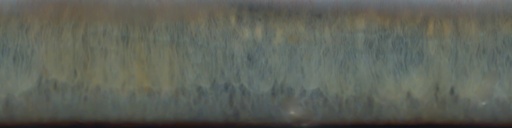} \\
\includegraphics[width=0.18\columnwidth]{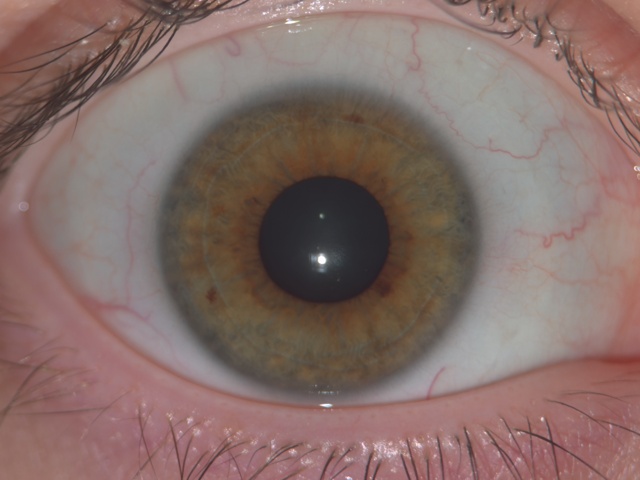} &
\includegraphics[width=0.18\columnwidth]{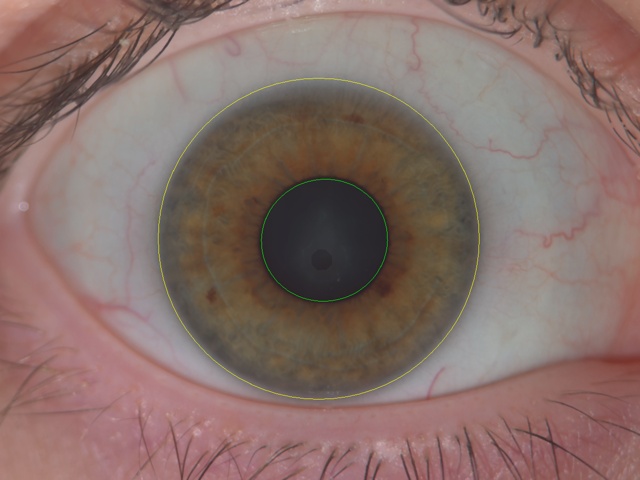} &
\includegraphics[width=0.56\columnwidth]{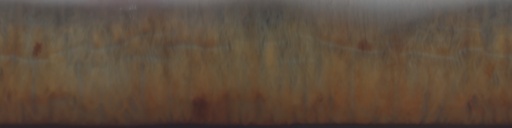} \\
\end{tabular}

\caption{Exemplary samples of the different data sets in the left column, with the segmented color image in the center and the resulting unwrapped or normalized texture in the right column.}%
\label{fig:input_data}%
\end{figure}

Most available iris image data sets were collected for the purpose of iris recognition or gaze determination; therefore, they often consist of gray-scale or near-infrared (NIR) images, have a low resolution, or contain severe reflections or occlusions, making them unsuitable for our task.
We use three different data sets of mostly unoccluded iris color images with straight gaze.

\begin{itemize}
\item The publicly available \textbf{UPOL} \cite{UPOL} iris color image data set with 384 iris images of 64 individuals (6 images per person, 3 left and 3 right eye).
\item A partly proprietary \textbf{OCT} data set consisting of a color image and corresponding iris geometry captured with an OCT device, with 429 iris images and geometries of 334 individuals (either left or right eye for 295 individuals, up to 2 samples per eye and person for the others).
\item And a small \textbf{Custom} data set of 27 iris color images of 27 individuals (only right eye) captured with a simple, smartphone-based imaging setup.
\end{itemize}

Age, gender, and ethnicity were not recorded for any of these data sets. While age and gender do have some effect on the iris features, the color is predominantly determined by the genotype associated with ethnicity \cite{martinez2013gender}. This can create an unknown bias in the distribution.
However, given that the true global distribution is unknown, and may change over time, we accept this potential bias, since it does not fundamentally affect the viability of our approach. As evident from the examples in Fig. \ref{fig:input_data} our combined data set contains examples of each of the main iris color groups blue/gray, green/hazel, and brown/black.

We must prepare the data sets before we can use them for the training. Since the correct iris color is essential for an ocular prosthesis the images of the data sets are color characterized if possible, or otherwise approximately color corrected to a common lighting condition. We want to represent the iris data in an unwrapped or normalized texture, invariant to the iris and pupil shape and size. For this we need to segment the images, to make this segmentation more robust we detect and remove specular highlights. Likewise we need to convert the mesh representing the surface topography into a displacement map that corresponds to the color texture.

\subsection{Data preparation}

The preparation of the color images consists of three steps that slightly vary for each data set. First, we perform a color characterization or an approximate color correction and flip all images of left eyes to be right eyes. Second, we segment the color image to determine the iris boundaries, both the limbus and to the pupil. Third, we unwrap or normalize the iris to a rectangular texture. Example images for each data set and their resulting texture are shown in Figure \ref{fig:input_data}.

\paragraph{UPOL}

These color images were captured with a DXC-950P 3CCD camera (Sony Group Corporation, Tokyo, Japan) connected to a TRC-50IA optical device (Topcon Corporation, Tokyo, Japan) at a resolution of $768 \times 576$ pixels. We estimate that the halogen bulb in the ring light of this optical device has a color temperature of around 3000 K and convert the images to a color temperature of 5000 K, to approximate the D50 lighting conditions of the other data sets.

\paragraph{OCT}

Raw color images were captured using the RGB color camera integrated in the CASIA2 \cite{hara2024casia2} swept-source AS-OCT device (Tomey, Nagoya, Japan) under controlled D50 lighting conditions with two integrated LEDs. Each image has a resolution of $1280 \times 960$ pixels, the raw image processing and color characterization is described in \cite{reinhard2024}.

This data set additionally contains high-resolution (around 330,000 vertices) triangle mesh representations of both the cornea and iris surface for each sample, computed by the OCT software from the B-scans.

\paragraph{Custom}

Raw color images were captured using a custom imaging device that uses an iPhone 16 Pro (Apple Inc., Cupertino, USA) under controlled D50 lighting conditions (single LED) and color characterized similar to \cite{reinhard2024}. The images were automatically cropped around the eye with a resolution $2334 \times 1751$ pixels to match the physical size of the OCT data set images, then downsampled to the same $1280 \times 960$ pixels resolution for subsequent processing.

\subsection{Image preprocessing and segmentation}
For each color image we compute a mask to detect oversaturation and specular highlights by thresholding the pixels with the maximal bit depth. To reduce their impact on the subsequent segmentation, we apply a simple neighborhood inpainting \cite{telea2004image} to remove them.

Since iris detection and segmentation are not the focus of our work, and several algorithms have been published and compared \cite{sumi2024comprehensive}, we only provide a brief description of our approach.
Note that the limbus, the transition area of the iris to the sclera, is not a hard boundary and can be further blurred by conditions like arcus senilis and other lipid depositions. This can lead to small deviations in the iris segmentation.

\paragraph{Iris boundary detection}

For the segmentation we use the red channel of the color image, this removes veins on the sclera and provides a high contrast between the sclera, pupil and iris. To detect the limbus we apply Canny edge detection \cite{canny2009computational} on a downsampled image, and fit an ellipse using the RANSAC \cite{fischler1981random} algorithm. For the pupil, the lower contrast and iris pattern from fibers and freckles can lead to spurious edge detection results. Therefore we normalize the image using the mean and standard deviation, compute a circular mask using template matching, and use this to filter edges extracted via Canny edge detection (to select edges at the pupil border) to which we fit an ellipse via RANSAC.

\paragraph{Cornea mesh-based eyelid segmentation}

In addition to the color image the OCT data set contains the iris and cornea geometry, which are also affected by the occlusion by the eyelids and eyelashes.
A practical use of the cornea geometry to detect this occlusion as part of the segmentation, is to render a depth map, which can be processed with two ways.
A gradient based approach that computes the collinearity of the gradient of the depth map with the direction to the image center, gradients directed towards the image center indicate eyelids or eyelashes.
One can also perform an (iterative) least-squares fit of a sphere to the depth map, with points far enough outside the sphere indicating eyelids or eyelashes.
We combine the output of both approaches to a single probability map that is thresholded to label the occluded area.

A limitation is that the color image and mesh data do not perfectly align, spatially and also temporally. Nevertheless, the result can be used to guide following segmentation steps of the color image to estimate the occlusion of the iris.

\subsection{Texture unwrapping}

Instead of directly inpainting the iris in the color image we use an unwrapped or normalized texture representation, which is a convenient representation for use in the 3D design of a prosthesis model \cite{reinhard2024} as well as for iris recognition \cite{daugman1993high}.
One benefit of this representation is that it is independent of the iris size and approximately invariant to the pupil dilation \cite{tomeo2015biomechanical}, the boundary of a larger or smaller pupil maps to the same position, however the visible structure of the iris can slightly change with the contraction.

We unwrap the iris color textures $\TexColor$ from the color images using the computed iris and pupil ellipses, by tracing rays at equally distributed angles from the pupil center and computing the intersection with the iris and pupil ellipses for each. This ensures that the fibers of the iris are represented as vertical lines in the normalized texture.
We use 1024 rays and sample each at 256 equidistant positions between the pupil and iris ellipses, we downsample the resulting texture from $1024 \times 256$ to $512 \times 128$ pixels.
Note that the typical resolution of PolyJet 3D printers, such as the Stratasys J8 series, is about 600 to 1800 dpi, with a voxel size of 42 to 18 \textmu m. For the average iris diameter of 12 mm \cite{iovino2022imaging} a pixel at the chosen resolution corresponds to at most 47 \textmu m, which is sufficient since the colors are reproduced using halftoning.

The textures can include specular highlights or invalid areas outside of the image frame, a corresponding mask texture $\MaskValid$ indicates the associated pixels.
We use Telea \cite{telea2004image} inpainting to close gaps between the unwrapped iris and the texture boundary of $\TexColor$.

\subsection{Displacement map extraction}
\label{sec:displacement_data}
The data provided by the OCT device includes a corresponding iris geometry mesh, which can also contain artifacts and has intrinsic limitations that we further discuss in section \ref{sec:displacement}.
For the displacement map synthesis we need to convert the mesh to a depth map $\TexDisp$ corresponding to the color texture $\TexColor$. We first estimate the iris and pupil boundary, to exclude artifacts on the pupil boundary during the pupil ellipse estimation we perform a two-stage extraction: First we iteratively prune the extracted inner boundary vertices of the mesh, fitting a circle and discarding vertices too far outside, then find the best ellipse for a 2D-projection of the remaining vertices via RANSAC.
Using the estimated iris and pupil radii and centers we transform the x and y components of the vertices from Cartesian to cylindrical coordinates, which we then use to render the vertices' z-value to a floating-point displacement texture $\TexDisp$ of size $1024 \times 256$ pixels.

Like $\TexColor$, $\TexDisp$ can contain gaps, especially at the texture boundary, which we fill with Telea inpainting \cite{telea2004image}.
To compensate for artifacts within the iris mesh we use median filtering on the displacement texture. A common artifact results from the radial scan technique of the OCT device, where the imaging plane is rotated to scan the entire iris and occasionally an offset is present for one or more scan lines. In the unwrapped texture these create vertical line artifacts that we detect via comparison to local and global thresholds and correct by moving them close to the average of neighboring pixels.

For each texture we subtract the mean, such that $\TexDisp$ contains the distance deviations from the mean in millimeters. We clip the distances to $[-1,1]$ before downsampling the texture to $512 \times 128$ pixels.
Using the extracted displacement map we calculate the displacement range for each of the 429 samples, which we define as the difference between the $99^\mathrm{th}$ and $1^\mathrm{st}$ percentiles of the displacement map's values (to account for outliers). Statistical evaluation of the data set shows a median range of $0.767 \mm$, with percentiles $1^\mathrm{st} = 0.386 \mm$, $10^\mathrm{th} = 0.492 \mm$, $90^\mathrm{th} = 1.101 \mm$, and $99^\mathrm{th} = 1.331 \mm$.

\section{Iris color texture inpainting}
\label{sec:inpainting}

When imaging the eye the iris information can be incomplete, in particular due to occlusion by the eyelids.
This occlusion can be quite extensive, within the unwrapped iris texture representation it can create large, continuous holes. These holes lie at the image border and can in extreme cases cover the entire texture height.

We want to fill such areas in the unwrapped iris color textures via inpainting, our approach is based on the Partial Convolution inpainting method \cite{liu2018}, with the network and loss optimized for our use case. Aiming to make the model lightweight we propose several general and domain-specific changes, Table \ref{table:inpainting_results} presents the evolution of the performance and parameters.

\subsection{Network architecture}
\label{sec:inpainting_architecture}

\begin{figure}%
\includegraphics[width=\columnwidth]{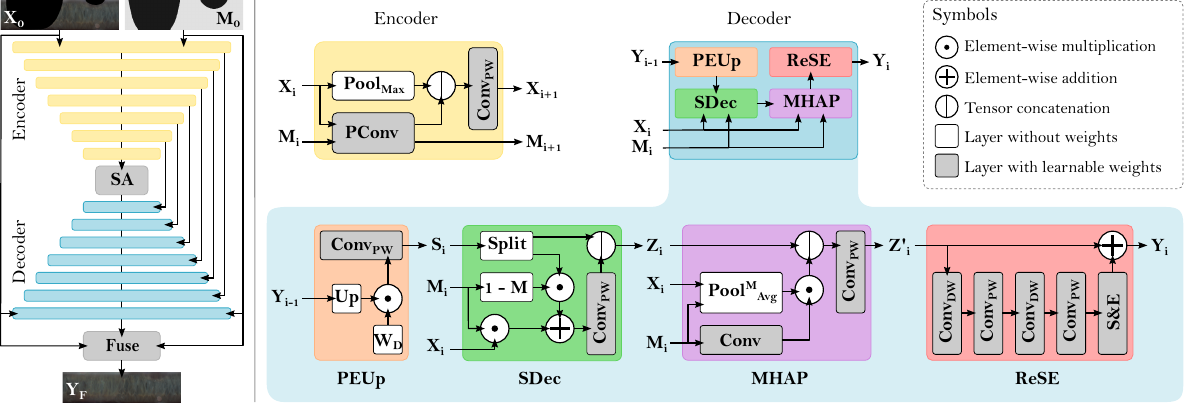}%
\caption{Diagram of the general network architecture of our inpainting network (left) and components of the encoder and decoder blocks, which are described in section \ref{sec:inpainting_architecture}. Starting with the initial texture $\X{0}$ and mask $\Mask{0}$ the encoder computes $\X{i+1}$ and $\Mask{i+1}$ from $\X{i}$ and $\Mask{i}$, while the decoder computes $\Y{i}$ from $\Y{i+1}$, $\X{i}$, and $\Mask{i}$ via various intermediate outputs from four sub-modules. $\Layer{Conv}_\mathrm{PW}$ point-wise, $\Layer{Conv}_\mathrm{DW}$ depth-wise, $\Layer{PConv}$ partial, and $\Layer{Conv}$ default convolution; $\MatrixX{W}{D}$ are trainable weights.}%
\label{fig:layers}%
\end{figure}

Our network architecture is derived from the Partial Convolution \cite{liu2018} network, a U-Net \cite{ronneberger2015u} based convolutional network using partial convolutions to iteratively propagate information into hole regions during the encoding, with seven encoder and decoder blocks with skip connections.
While it has been remarked that skip links do not provide information for the inner regions of large holes \cite{yu2019free} we keep them since they allow us to combine synthesized with real data.

We use the following notations: An encoding layer with inputs $\X{i}$ and $\Mask{i}$ creates $\X{i+1}$ and $\Mask{i+1}$, with the initial binary mask $\Mask{0}$ (0's for holes, 1's otherwise) and $\X{0} = \TexColor \odot \Mask{0}$. A decoding layer with inputs $\Y{i+1}$, $\X{i}$, and $\Mask{i}$ computes $\Y{i}$.
We denote $\ConvKF{\Matrix{A}}{k}{f} \mapsto \R{f \times h' \times w'}, \Matrix{A} \in \R{c \times h \times w}, k \in \N{2}, f \in \N{}$ the convolution of a tensor $\Matrix{A}$ with a kernel size of $k$ and number of filters $f$ (omitted if $f=c$), likewise $\Layer{PConv}_{k}^{f}(\Matrix{A}, \Matrix{B})$ the partial convolution with the binary mask $\Matrix{B} \in [0,1]^{1 \times h \times w}$ as per \cite{liu2018}.
We call $\ConvPWf{\Matrix{A}}{f}$ a point-wise convolution, if $k < c$ it is also referred to as a bottleneck or compression \cite{huang2017densely}.
$\Concat{\Matrix{X}}{\Matrix{Y}} \mapsto \R{(c + c) \times h \times w}$ denotes the concatenation of two tensors, $\Matrix{A} \odot \Matrix{B}$ denotes the Hadamard product (element-wise multiplication of two tensors).
Mathematical expressions follow the broadcasting convention, e.g. the element wise multiplication of tensors $\Matrix{A} \odot \Matrix{B} = \Matrix{C}$, with $\Matrix{A}, \Matrix{C} \in \R{c \times h \times w}$ and $\Matrix{B} \in \R{c \times 1 \times w}$, computes elements $c_{x,y,z} = a_{x,y,z} \cdot b_{x,1,z}$.

We modify the Partial Convolution network in several aspects: Aside from basic adjustments with circular padding and a reduced number of filters, we add a self-attention layer between encoder and decoder, and a fuse layer after the decoder. We furthermore propose a modification to the encoder and a complete redesign of the decoder, where we also introduce two domain-specific modifications, a position aware weighting and horizontal masked pooling. Fig. \ref{fig:layers} provides an overview of how the resulting components are linked together. We also refer to the published source code for additional implementation details.

\paragraph{Base model}
Since the iris texture wraps along the shorter side we introduce a horizontal wrap padding scheme for the encoder and decoder convolutions that first applies circular padding in the x-direction and then zero pads in the y-direction, we denote this as the \Base{} model.

To reduce the model's parameters, and thus the computation and storage requirements, we reduce the number of channels or filters $f_i$ in the encoders and decoders.
While an iris can vary significantly in terms of fine details the general types of irides are limited, this motivates us to keep the number of features constant instead of increasing them for deeper layers.
A short evaluation with different numbers of filters showed that selecting a higher number filters for the decoder than for the encoder makes the network more efficient relative to the number of parameters.
We chose a 1 to 2 ratio of encoding to decoding filters and selected two variants of the network, with 32 and 64, and 64 and 128 filters respectively, which we denote \BaseA{} and \BaseB{}.

\paragraph{Self Attention}
Due to the anisotropic input each feature of $\X{N}$ of the final encoder only covers a part of the input. To collect and distribute the information encoded in the latent representation at the midpoint of our U-Net, we add a self-attention mechanism between the last encoder and first decoder, similar to \cite{fu2019dual}. Formally

\begin{equation*}
\X{N}' = \X{N} + \gamma \Softmax{\ConvPWf{\X{N}}{C / 2} \Transpose{\ConvPWf{\X{N}}{C / 2}}} \ConvPWf{\X{N}}{C}
\end{equation*}

where $\Softmax{X}$ is the softmax function and $\gamma$ a learnable factor; since by design $\X{N} \in \R{C \times 1 \times 4}$ we can treat the output of $\ConvPW{\X{N}}$ as a 2-dimensional matrix to perform the matrix multiplications.

\paragraph{Fuse layer}
We add a fuse layer at the end of the network that uses the input image $\X{0}$, input mask $\Mask{0}$, and output image $\Y{0}$ to compute a fused output image $\MatrixX{Y}{F}$ from 

\begin{eqnarray*}
\MatrixX{Y}{F} = \Matrix{F} \odot \X{0} + (\Matrix{1} - \Matrix{F}) \odot \ConvPWf{\Matrix{G} \odot \Matrix{H}}{3}
\\
\mathrm{with} \quad \Matrix{F} = \Sigmoid{\ConvKF{\Mask{0}}{k \times k}{1}} ,\quad \Matrix{G} = \Sigmoid{\ConvPWf{\ConvKF{\Mask{0}}{k \times k}{2f}}{2f}}
\\
\mathrm{and} \quad \Matrix{H} = \Concat{\ConvKF{\Y{0}}{k \times k}{f}}{\PConvKF{\X{0}}{\Mask{0}}{k \times k}{f}}
\end{eqnarray*}

where $\Sigmoid{X}$ is the element wise sigmoid function. $\Matrix{F}$ allows the network to pass through the valid parts of $\X{0}$ using a learnable kernel. The terms $\Matrix{G}$ and $\Matrix{H}$ are designed to learn a function that creates a smooth transition between the inpainted and valid data, again utilizing the Partial Convolution mechanism. Here we use $k = 7$ and $f = 12$.

\paragraph{Encoder with Max Pooling}
We extend the encoder with a pooling mechanism that concatenates the output of the partial convolution with the output of a Max Pooling layer, with the same kernel size and stride.
A point-wise convolution reduces the number of features back to $c_\mathrm{i+1}$.
\begin{equation*}
\X{i+1}' = \ConvPWf{\Concat{\PConv{\X{i}, \Mask{i}, b, f_{i+1}}}{\MaxPool{\X{i}, b}}}{f_{i+1}}
\end{equation*}

The intuition is that a single convolution cannot directly extract the maximal value, which might nevertheless provide additional information. By setting all masked pixels in the input image $\X{0}$ to $0$ the Max Pooling layer does not, unlike the (partial) convolution layer, require any masking but propagates the values naturally.

\paragraph{Split Cat Residual Decoder (SDec \& ReSE)}
We design a new decoder based on the observation that the concatenation of the Partial Convolution network's decoder, i.e. $\Concat{\X{i}}{\Up{\Y{i+1}}}$ for the computation of $\Y{i}$, combines the tensors such that the result contains empty entries from the holes in $\X{i}$ and the synthesized entries of $\Y{i+1}$ where ground truth features are available.
Our decoder should use data from the generated $\Y{i+1}$ in the hole region, but data from the original $\X{i}$ elsewhere.
This can be simply achieved with $\Y{i} = \X{i} \odot \Mask{i} + \Up{\Y{i+1}} \odot (1 - \Mask{i})$.
However, our experiments have shown, that this simple approach does not produce better results, the network still needs a way to pass generated data from the deeper layers outside the hole region. Our proposed approach is to split the tensor, combine one part with $\X{i}$ using $\Mask{i}$, and concatenate the result again.
Formally, given the tensors $\MatrixX{S}{i}^1 \in \R{(c-s) \times h \times w}$ and $\MatrixX{S}{i}^2 \in \R{s \times h \times w}$ obtained by splitting $\MatrixX{S}{i} = \Conv{\Up{\Y{i+1}}}$ we compute
\begin{equation*}
Z_i = \Conv{\Concat{\MatrixX{S}{i}^1}{\Conv{\X{i} \odot \Mask{i} + 	\MatrixX{S}{i}^2 \odot (1 - \Mask{i})}}}
\end{equation*}

Inspired by ResNet \cite{he2016deep} and subsequent works we also employ residual layers in the decoder, which allow to train deeper networks without suffering from vanishing gradients.
Our residual module builds upon a MBConv derived module \cite{sandler2018mobilenetv2, lyu2019factorizing}, with two alternating depth-wise and point-wise convolutions followed by a Squeeze-and-Excitation \cite{hu2018squeeze} with reduction 4.
Formally
\begin{equation*}
\Y{i} = \MatrixX{Z}{i} + \SE{\ConvPW{\ConvDW{\ConvPW{\ConvDW{\MatrixX{Z}{i}}}}}}
\end{equation*}

We again use the circular padding scheme for all convolutions.

\paragraph{Positional Excitation in the Decoder (PEUp)}

We wish to exploit the domain-specific circumstance that structures and patterns within the unwrapped iris texture have a spatial correlation with respect to the position in $y$, e.g. that the collarette is roughly at the same horizontal line within the same texture.
For each decoding layer we introduce a set of weights $\MatrixX{W}{D} \in \R{c_{i} \times h_{i} \times 1}$, which are applied to excite features depending on their position in $y$.
We apply this immediately after a nearest-neighbor upsampling, such that the intermediate $\MatrixX{S}{i}$ becomes
\begin{equation*}
\MatrixX{S}{i} = \Conv{\Up{\Y{i+1}} \odot \MatrixX{W}{D}}
\end{equation*}

\paragraph{Masked Horizontal Average Pooling (MHAP)}
In another domain-specific change we further exploit this spatial correlation by accumulating and propagating features in the horizontal direction, using only information outside the holes.
We define a masked horizontal average pooling layer
\begin{eqnarray*}
\MaskedAvgPool{\Matrix{X}}{\Matrix{M}} = \Matrix{P} \qquad \Matrix{P} \in \R{c \times h \times w}
\\
p_{z,y,x} = \Sigma_{j\in[1,w]}{(x_{z,y,j} \cdot m_{y,j})} / (\epsilon + \Sigma_{j\in[1,w]}{m_{y,j}})
\end{eqnarray*}
that computes a weighted average for the unmasked values.

For each decoding layer we concatenate the intermediate $\MatrixX{Z}{i}$ with the average pooled skip link input $\X{i}$, weight the features with the mask value, and reduce the number of features to $c_i$ again using a point-wise convolution:
\begin{equation*}
\MatrixX{Z}{i}' = \ConvPW{(\Concat{\MatrixX{Z}{i}}{\MaskedAvgPool{\X{i}}{\Mask{i}}}) \odot \Conv{\Mask{i}}}
\end{equation*}

%

\subsection{Loss}
In addition to modifications to the network we also propose to three modifications to the loss function. We use an additional mask $\MaskValid$ to reduce the impact of undesired features in the ground truth, utilize the Sliced Wasserstein style loss instead of a Gram matrix based style loss, and introduce a GAN loss term.

Let $\loss$ be the loss function as defined in \cite{liu2018} with the following terms and weights

\begin{equation}
\loss = 6 \LossHole + \LossValid + 0.05 \LossPerc + 120 \LossGram + 0.1 \LossTV
\label{eq:lossOriginal}
\end{equation}

with a slightly modified total variation loss $\LossTV$ that is weighted by the area of the hole instead of the whole picture
\begin{equation*}
\LossTV(\Matrix{I}, \Mask{}) = (\sum{\Norm{(i_{y,x} - i_{y,x+1}) m_{y,x}}{1}} + \sum{\norm{(i_{y,x} - i_{y+1,x})m_{y,x}}{1}} / (\sum{\Mask{}})
\label{eq:loss_tv}
\end{equation*}

\paragraph{Masked losses}
Our ground truth data contains artifacts, such as holes, specular highlights or eyelids, which are marked in the binary mask texture $\MaskValid$. Our inpainting model should not learn to replicate them and they should consequently be ignored in the loss. For this we alter the $L_1$ loss terms to
\begin{equation}
	\LossHole' = \frac{1}{N_T} \norm{(\Matrix{1} - \Mask{0}) \odot \Matrix{D}}{1}, \LossValid' = \frac{1}{N_T} \norm{\Mask{0} \odot \Matrix{D}}{1}
\end{equation}
with $\Matrix{D} = \MaskValid \odot (\Y{0} - \TexColor)$ the masked difference between the output and the ground truth, and $N_T$ the number of pixels in $\TexColor$. We do not use $\sum{\MaskValid}$ for normalization to avoid over-weighting the valid pixels of images with large invalid regions. Note that this masking is not possible for the perceptual and style loss terms and not needed for the $\LossTV$ term.

\paragraph{Sliced Wasserstein loss $\LossSW$}
We substitute the Gram matrix based style loss $\LossGram$ with a Sliced Wasserstein loss \cite{bonneel2015sliced}, which has been proven to perform better for texture synthesis tasks \cite{heitz2021sliced}. Like in the original implementation we utilize the VGG-19 model \cite{simonyan2014very} and use an empirically determined weight of 15.

\begin{equation}
\loss' = 6 \LossHole + \LossValid + 0.1 \LossPerc + 15 \LossSW + 0.1 \LossTV
\label{eq:lossA}
\end{equation}

\paragraph{GAN loss}
The use of a GAN-based adversarial loss term $\LossGAN$ for training inpainting networks has already been proposed in several works \cite{iizuka2017globally,yu2018generative}. While these approaches use it instead of the style or perceptual loss terms we propose to augment the loss with this term instead.
With these terms included  the task of the discriminator becomes simpler, instead of discerning an image from all other possible images it only needs to determine obvious differences between the images.
This allows us to use a very small discriminator network that can be trained quickly, given the small data set this also prevents the discriminator from memorizing the individual samples.

We design our discriminator $\DiscLocal(\Matrix{X})$ as a local discriminator to predict a low-resolution representation of the mask $\Mask{0}$.
Starting with $\MatrixX{D}{0}$ being either $\Y{0} + 0.01 \epsilon$ or $\TexColor + 0.01 \epsilon$ we compute 
\begin{equation*}
\MatrixX{D}{i+1} = \ConvKF{\ConvKF{\MatrixX{D}{i}}{3 \times 3}{t}}{2 \times 2}{t}
\end{equation*}
where $\epsilon \in \R{w \times h}$ is Gaussian noise that we add to the input of the discriminator to further improve its generalization.
We found that a small number of filters, $t = 8$, works best for our purpose. Crucially we do not use any padding to avoid any prediction bias by the boundary.
Motivated by our inpainting network design we utilize again horizontal pooling to aggregate and propagate the final features $\Matrix{E} = \MatrixX{D}{4}$ when making a prediction
\begin{equation*}
\Matrix{P} = \Sigmoid{\Resize{\ConvKF{\ConcatTri{\Matrix{E}}{\Resize{\MaxPool{\Matrix{E}}}{\Matrix{E}}}{\Resize{\AvgPool{\Matrix{E}}}{\Matrix{E}}}}{1 \times 1}{1}}{\Mask{0}}}
\end{equation*}
with $\Resize{\Matrix{X}}{\Matrix{Y}}$ resizing the tensor $\Matrix{X}$ to the shape of $\Matrix{Y}$ via bi-linear interpolation.
Using predictions $\Matrix{P}$ instead of raw logits allows us to better weight the different loss terms.

The discriminator is trained using the pairs $\Matrix{P} = \DiscLocal(\Y{0})$ with $\Matrix{M} = \Mask{0}$ and $\Matrix{P} = \DiscLocal(\TexColor)$ with $\Matrix{M} = \Matrix{1}$, our loss function is the weighted mean squared error between the prediction $\Matrix{P}$ and the true mask $\Matrix{M}$
\begin{equation*}
\LossDisc = \frac{1}{N_\Matrix{M}} \sum{(\Matrix{P} - \Matrix{M}) \odot (\Matrix{P} - \Matrix{M}) \odot (w_1 \Matrix{1} - w_2 \Matrix{M})}
\end{equation*}
with $N_M$ the number of pixels in the $\Matrix{M}$, and weights $w_1 = 2$ and $w_2 = 1$ chosen to compensate the on average smaller hole region.

For the adversarial loss term $\LossGAN$ we penalize the generator according to the fraction of the hole region that is correctly predicted by the discriminator, formally
\begin{equation*}
\LossGAN = (1 - \sum{(\DiscLocal(\Y{0}) \odot (\Matrix{1} - \Mask{0}))} / \sum{(\Matrix{1} - \Mask{0})})^2
\end{equation*}

and using an empirically determined weighting factor of 0.3 the combined loss term becomes $\LossInpaint = \loss' + 0.3 \LossGAN$.

Adding an adversarial loss proves to be important in order to incentivize the network to also create larger structures instead of optimizing small-scale patterns.

\subsection{Training}
We train the model on the combined data set of the UPOL, OCT, and Custom data sets, with each sample being prepared in the unwrapped texture representation.
Due to the small size of our combined data set, with a total of 840 samples, we use a 90:10 training to validation split and use different augmentations to increase the effective number of samples. To ensure a balanced representation we apply the split independently for each data set, which yields 755 training and 85 validation examples. We ensure that examples for the same eye of the UPOL data set are either all in the training or validation set.
To optimize the model for the given task we implement a dedicated mask generation algorithm that simulates occlusions of the iris by the eyelids.
Note that the textures and masks of the validation set remain static during the entire training procedure, while each training data sample is effectively unique due to the augmentations.
Since our training data contains artifacts, and to some extent even eyelid occlusion itself, we introduce a two stage training procedure to reduce their impact.

\paragraph{Data augmentation}
We apply four different augmentations to the training data to increase the small number of training samples, where we exploit the circular nature of the unwrapped iris texture.
\begin{itemize}
	\item Horizontal flip: We randomly mirror the texture along the x-axis.
	\item Horizontal roll: We randomly select $w_1 \in [0,w]$, split the texture into two parts of size $w_1 \times h$ and $(w - w_1) \times h$, and merge them in reversed order.
	\item Vertical skew: We randomly select $h_1, h_2 \in [0,h]$, split the image into two parts of size $w \times h_1$ and $w \times (h - h_1)$, resize them to $w \times h_2$ and $w \times (h - h_2)$, and merge them again.
	\item Color variations: We add a small random RGB value, uniformly sampled from $[-5/255,5/255]$, to the image.
\end{itemize}
The first two augmentations create novel iris textures by changing the view, while the third distorts the texture similarly to changes of the pupil size. The color variations are intended to make the inpainting robust with respect to small changes of the iris color, e.g. due to the color characterization.
Augmentations are applied randomly during the training, but not on validation data.
We initialize our random number generators for the mask creation with fixed seeds, to ensure that each training run uses the same masks.

\paragraph{Mask generation}

\begin{figure}%
\setlength\tabcolsep{0.1em}
\begin{tabular}{m{0.36\columnwidth} m{0.36\columnwidth} m{0.09\columnwidth} m{0.09\columnwidth} m{0.09\columnwidth}}
\includegraphics[width=0.36\columnwidth]{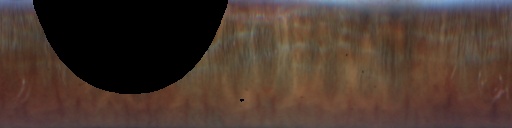}&
\includegraphics[width=0.36\columnwidth]{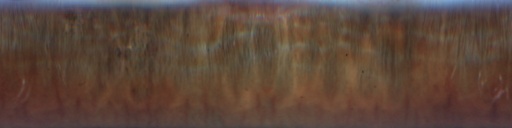}&
\includegraphics[width=0.09\columnwidth]{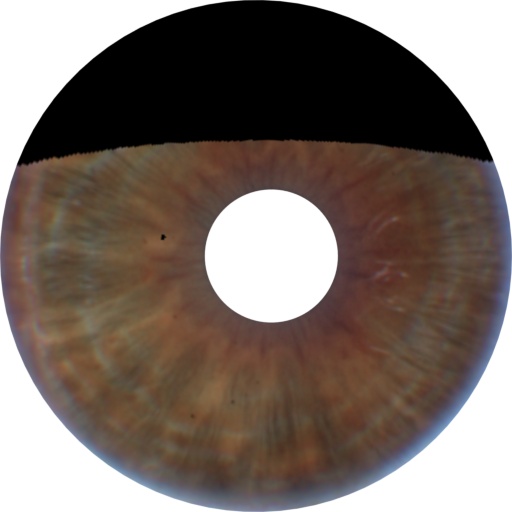}&
\includegraphics[width=0.09\columnwidth]{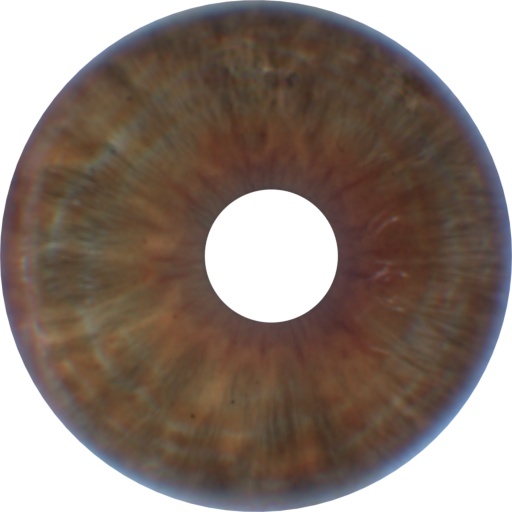}&
\includegraphics[width=0.09\columnwidth]{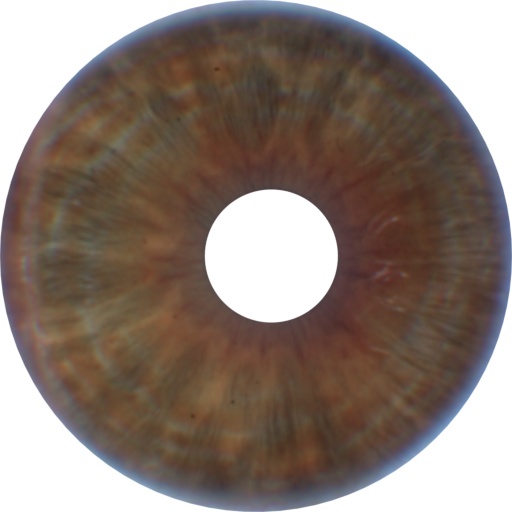}\\
\includegraphics[width=0.36\columnwidth]{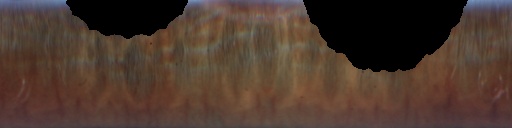}&
\includegraphics[width=0.36\columnwidth]{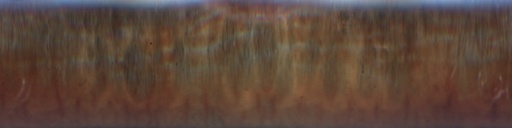}&
\includegraphics[width=0.09\columnwidth]{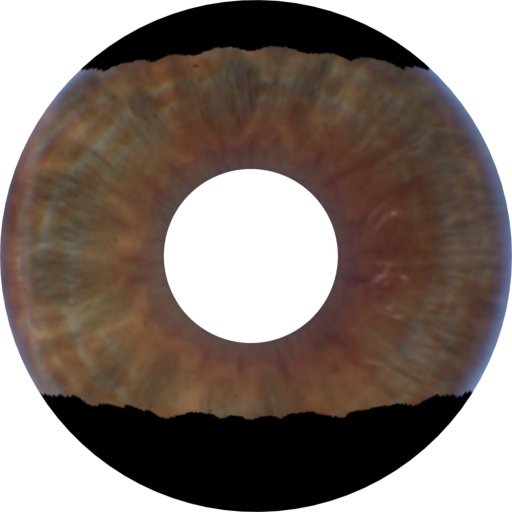}&
\includegraphics[width=0.09\columnwidth]{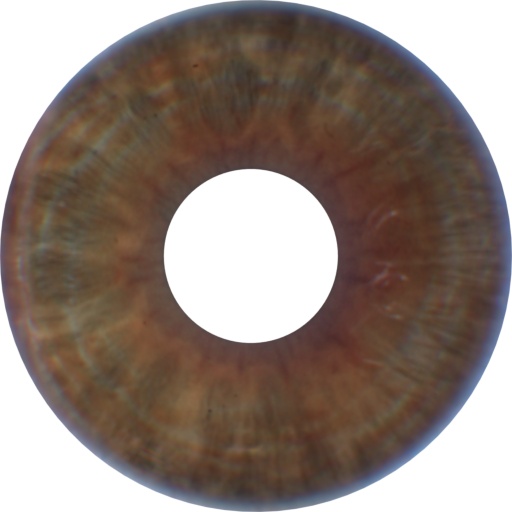}&
\includegraphics[width=0.09\columnwidth]{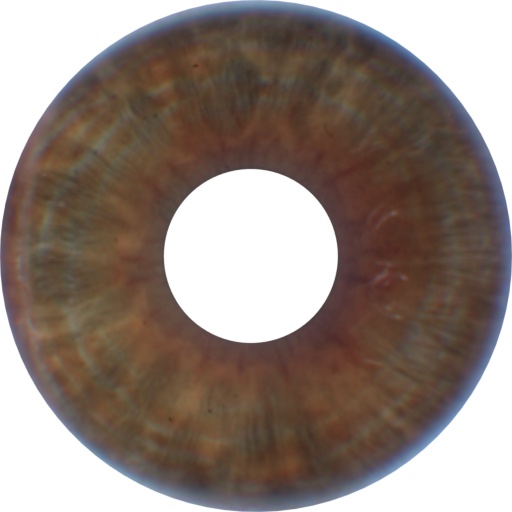}\\
\includegraphics[width=0.36\columnwidth]{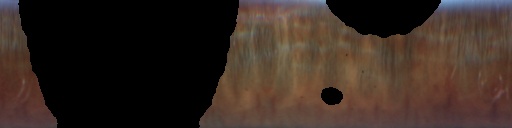}&
\includegraphics[width=0.36\columnwidth]{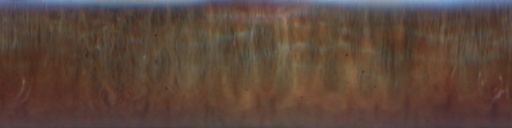}&
\includegraphics[width=0.09\columnwidth]{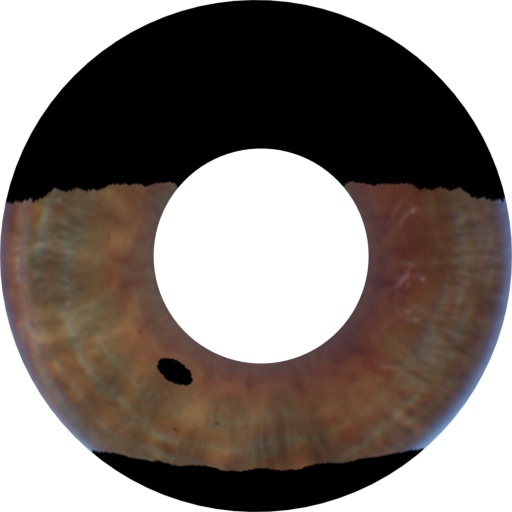}&
\includegraphics[width=0.09\columnwidth]{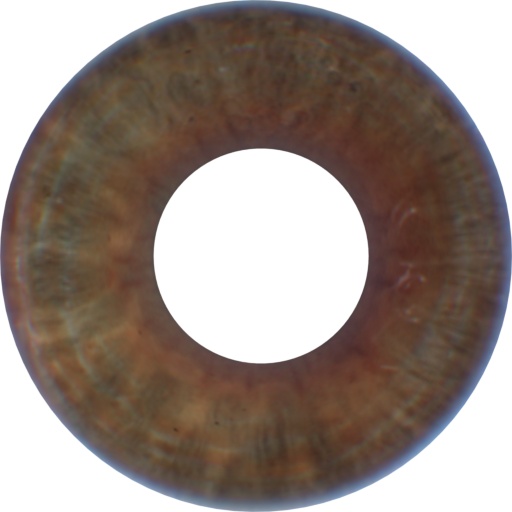}&
\includegraphics[width=0.09\columnwidth]{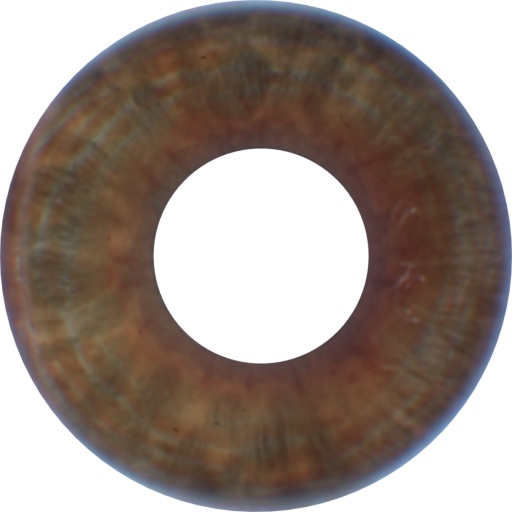}\\
\includegraphics[width=0.36\columnwidth]{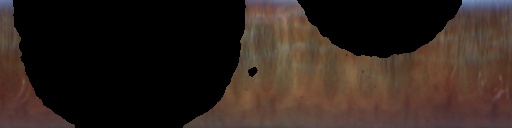}&
\includegraphics[width=0.36\columnwidth]{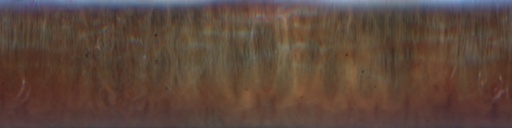}&
\includegraphics[width=0.09\columnwidth]{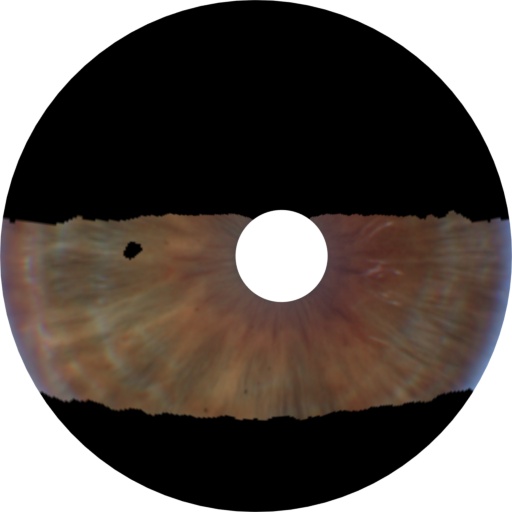}&
\includegraphics[width=0.09\columnwidth]{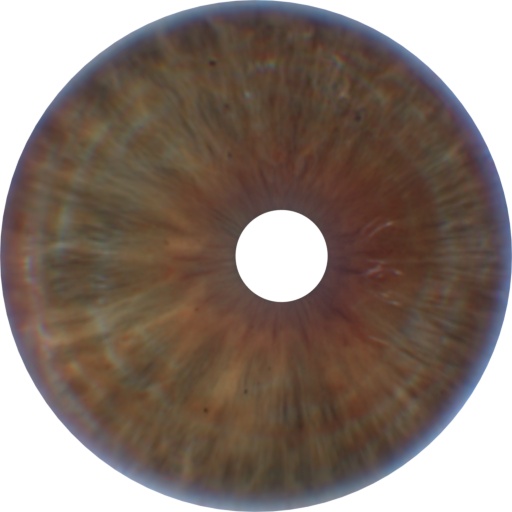}&
\includegraphics[width=0.09\columnwidth]{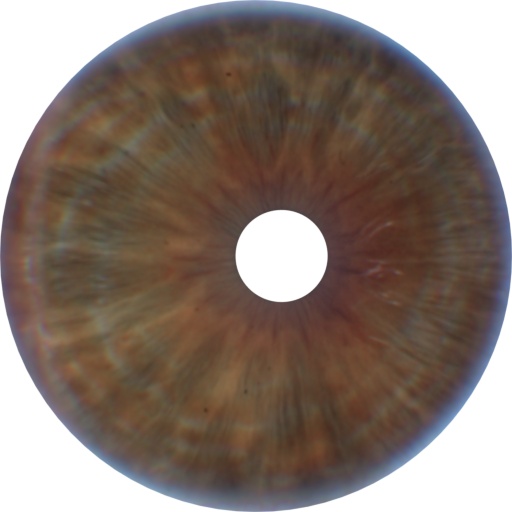}\\
\end{tabular}

\caption{
Examples of masks for (top to bottom) the validation mask parameters $P_1$ to $P_4$, with increasing simulated occlusion. Left to right the masked input texture $\X{0}$, corresponding output $\Y{0}$ of our inpainting model, visualization of $\X{0}$, $\Y{0}$, and ground truth $\TexColor$ on an iris mesh.
Note the effect of the pupil diameter on the mask. While the occlusion and pupil parameters of the validation mask parameters are fixed, the boundary noise as well as spot size and position are random.
}%
\label{fig:validation_masks}%
\end{figure}

\begin{figure}%
\setlength\tabcolsep{0.1em}
\begin{tabular}{m{0.26\columnwidth} m{0.26\columnwidth} m{0.26\columnwidth} m{0.07\columnwidth} m{0.07\columnwidth} m{0.07\columnwidth}}
\includegraphics[width=0.26\columnwidth]{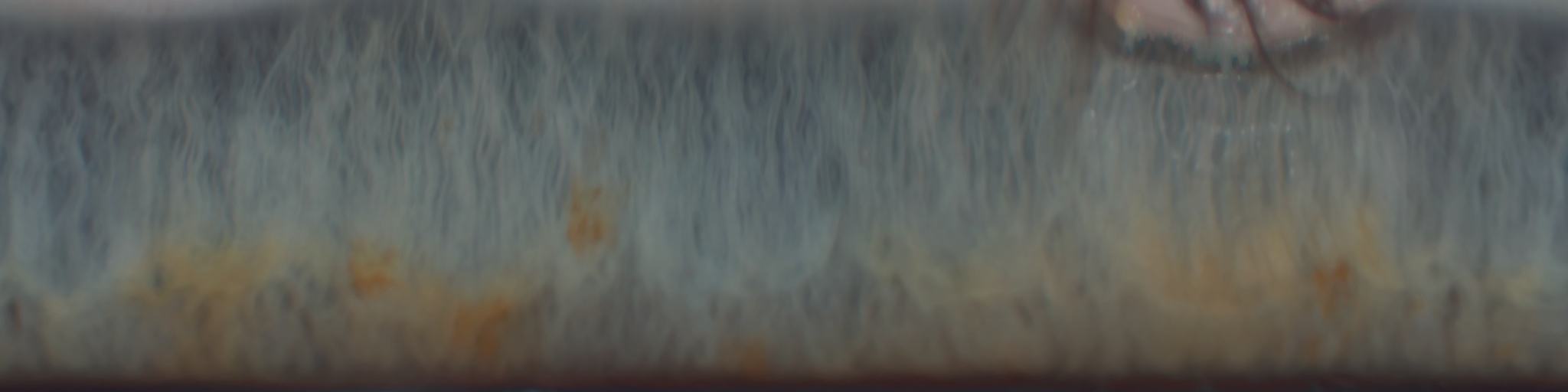}&
\includegraphics[width=0.26\columnwidth]{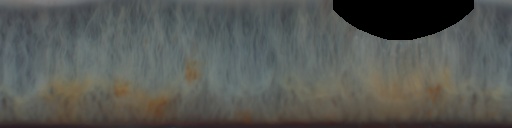}&
\includegraphics[width=0.26\columnwidth]{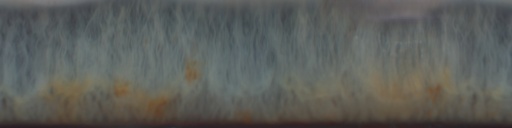}&
\includegraphics[width=0.07\columnwidth]{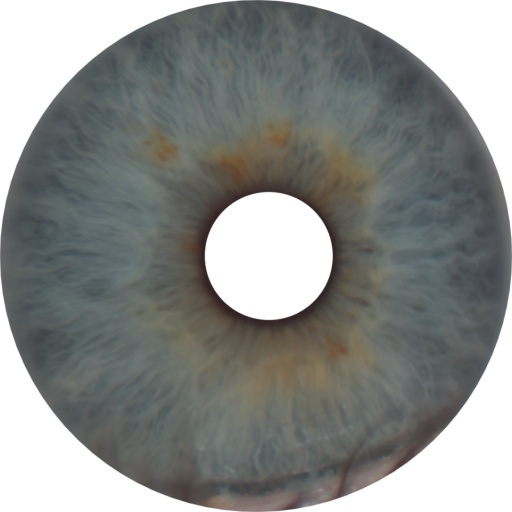}&
\includegraphics[width=0.07\columnwidth]{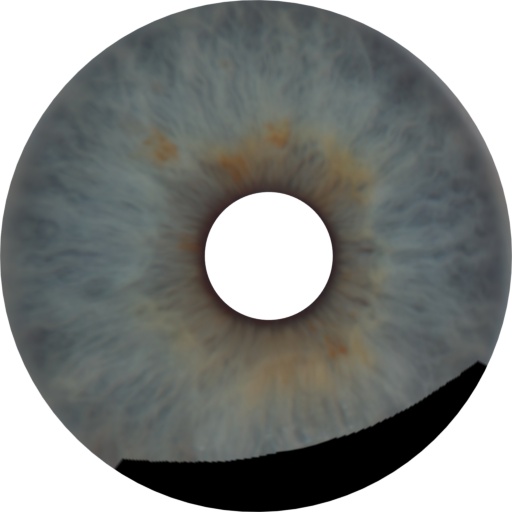}&
\includegraphics[width=0.07\columnwidth]{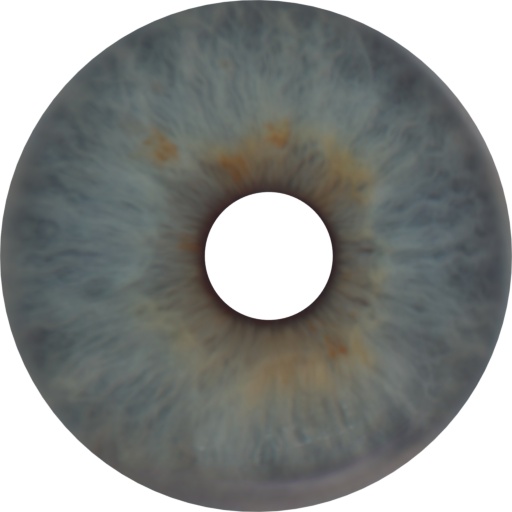}\\
\includegraphics[width=0.26\columnwidth]{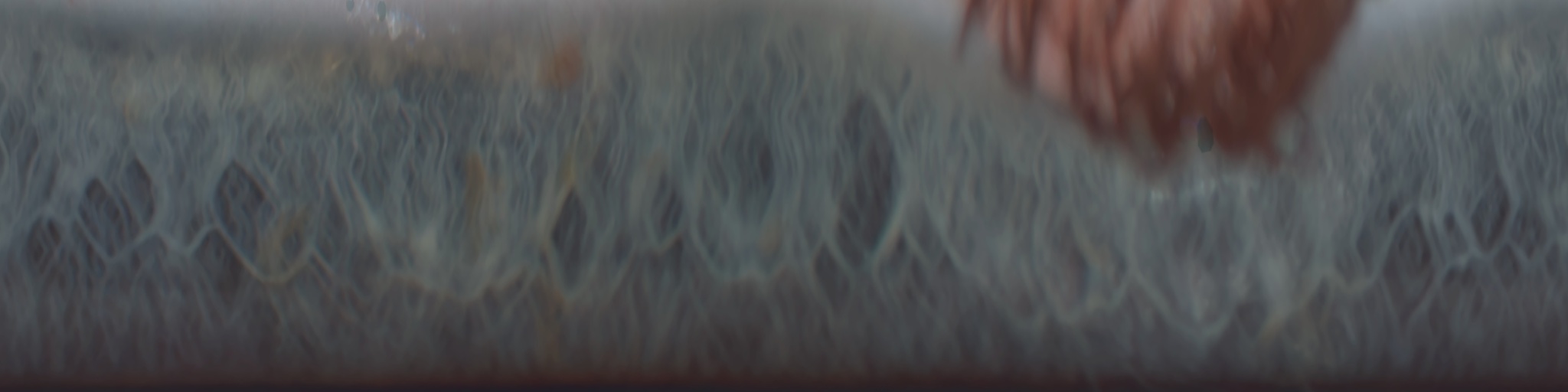}&
\includegraphics[width=0.26\columnwidth]{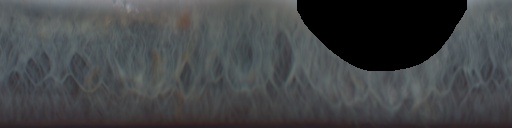}&
\includegraphics[width=0.26\columnwidth]{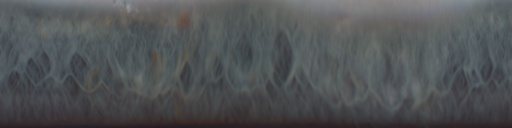}&
\includegraphics[width=0.07\columnwidth]{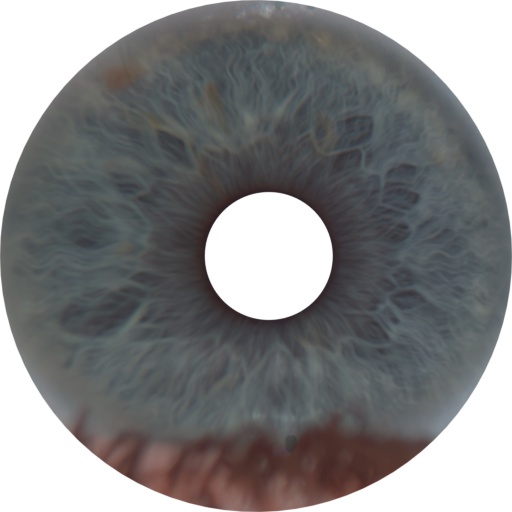}&
\includegraphics[width=0.07\columnwidth]{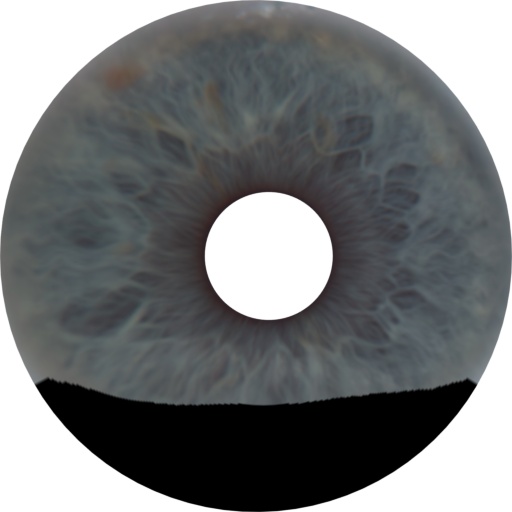}&
\includegraphics[width=0.07\columnwidth]{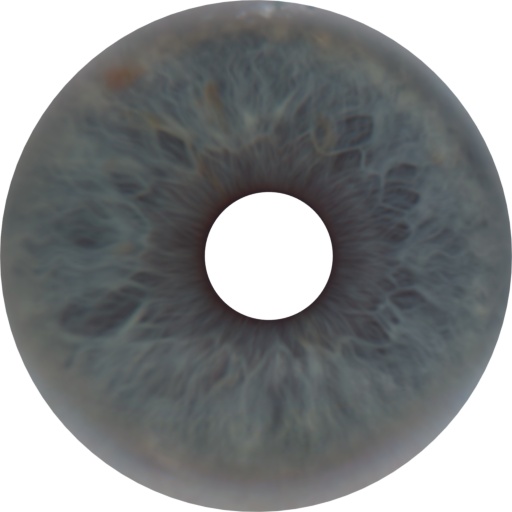}\\
\includegraphics[width=0.26\columnwidth]{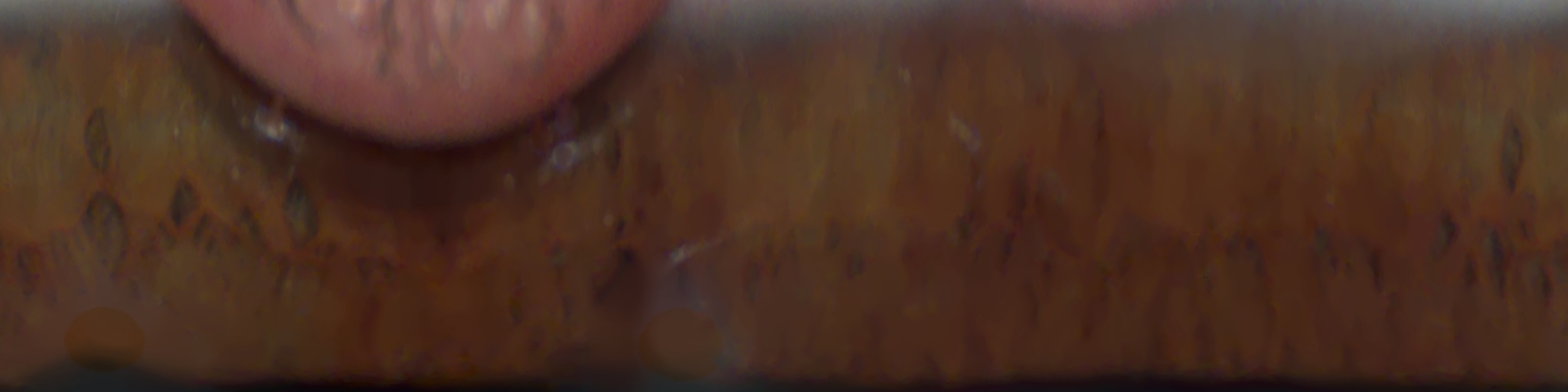}&
\includegraphics[width=0.26\columnwidth]{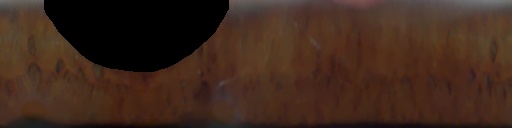}&
\includegraphics[width=0.26\columnwidth]{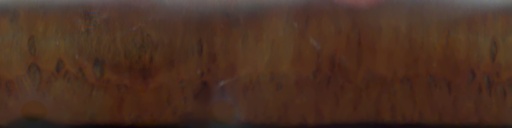}&
\includegraphics[width=0.07\columnwidth]{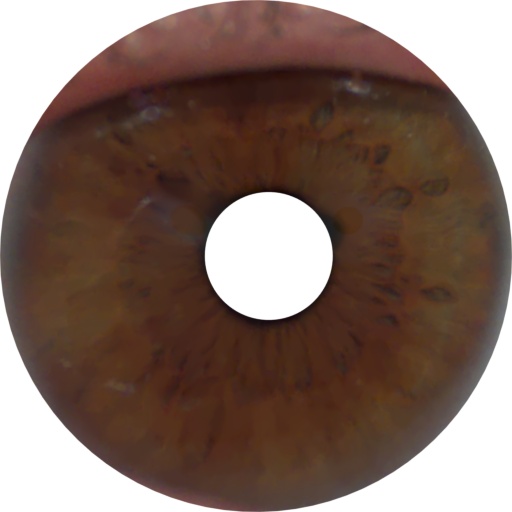}&
\includegraphics[width=0.07\columnwidth]{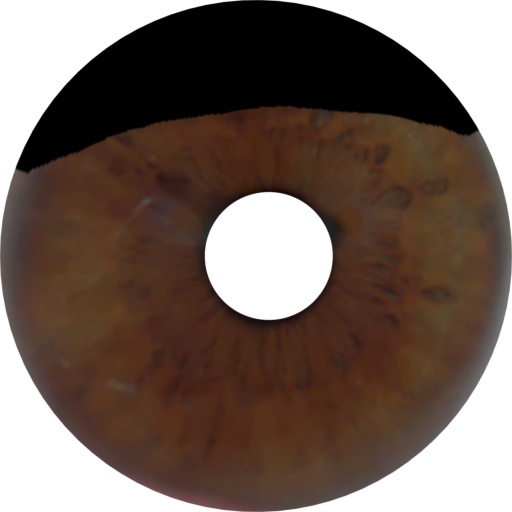}&
\includegraphics[width=0.07\columnwidth]{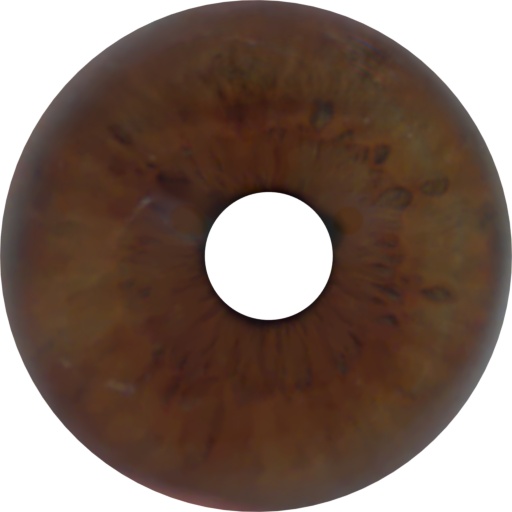}\\
\includegraphics[width=0.26\columnwidth]{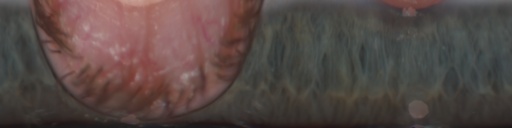}&
\includegraphics[width=0.26\columnwidth]{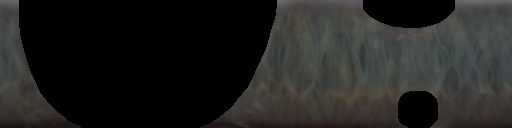}&
\includegraphics[width=0.26\columnwidth]{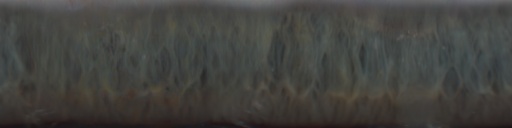}&
\includegraphics[width=0.07\columnwidth]{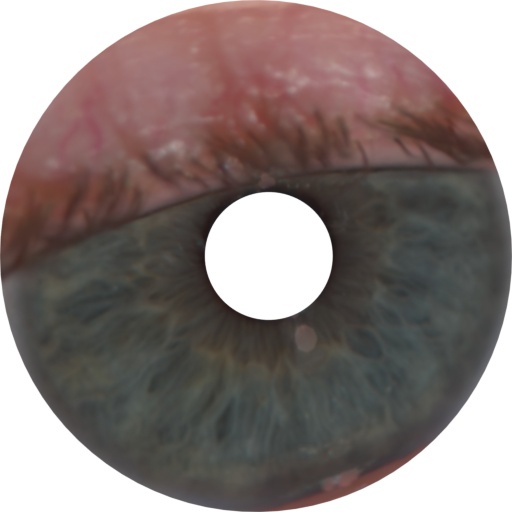}&
\includegraphics[width=0.07\columnwidth]{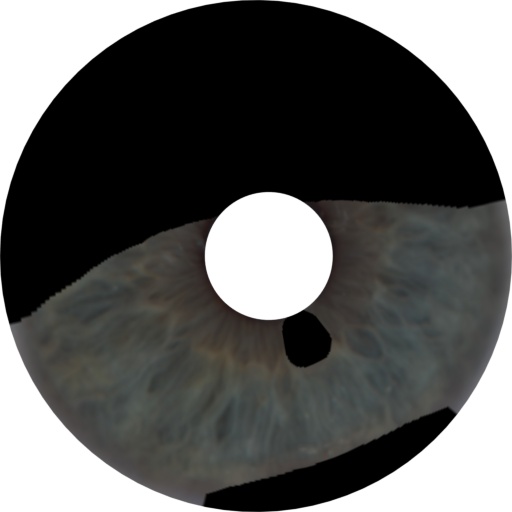}&
\includegraphics[width=0.07\columnwidth]{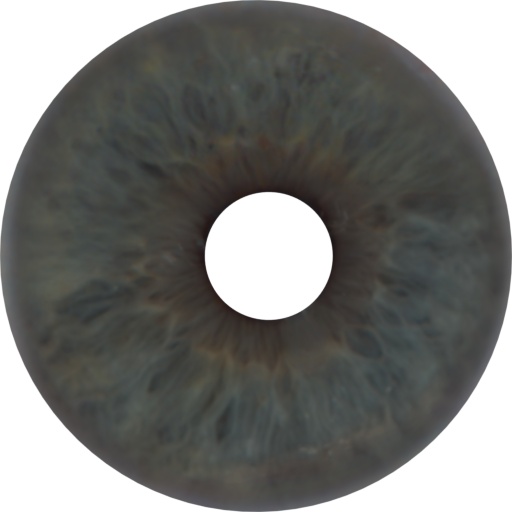}\\
\end{tabular}

\caption{
Examples of masks and results for real occlusion of  eyes by the eyelids. Left to right the unwrapped texture $\TexColor$, masked input texture $\X{0}$, corresponding output $\Y{0}$ of our \OursA{} inpainting model, and visualization of $\X{0}$, $\Y{0}$, and $\TexColor$ on an iris mesh. Note that the example at the bottom is an intentionally exaggerated case, while the others represent realistic occlusions.
}%
\label{fig:inpainting_real}%
\end{figure}

The performance of an inpainting model depends on the similarity of the masks used for training and in the real application case.
To simulate occlusions of the iris by the eyelids in the unwrapped texture we generate parabola-based masks accounting for the pupil size and offset.
Each mask is parameterized using two parameters for pupil size and position relative to the iris ($p_r, p_o \in [0,1]$) and two parameters for the occlusion by the upper and lower eyelid ($p_u, p_l \in [0,1]$).

Conceptually we represent the iris as a unit disc at the center and compute the intersections with a parabola to regularly sample between the intersection points. These points are then transformed into the unwrapped texture space to form a polygon that is filled and forms the mask. We also randomly draw up to two dots on the mask to simulate specular highlights and combine each mask with Perlin noise to create a fuzzy boundary to simulate noisy segmentation results, which is controlled by a fifth parameter $p_b$.
We provide more details for the mask generation method in the appendix.

For the training data these parameters are chosen uniformly at random, with the occlusion parameters $p_u, p_l$ scaled using a difficulty $d \in [1.0, 2.0]$ to $p' = p^{0.5 + 0.5 d}$.
For the validation data we generate masks using four fixed occlusion parameters $P_1 = (0.4, 0.4, 0.5, 0.5)$, $P_2 = (0.6, 0.2, 0.1, 0.9)$, $P_3 = (0.8, 0.3, 0.7, 0.7)$, and $P_4 = (0.2, 0.5, 0.9, 0.9)$, shown in Figure \ref{fig:validation_masks}, to consider different occlusion levels for each sample. It is important to use large masks in the evaluation data to ensure that possible artifacts are visible. Note that masks generated with the same parameters still differ slightly due to the random noise and spots.

\paragraph{Training procedure}
	
The models were implemented using PyTorch (version 2.7.0) and trained on a single Nvidia RTX 5080 (16 GB VRAM).
We keep several training details from \cite{liu2018}, in particular the batch size, initial learning rate, and freezing of the Batch Norm layers during fine-tuning.

We use a curriculum learning \cite{bengio2009curriculum} inspired training schedule, with 11 phases of 80 epochs.
Starting with a constant learning rate of $2 \cdot 10^{-4}$ for the first 5 phases we increase the difficulty from 1.0 to 2.0, then reduce the learning rate by $3 \cdot 10^{-5}$ for four phases. We then freeze the batch norm layers in the encoders and train for two more phases, each time reducing the learning rate by $2 \cdot 10^{-5}$.
A final phase with 40 epochs and a learning rate of $2 \cdot 10^{-5}$ is used to compute the final statistics.
Note that a higher difficulty will not introduce new information but rather makes more difficult masks, covering a larger fraction of the input image, more likely to occur.

We use the Adam optimizer with default parameters ($\beta_{1,2} = 0.9, 0.999$ and $\epsilon = 10^{-8}$) and train using a batch size of 8.
When using the adversarial GAN loss the discriminator is trained only from the second phase onward at half the learning rate using the RMSProp optimizer.

\paragraph{Retraining}
One issue of our data sets is the presence of unwanted features, such as specular highlights, gaps, or occlusion, in the ground truth data. Since almost all of the samples contain at least one of these features we cannot simply exclude them from the already small data set. While some loss terms have been adapted to ignore these areas, this is difficult for the style and perceptual loss terms.

We therefore perform a two-stage training or re-training procedure to reduce the influence of these artifacts: We first train a model on the original data set using the synthetic masks. We use this model to inpaint the artifacts of each texture, as indicated by the $\MaskValid$ masks, without the synthetic masks to create another data set, called Retrain. This Retrain data set is used again with the synthetic masks to train a second, final model. We keep the masks $\MaskValid$ unchanged in the Retrain data set to reduce the influence of the areas inpainted by the first model on the training of the second model; keeping the masks unchanged allows to repeat this process or in theory even include an online update of the data set during the training. While this does not completely eliminate the influence of the first model acting as a prior on the training for the second, most of the artifacts are small and thus in particular the risk of over-smoothing is limited.

We ensure that the order of the data and the train and validation split remain unaffected when training on the original or Retrain data set.

\subsection{Results}

\begin{figure}%
\setlength\tabcolsep{0.1em}
\begin{tabular}{m{0.26\columnwidth} m{0.26\columnwidth} m{0.26\columnwidth} m{0.07\columnwidth} m{0.07\columnwidth} m{0.07\columnwidth}}
\includegraphics[width=0.26\columnwidth]{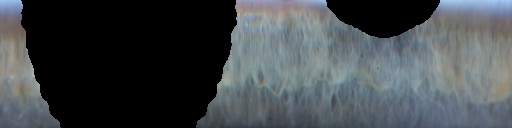}&
\includegraphics[width=0.26\columnwidth]{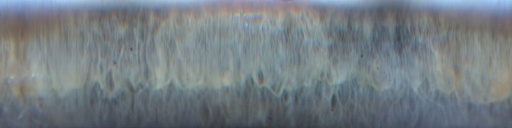}&
\includegraphics[width=0.26\columnwidth]{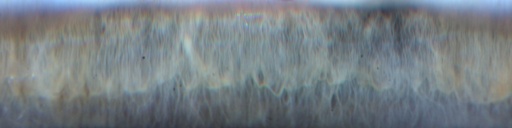}&
\includegraphics[width=0.07\columnwidth]{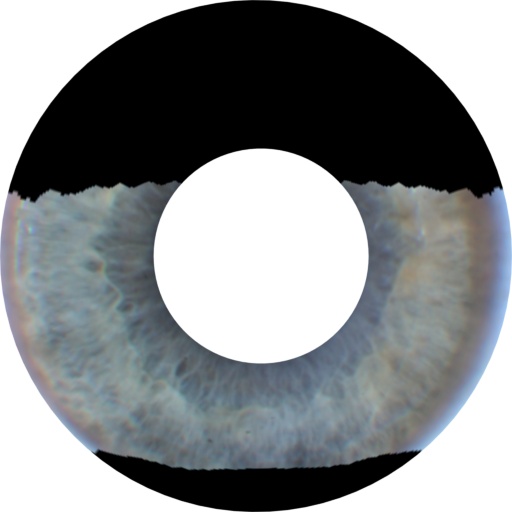}&
\includegraphics[width=0.07\columnwidth]{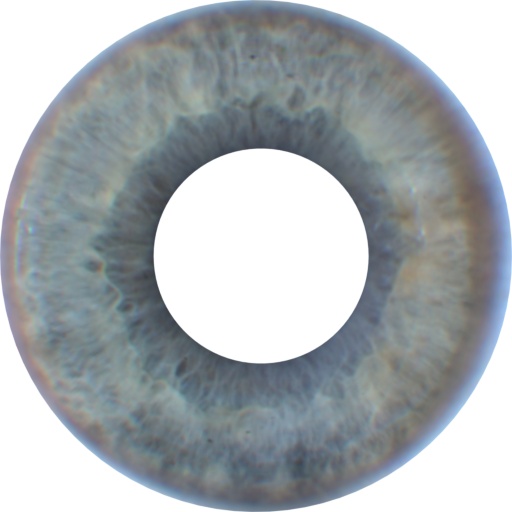}&
\includegraphics[width=0.07\columnwidth]{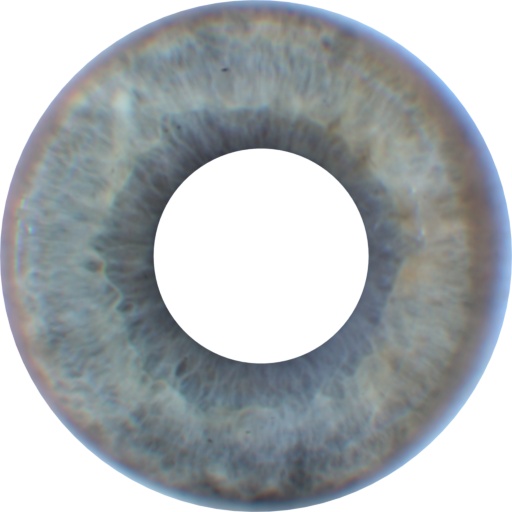}\\
\includegraphics[width=0.26\columnwidth]{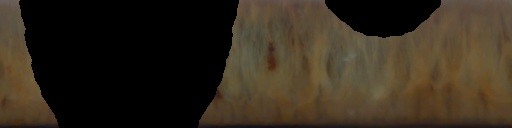}&
\includegraphics[width=0.26\columnwidth]{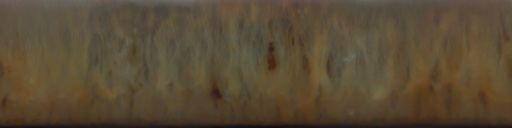}&
\includegraphics[width=0.26\columnwidth]{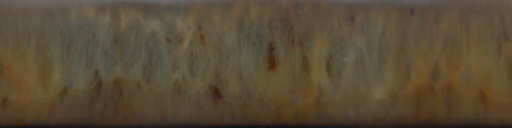}&
\includegraphics[width=0.07\columnwidth]{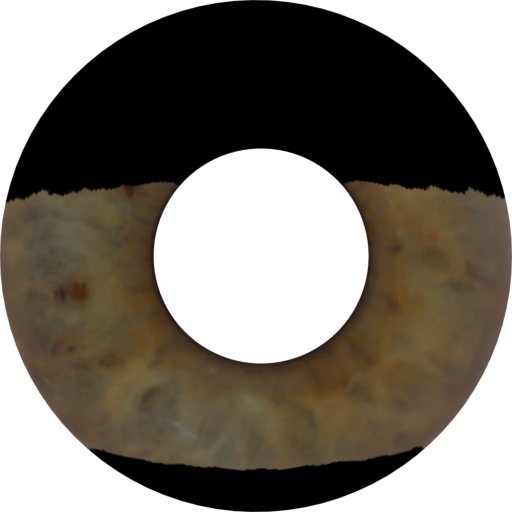}&
\includegraphics[width=0.07\columnwidth]{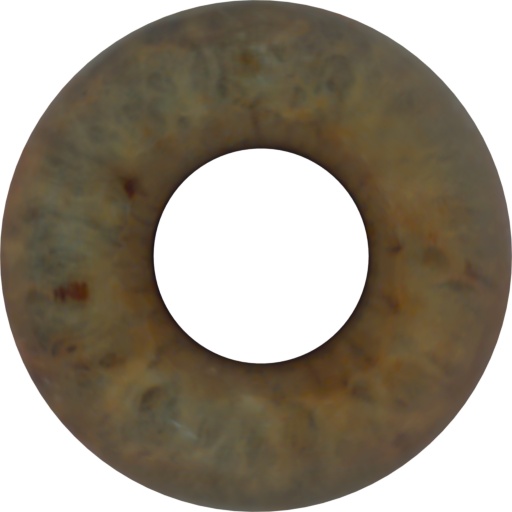}&
\includegraphics[width=0.07\columnwidth]{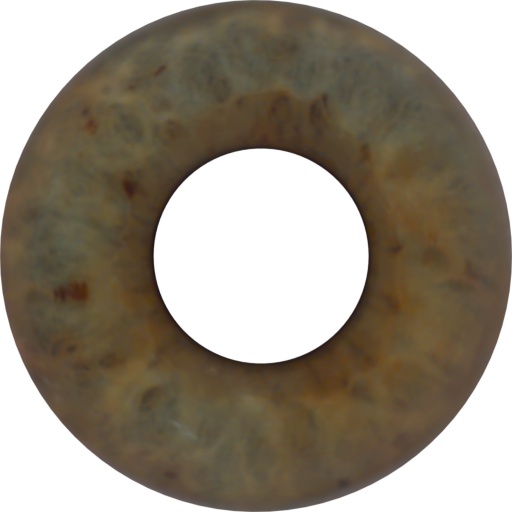}\\
\includegraphics[width=0.26\columnwidth]{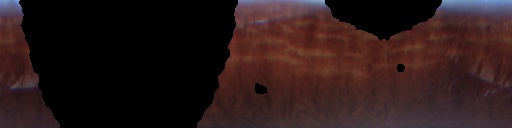}&
\includegraphics[width=0.26\columnwidth]{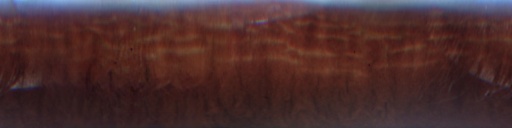}&
\includegraphics[width=0.26\columnwidth]{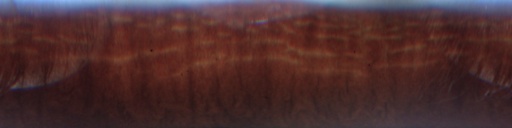}&
\includegraphics[width=0.07\columnwidth]{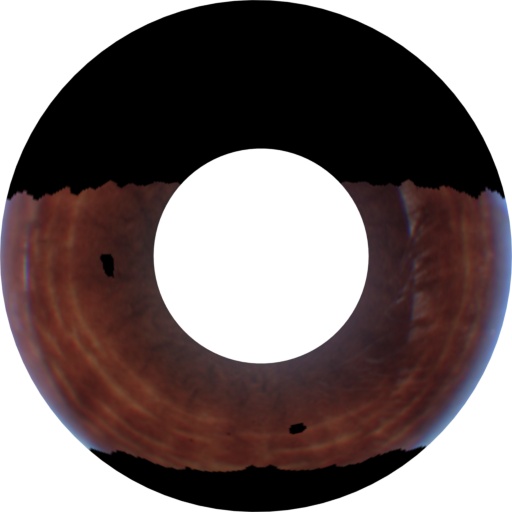}&
\includegraphics[width=0.07\columnwidth]{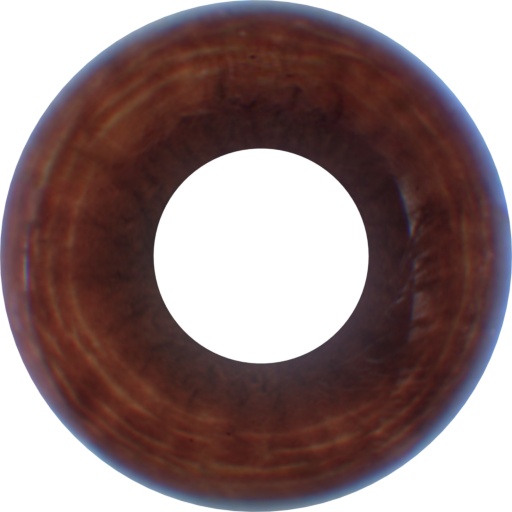}&
\includegraphics[width=0.07\columnwidth]{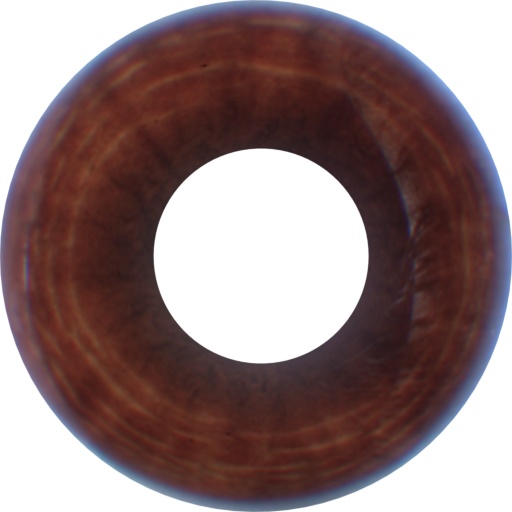}\\
\includegraphics[width=0.26\columnwidth]{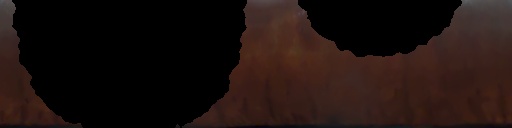}&
\includegraphics[width=0.26\columnwidth]{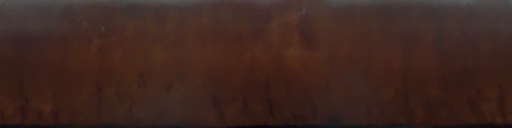}&
\includegraphics[width=0.26\columnwidth]{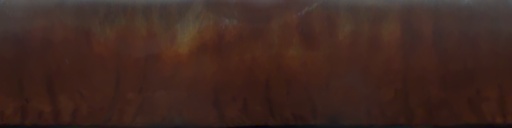}&
\includegraphics[width=0.07\columnwidth]{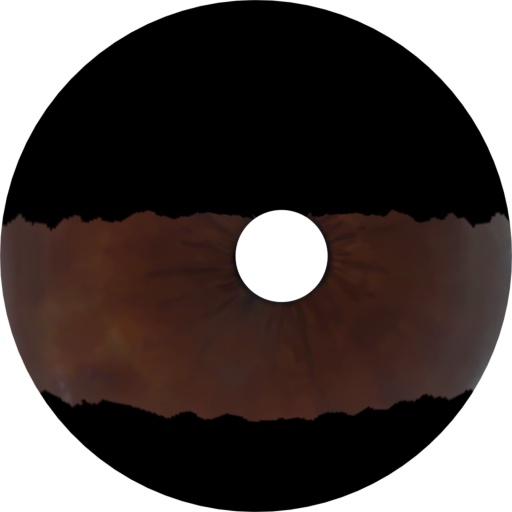}&
\includegraphics[width=0.07\columnwidth]{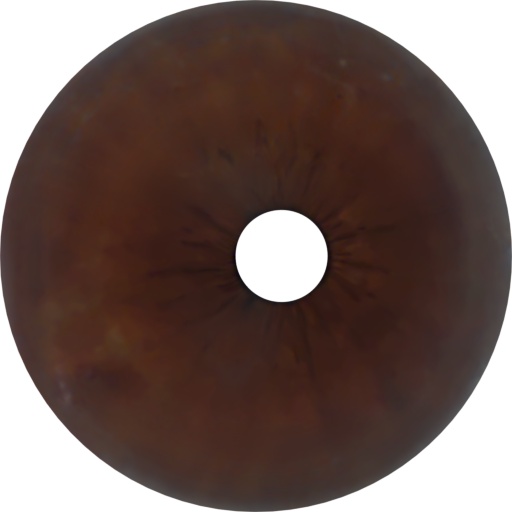}&
\includegraphics[width=0.07\columnwidth]{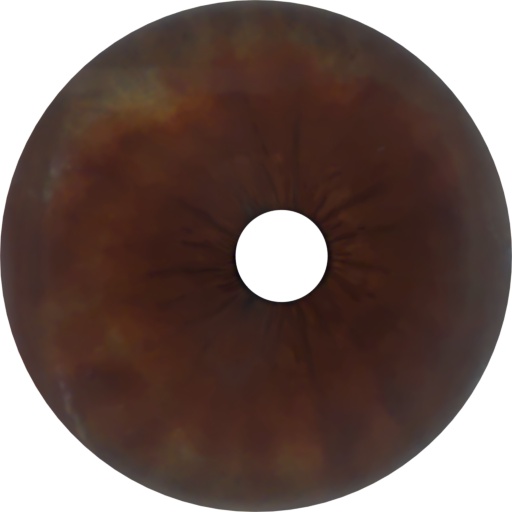}\\
\includegraphics[width=0.26\columnwidth]{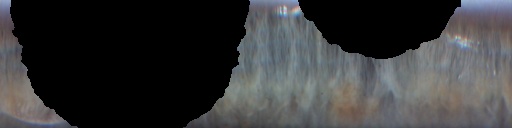}&
\includegraphics[width=0.26\columnwidth]{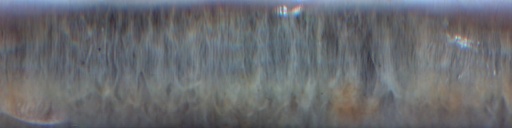}&
\includegraphics[width=0.26\columnwidth]{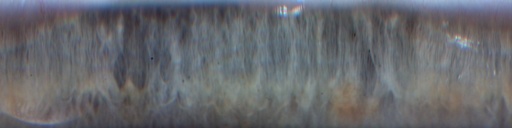}&
\includegraphics[width=0.07\columnwidth]{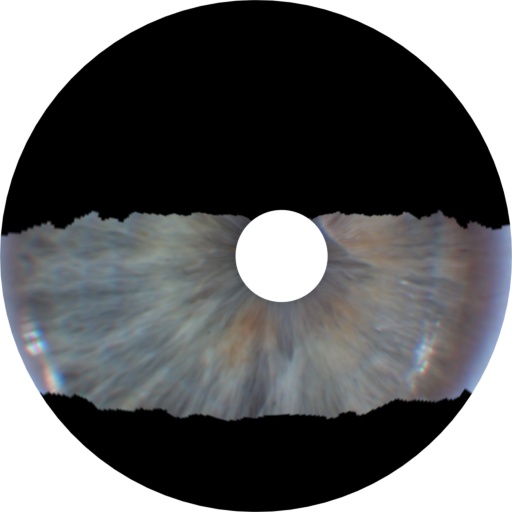}&
\includegraphics[width=0.07\columnwidth]{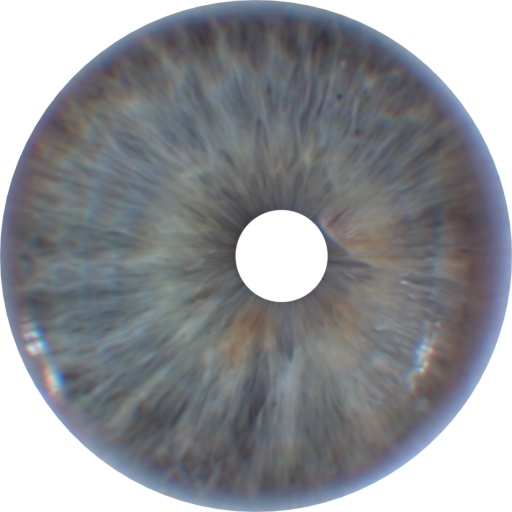}&
\includegraphics[width=0.07\columnwidth]{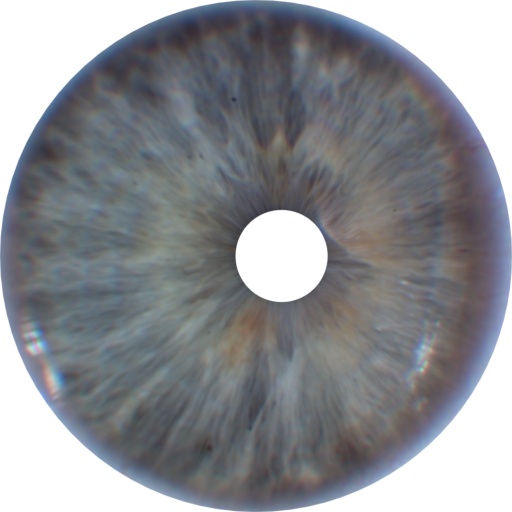}\\
\includegraphics[width=0.26\columnwidth]{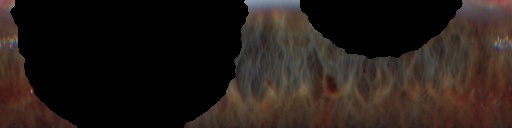}&
\includegraphics[width=0.26\columnwidth]{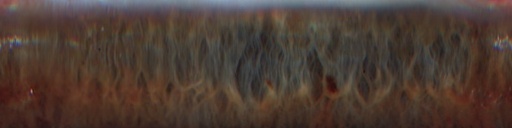}&
\includegraphics[width=0.26\columnwidth]{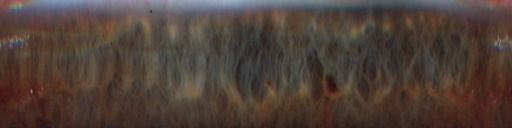}&
\includegraphics[width=0.07\columnwidth]{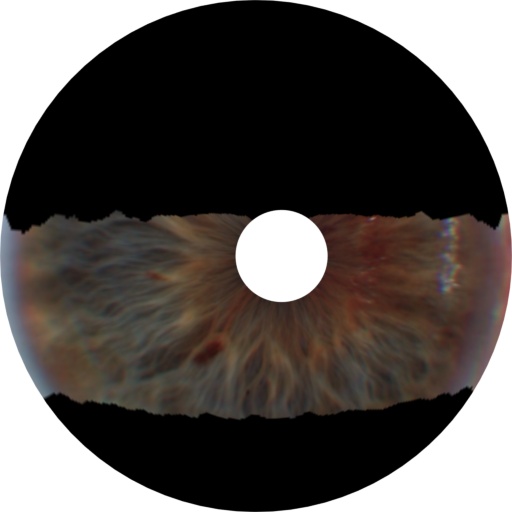}&
\includegraphics[width=0.07\columnwidth]{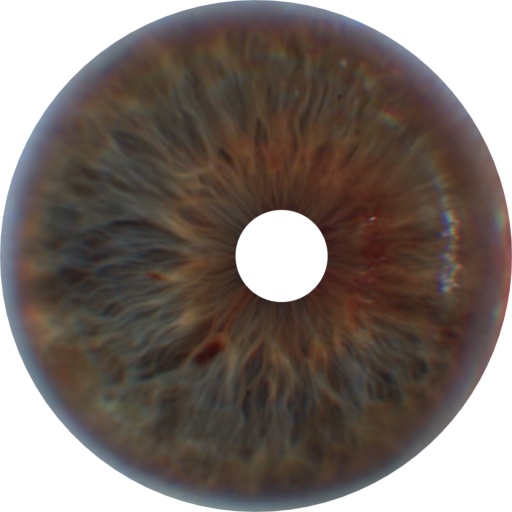}&
\includegraphics[width=0.07\columnwidth]{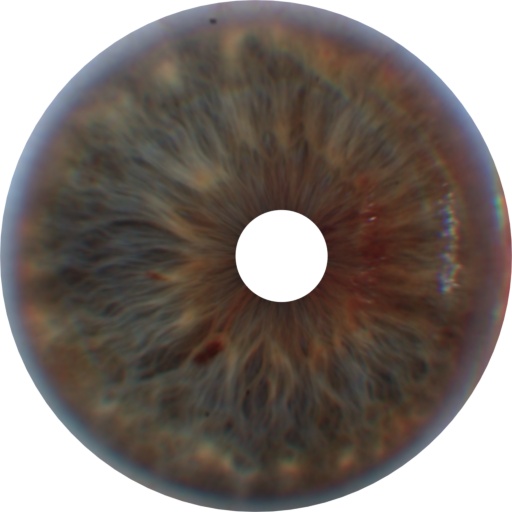}\\
\end{tabular}

\caption{Examples of results of the iris texture inpainting for \OursA{} model, each triplet shows (left to right) the textures input $\X{0}$, output $\Y{0}$, and ground truth $\TexColor$, as well as a visualization on an iris mesh. Top half were generated with mask parameters $P_3$ and bottom half with $P_4$, note the randomly perturbed boundary and added small holes in the third example.}%
\label{fig:inpainting_results}%
\end{figure}

\begin{table}[tbp]%
\caption{Results of the iris color texture inpainting for the proposed changes, DS denotes if changes are domain-specific. Mean and median are computed over the last 40 epochs, the values for different loss functions and GAN are not comparable and therefore omitted. Note that results for the Retrain data set are not directly comparable to the previous results.}
\setlength\tabcolsep{0.5em}
\begin{tabular}{c c c c c c c}
\hline
Variant&
DS&
Loss$\downarrow$&
LPIPS$\downarrow$&
FID$\downarrow$&
FID$_2$$\downarrow$&
Param$\downarrow$\\
&
&
Mean&
$50\textsuperscript{th}$&
$50\textsuperscript{th}$&
$50\textsuperscript{th}$&
$10^6$\\
\hline
PConv&
-&
-&
0.122&
127.7&
0.327&
25.780\\
+ $\LossSW$&
No&
0.302&
0.123&
115.4&
0.295&
25.780\\
Base&
Yes&
0.301&
0.123&
115.5&
0.289&
25.780\\
Base$_{64|128}$&
-&
0.310&
0.125&
117.2&
0.296&
1.621\\
Base$_{32|64}$&
-&
0.325&
0.129&
126.5&
0.317&
0.409\\
 + Fuse&
No&
0.320&
0.127&
125.9&
0.315&
0.415\\
+ SA&
No&
0.316&
0.125&
118.9&
0.297&
0.417\\
 + EncMP&
No&
0.306&
0.124&
119.1&
0.295&
0.430\\
 + SDec \& ReSE&
No&
0.303&
0.124&
117.7&
0.297&
0.557\\
 + PEUp&
Yes&
0.300&
0.123&
118.4&
0.298&
0.557\\
+ MHAP : Ours$_{32|64}$&
Yes&
0.297&
0.122&
119.4&
0.295&
0.612\\
Ours$_{64|128}$&
-&
0.291&
0.120&
111.6&
0.285&
1.863\\
\hline
\hline
Retrain\\
\hline
PConv&
&
-&
0.120&
118.3&
0.309&
25.780\\
Base&
&
0.273&
0.117&
104.9&
0.257&
25.780\\
Base$_{32|64}$&
&
0.299&
0.124&
118.8&
0.293&
0.409\\
Ours$_{32|64}$&
&
0.270&
0.116&
111.1&
0.277&
0.612\\
\hline
\hline
+$\LossGAN$\\
\hline
Base&
&
-&
0.118&
100.7&
0.226&
25.780\\
Base$_{64|128}$&
&
-&
0.121&
104.0&
0.244&
1.621\\
Base$_{32|64}$&
&
-&
0.125&
109.3&
0.256&
0.409\\
Ours$_{32|64}$&
&
-&
0.117&
100.1&
0.216&
0.612\\
Ours$_{64|128}$&
&
-&
0.115&
93.8&
0.211&
1.863\\
\hline
\end{tabular}

\label{table:inpainting_results}
\end{table}	

Output of the inpainting for examples of the validation set with our synthetic masks and ground truth are shown in Fig. \ref{fig:inpainting_results}, output for examples of irides with masks based on real occlusion by eyelids is shown in Fig. \ref{fig:inpainting_real}.
Table \ref{table:inpainting_results} shows the evolution of the loss as well as the parameter count for the different network modifications. Note that we evaluate our models with synthetically occluded images since there is no meaningful ground truth for images with real occlusion by the eyelids.

Results in Table \ref{table:inpainting_results} show that our modifications of the network architecture systematically reduce the loss, our \OursA\ network architecture is able to achieve similar results as the \Base\ architecture despite using only about 2.4\% of the parameters and the larger \OursB\ achieves a smaller loss using only about 7\% of the parameters.
The relative performance of the different network architectures remains similar for the Retrain data set, as expected the absolute error decreases without the presence of occlusion or other artifacts.

To compare models trained with different loss functions, we additionally report image-quality metrics, computed over the whole image, based on deep neural networks that can approximate perceptual similarity metrics \cite{zhang2018unreasonable}.
Two of them are the Fréchet Inception Distance (FID) \cite{heusel2017gans}, a metric based on the Inception v3 model which is commonly used to evaluate output of GAN, and the Learned Perceptual Image Patch Similarity (LPIPS) \cite{zhang2018unreasonable}, which compares the activations of a VGG-16 model.
The FID is usually calculated from the output of the final pooling layer, where the features correspond to classes. However our textures rather contain structures and therefore yield large scores; motivated by the approaches of Neural Style Transfer we therefore also calculate the FID for intermediate output, used as input for the auxiliary classifier of the Inception network, which we denote FID$_2$.

Confirming earlier results \cite{heitz2021sliced} a Sliced Wasserstein loss $\LossSW$ appears to be a better style loss than a Gram matrix loss $\LossGram$, evident by the reduction of the FID metric. Moreover we observe that the additional $\LossGAN$ loss term improves the image metric results consistently for all network architectures. Note that LPIPS is bound by $[0,1]$ and therefore exhibits smaller changes than the other metrics.
Compared to the initial Partial Convolution network, and also \Base{}, our models achieve better results, based on the loss and image metrics, at a fraction of the parameter count.


\paragraph{Comparison}

\begin{table}%
\caption{Quantitative comparison of our inpainting model to models of similar complexity, each trained on the Retrain data set, including parameter count and floating point operations (FLOP). All metric results are the median over the means of the last 40 epochs, except for the iCID and CIEDE2000 (DE00) values which are the mean for the model output after the last epoch.}
\setlength\tabcolsep{0.48em}
\begin{tabular}{c c c c c c c c}
\hline
Variant&
LPIPS$\downarrow$&
FID$\downarrow$&
FID$_2$$\downarrow$&
iCID$\downarrow$&
DE00$\downarrow$&
Param$\downarrow$&
FLOP$\downarrow$\\
&
$50\textsuperscript{th}$&
$50\textsuperscript{th}$&
$50\textsuperscript{th}$&
Mean&
Mean&
$10^6$&
$10^6$\\
\hline
\OursA&
0.117&
100.1&
0.216&
0.246&
4.287&
0.61&
6.09\\
\OursB&
0.115&
93.8&
0.211&
0.244&
4.205&
1.86&
15.05\\
PConv \cite{liu2018}&
0.120&
118.4&
0.310&
0.246&
5.349&
25.78&
18.99\\
DeepFill v1\cite{yu2018generative}&
0.133&
106.7&
0.246&
0.253&
4.425&
3.90&
98.36\\
DeepFill v2\cite{yu2019free}&
0.145&
127.0&
0.309&
0.268&
5.069&
7.53&
150.97\\
HiFill\cite{yi2020contextual}&
0.141&
115.0&
0.281&
0.234&
4.327&
2.73&
10.98\\
\hline
\end{tabular}

\label{table:inpainting_comparison}
\end{table}

\begin{figure}%
\setlength\tabcolsep{0.1em}
\begin{tabular}{m{0.03\columnwidth} m{0.25\columnwidth} m{0.062\columnwidth} m{0.25\columnwidth} m{0.062\columnwidth} m{0.25\columnwidth} m{0.062\columnwidth}}
\textbf{a} &
\includegraphics[width=0.25\columnwidth]{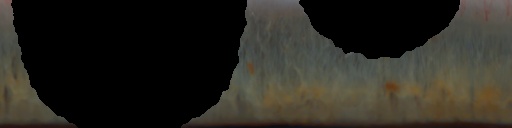}&
\includegraphics[width=0.062\columnwidth]{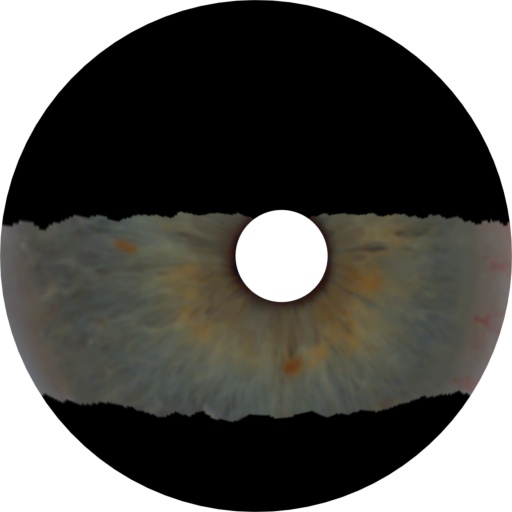}&
\includegraphics[width=0.25\columnwidth]{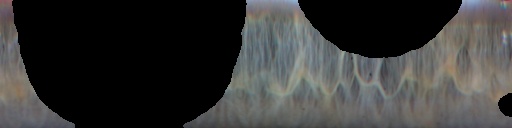}&
\includegraphics[width=0.062\columnwidth]{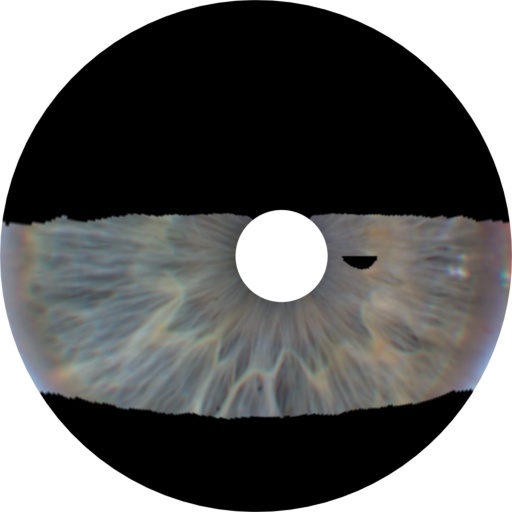}&
\includegraphics[width=0.25\columnwidth]{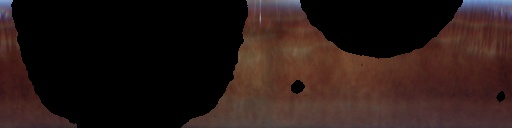}&
\includegraphics[width=0.062\columnwidth]{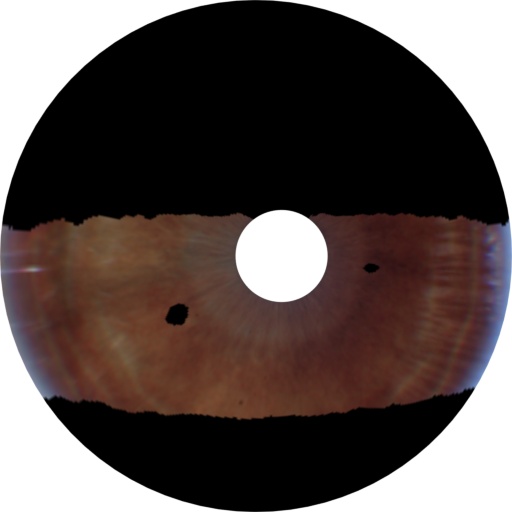}\\
\textbf{b} &
\includegraphics[width=0.25\columnwidth]{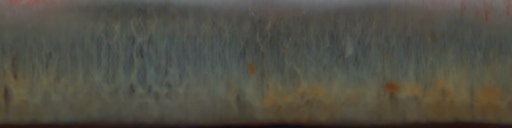}&
\includegraphics[width=0.062\columnwidth]{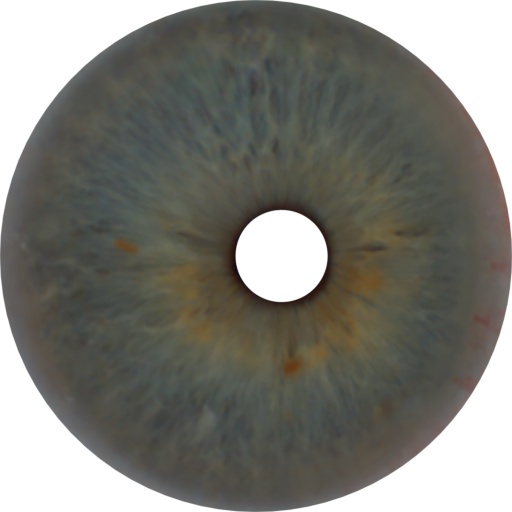}&
\includegraphics[width=0.25\columnwidth]{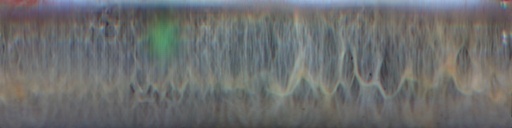}&
\includegraphics[width=0.062\columnwidth]{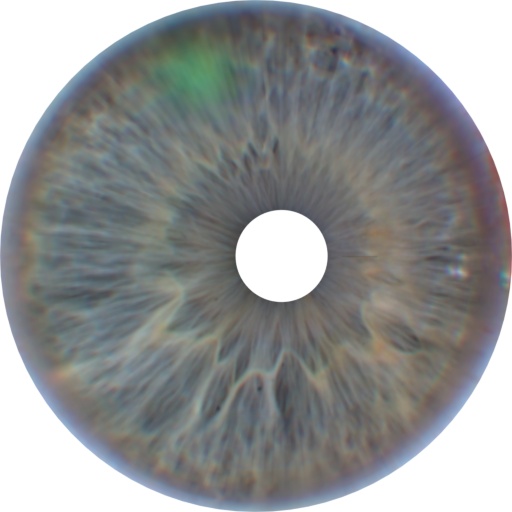}&
\includegraphics[width=0.25\columnwidth]{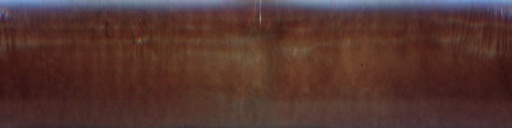}&
\includegraphics[width=0.062\columnwidth]{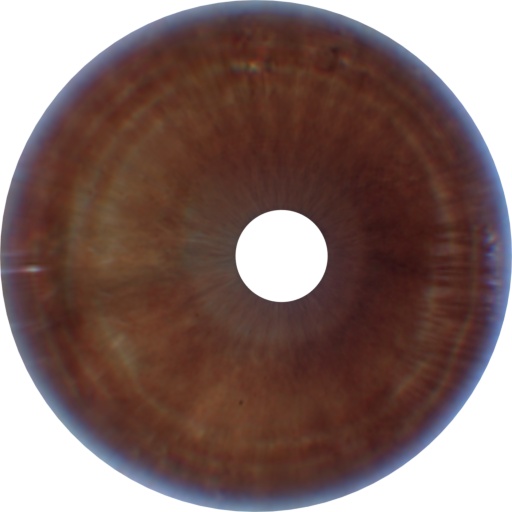}\\
\textbf{c} &
\includegraphics[width=0.25\columnwidth]{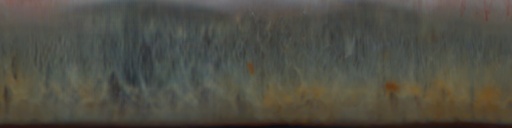}&
\includegraphics[width=0.062\columnwidth]{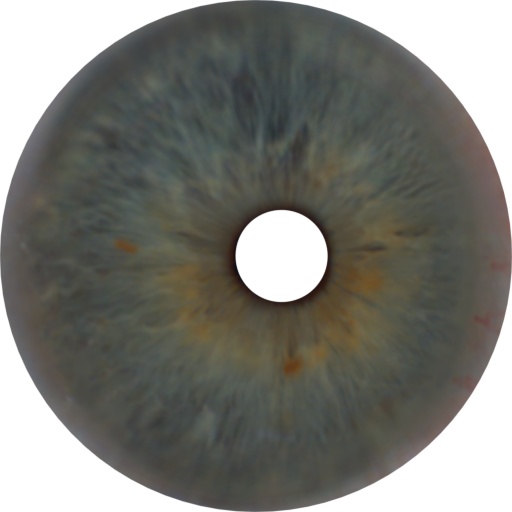}&
\includegraphics[width=0.25\columnwidth]{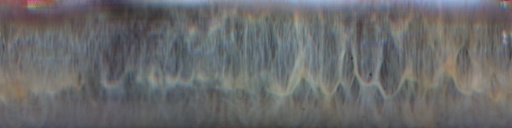}&
\includegraphics[width=0.062\columnwidth]{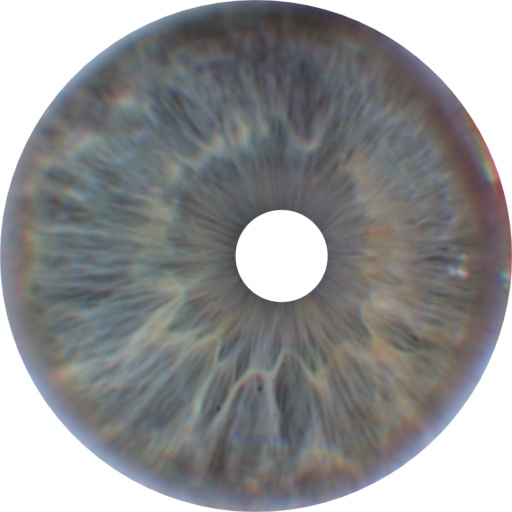}&
\includegraphics[width=0.25\columnwidth]{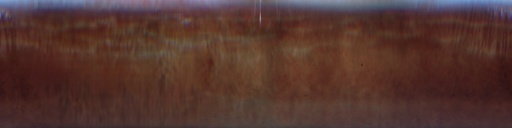}&
\includegraphics[width=0.062\columnwidth]{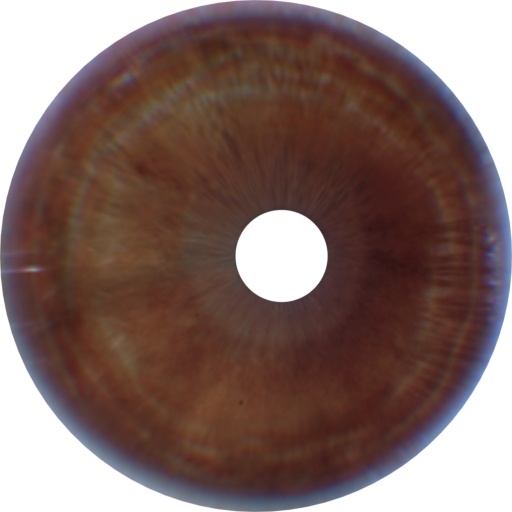}\\
\textbf{d} &
\includegraphics[width=0.25\columnwidth]{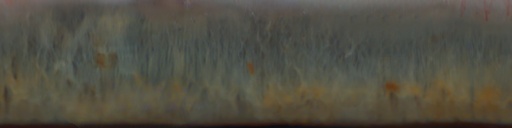}&
\includegraphics[width=0.062\columnwidth]{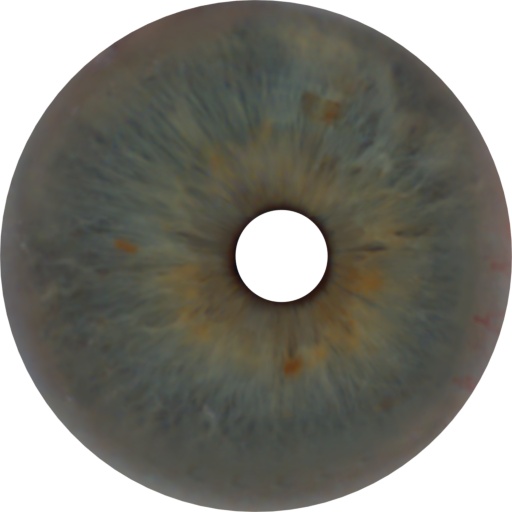}&
\includegraphics[width=0.25\columnwidth]{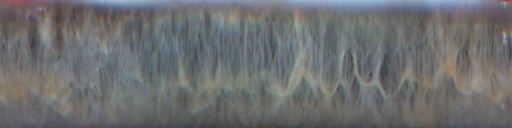}&
\includegraphics[width=0.062\columnwidth]{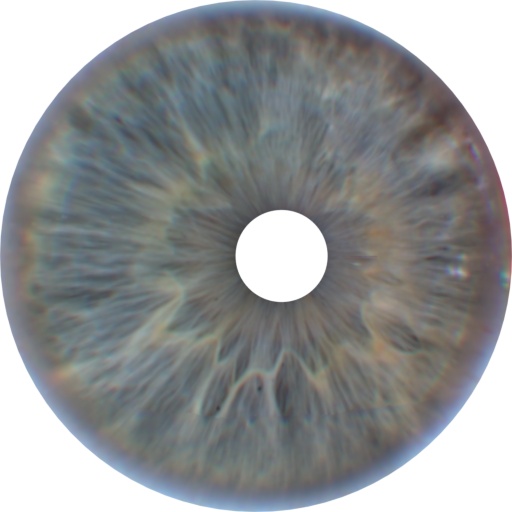}&
\includegraphics[width=0.25\columnwidth]{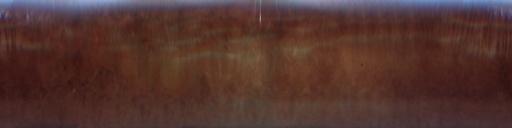}&
\includegraphics[width=0.062\columnwidth]{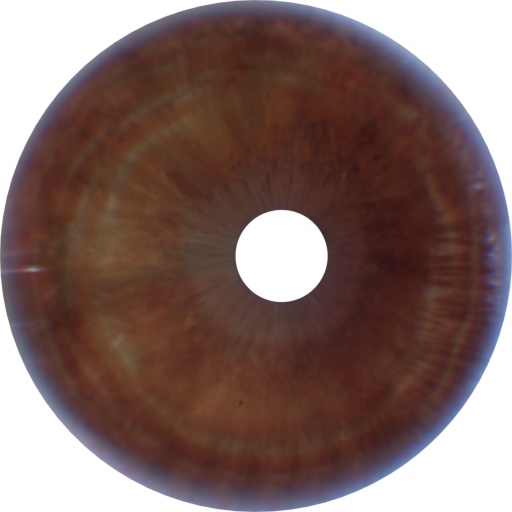}\\
\textbf{e} &
\includegraphics[width=0.25\columnwidth]{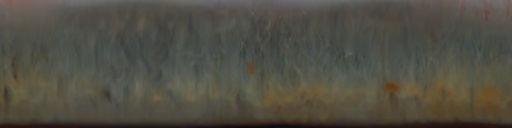}&
\includegraphics[width=0.062\columnwidth]{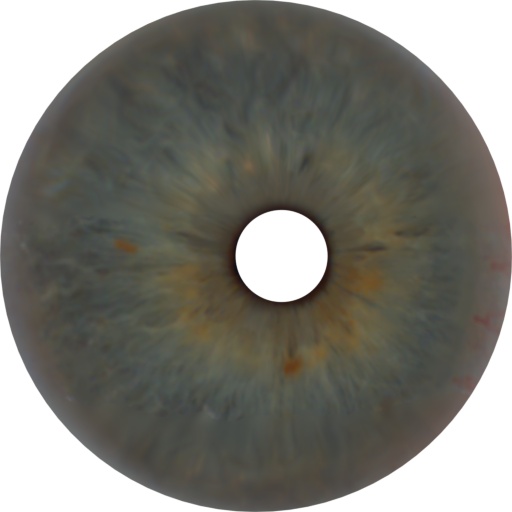}&
\includegraphics[width=0.25\columnwidth]{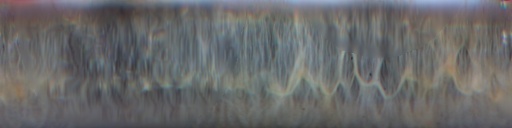}&
\includegraphics[width=0.062\columnwidth]{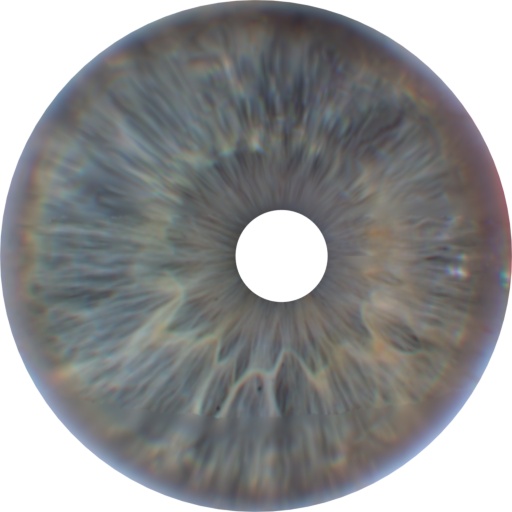}&
\includegraphics[width=0.25\columnwidth]{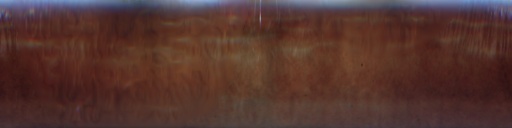}&
\includegraphics[width=0.062\columnwidth]{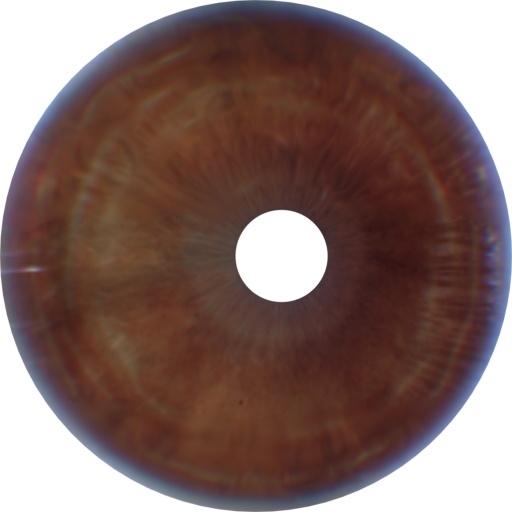}\\
\textbf{f} &
\includegraphics[width=0.25\columnwidth]{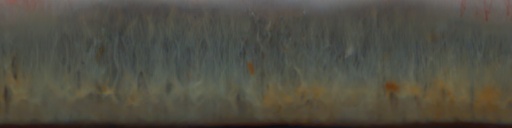}&
\includegraphics[width=0.062\columnwidth]{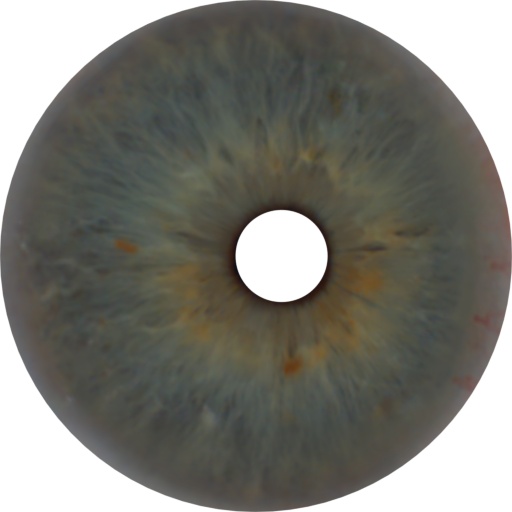}&
\includegraphics[width=0.25\columnwidth]{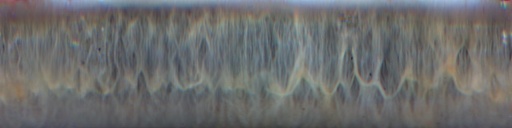}&
\includegraphics[width=0.062\columnwidth]{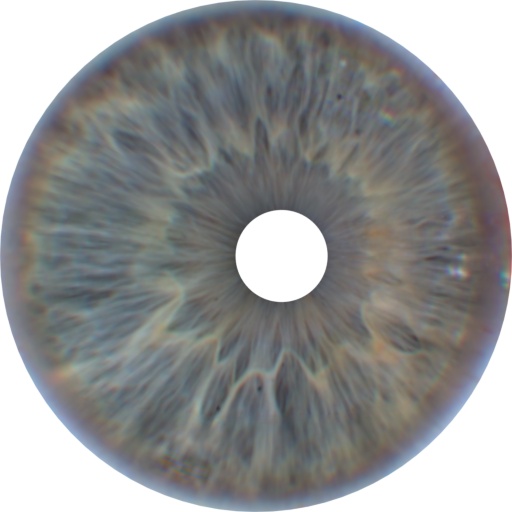}&
\includegraphics[width=0.25\columnwidth]{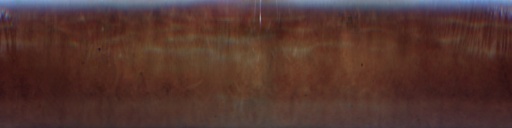}&
\includegraphics[width=0.062\columnwidth]{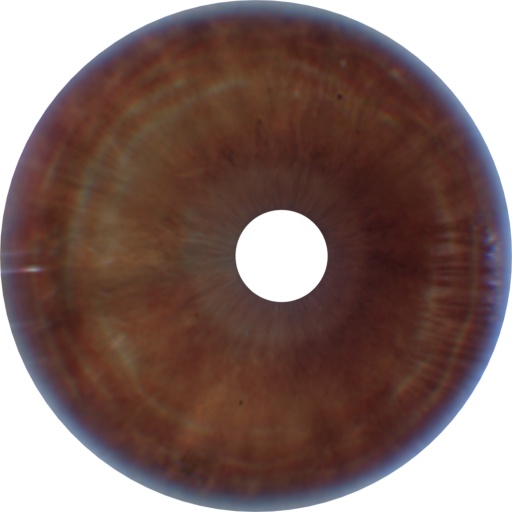}\\
\textbf{g} &
\includegraphics[width=0.25\columnwidth]{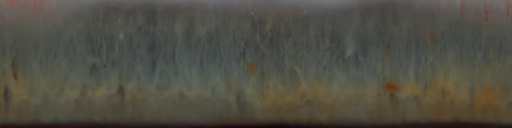}&
\includegraphics[width=0.062\columnwidth]{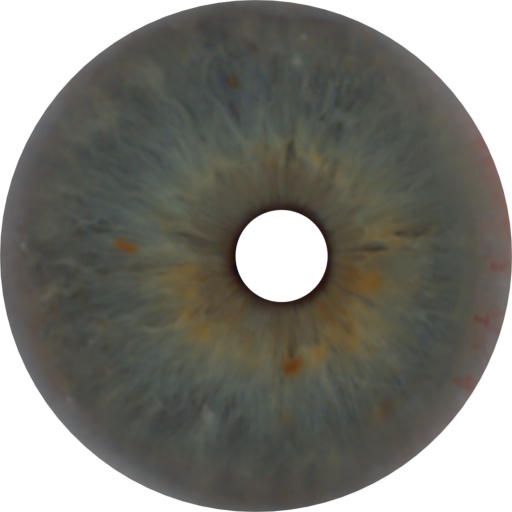}&
\includegraphics[width=0.25\columnwidth]{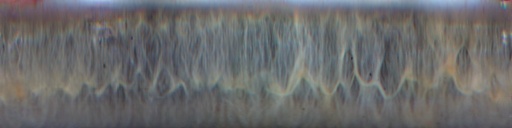}&
\includegraphics[width=0.062\columnwidth]{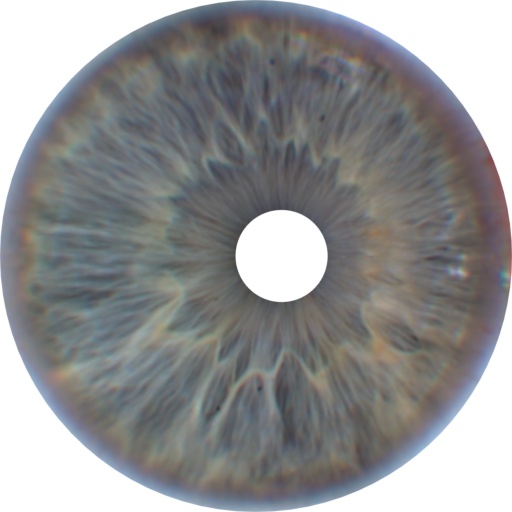}&
\includegraphics[width=0.25\columnwidth]{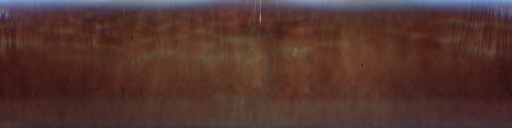}&
\includegraphics[width=0.062\columnwidth]{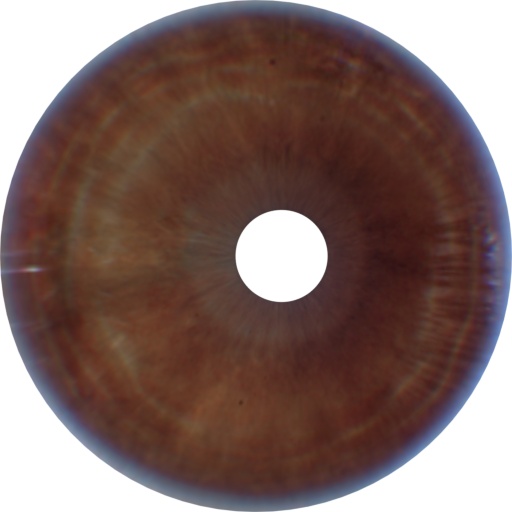}\\
\textbf{h} &
\includegraphics[width=0.25\columnwidth]{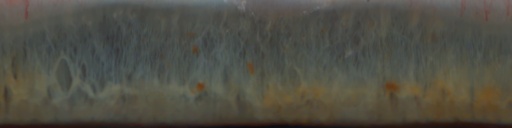}&
\includegraphics[width=0.062\columnwidth]{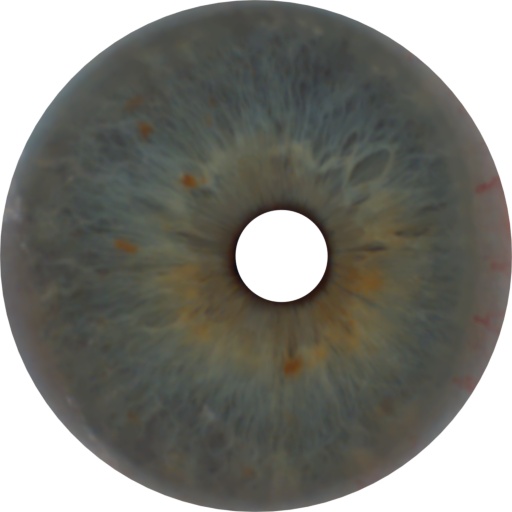}&
\includegraphics[width=0.25\columnwidth]{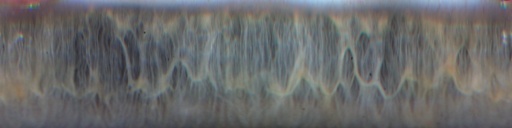}&
\includegraphics[width=0.062\columnwidth]{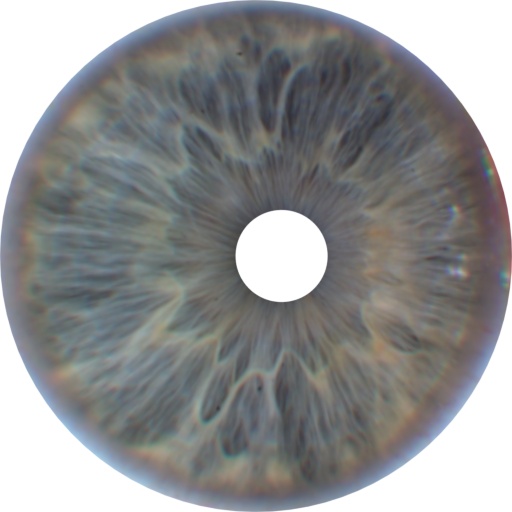}&
\includegraphics[width=0.25\columnwidth]{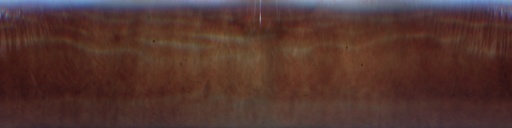}&
\includegraphics[width=0.062\columnwidth]{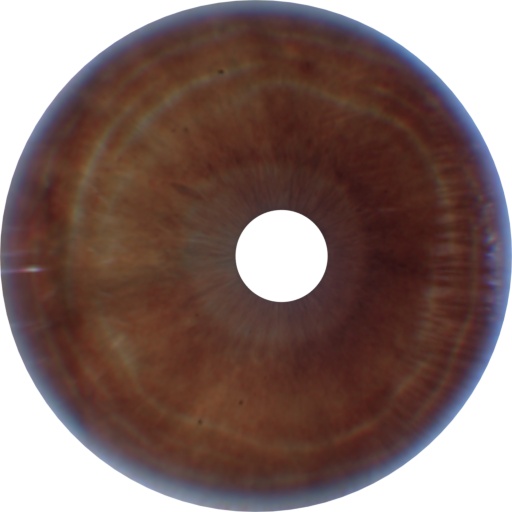}\\
\end{tabular}

\caption{Qualitative comparison of the inpainting: $\textbf{a}$ Masked input $\X{0}$ for validation mask parameter $P_4$ and outputs $\Y{0}$ for $\textbf{b}$ Partial Convolution \cite{liu2018}, $\textbf{c}$ DeepFill v1 \cite{yu2018generative}, $\textbf{d}$ DeepFill v2 \cite{yu2019free}, $\textbf{e}$ HiFill \cite{yi2020contextual}, $\textbf{f}$ \OursA{}, $\textbf{g}$ \OursB{}, and $\textbf{h}$ ground truth $\TexColor$.}%
\label{fig:inpainting_comparison}%
\end{figure}
	
We conducted a comparison using a selection of inpainting models \cite{yu2018generative, yu2019free, yi2020contextual} with comparable complexity. We converted them to run on the same PyTorch version as our models and adapted them to operate on the rectangular texture where necessary, we provide the source code along with the source code of our networks. The models were trained from scratch, using their respective loss function and reported learning rates, using the Retrain data set with the same masks to allow a fair comparison. We observed that they benefit from additional epochs, presumably due to the larger discriminator networks, and trained them with the same schedule but with 120 instead of 80 epochs per phase to avoid a disadvantage.

Example results are shown in Fig. \ref{fig:inpainting_comparison} and quantitative results in Table \ref{table:inpainting_comparison} where we also include the improved color image difference (iCID) \cite{preiss2014color} metric for comparison. The iCID metric is a perceptual image difference metric with a focus on color consistency, which is particularly important for the use case of the digital ocular prosthesis design where the prosthesis has to match the iris color of the healthy eye well. We also compare the parameter count and floating point operations (FLOP), as reported by the DeepSpeed package, where we observe that our deeper network architecture reduces the amount of parameters significantly but the FLOP only slightly. For almost all metrics our models achieve the best results, only for the iCID metric the HiFill \cite{yi2020contextual} network achieves a 5\% smaller value at 47\% more parameters compared to \OursB{}.

\paragraph{Post-processing}
To further ensure color consistency and because we observed that our model tends to under-reproduce the contrast of features towards the average, we apply a simple post-processing scheme. Under the assumption that the variance of the structures should be similar in the regions of the iris we compute the variance of the inpainted area and of the original image, and scale the variance of the inpainted area to match the variance of the original area.

\subsection{Ablation study}
Table \ref{table:inpainting_results} shows an overview of the results of the different modifications to the network and loss function. We observed that it is possible to reduce the number of parameters by 94.4\% from $25.77 \times 10^{6}$ to $1.67 \times 10^{6}$ without reducing the output quality. Our modifications of the model add only $0.18 \times 10^{6}$ parameters but reduce the loss by 5.6\% and the FID by 12.9\%. Combined with the changes to the loss function and retraining step, the FID is reduced by 38.7\% compared to the initial setup.
To confirm the positive impact of some of our choices we conducted additional experiments.

\paragraph{Retrain and loss terms}

\begin{figure}%
\centering
\setlength\tabcolsep{0.1em}
\begin{tabular}{m{0.03\columnwidth} m{0.25\columnwidth} m{0.062\columnwidth} m{0.25\columnwidth} m{0.062\columnwidth} m{0.25\columnwidth} m{0.062\columnwidth}}
\textbf{a} &
\includegraphics[width=0.25\columnwidth]{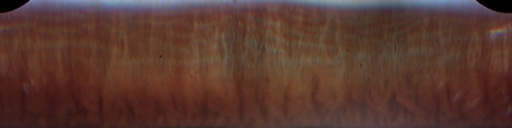}&
\includegraphics[width=0.062\columnwidth]{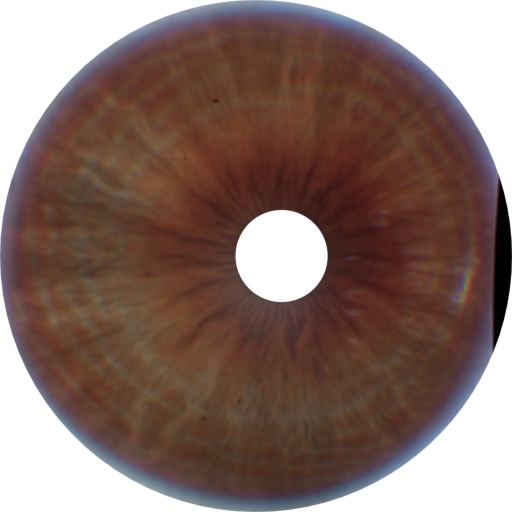}&
\includegraphics[width=0.25\columnwidth]{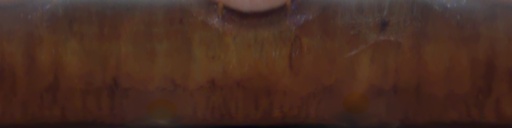}&
\includegraphics[width=0.062\columnwidth]{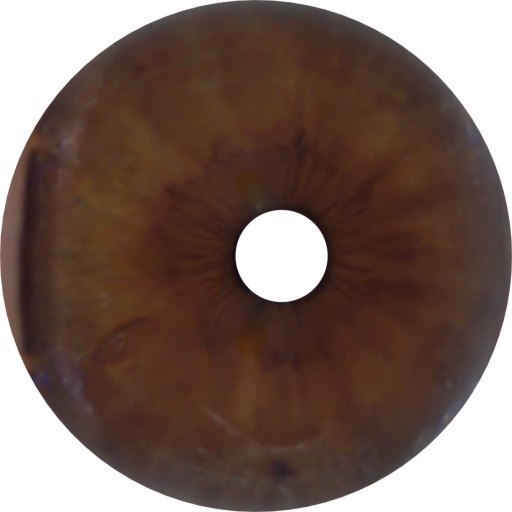}&
\includegraphics[width=0.25\columnwidth]{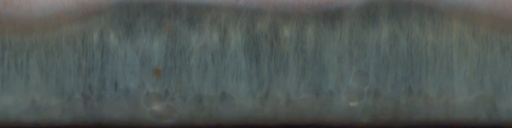}&
\includegraphics[width=0.062\columnwidth]{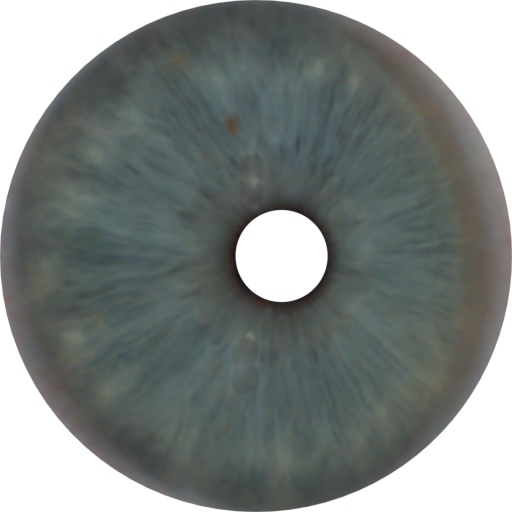}\\
\textbf{b} &
\includegraphics[width=0.25\columnwidth]{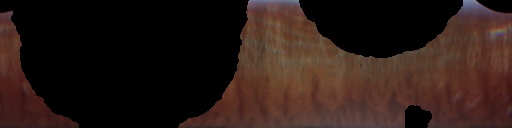}&
\includegraphics[width=0.062\columnwidth]{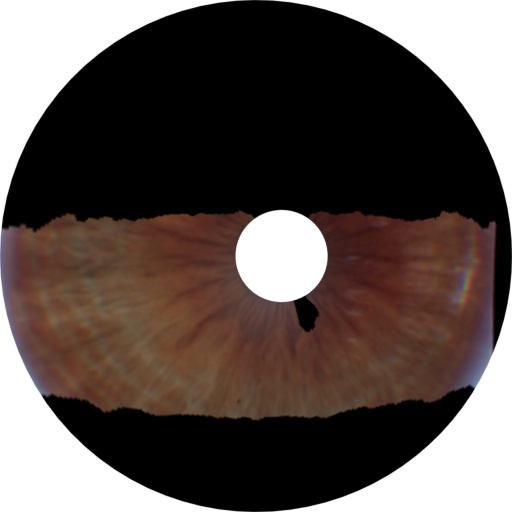}&
\includegraphics[width=0.25\columnwidth]{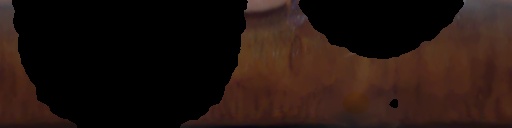}&
\includegraphics[width=0.062\columnwidth]{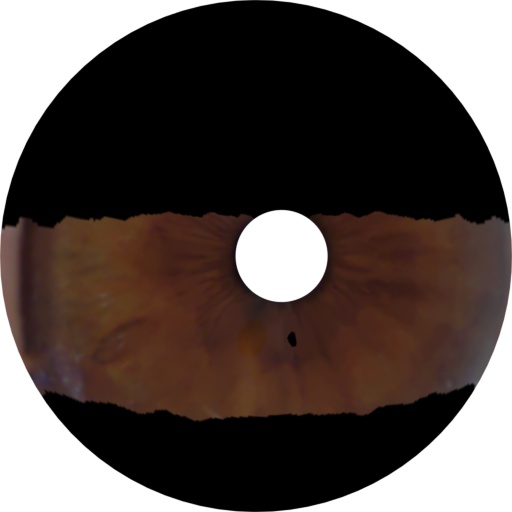}&
\includegraphics[width=0.25\columnwidth]{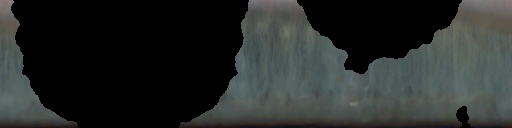}&
\includegraphics[width=0.062\columnwidth]{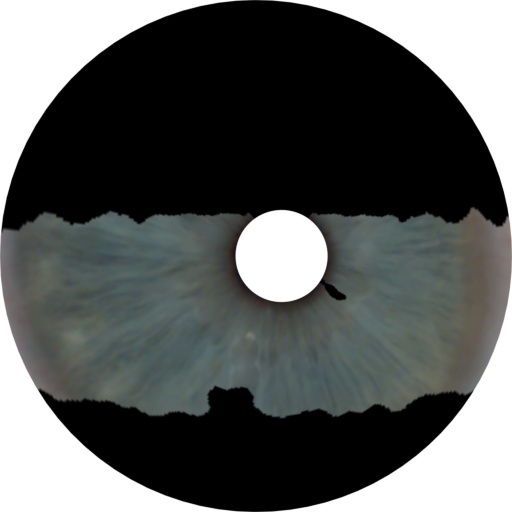}\\
\textbf{c} &
\includegraphics[width=0.25\columnwidth]{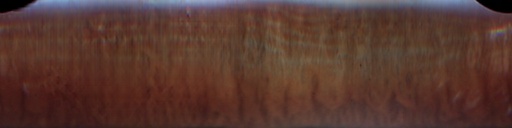}&
\includegraphics[width=0.062\columnwidth]{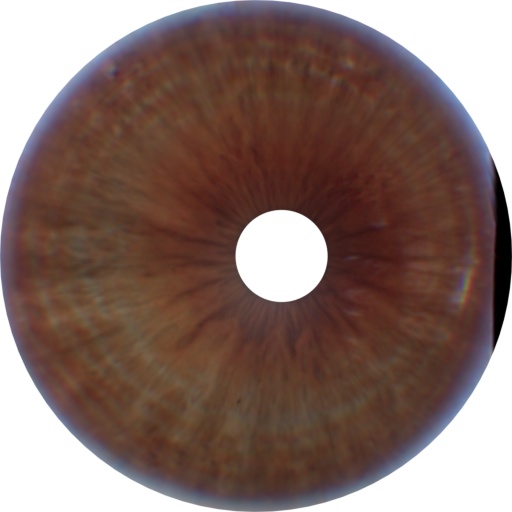}&
\includegraphics[width=0.25\columnwidth]{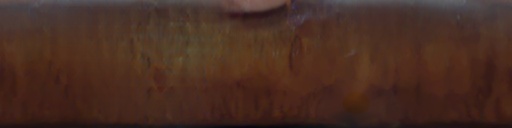}&
\includegraphics[width=0.062\columnwidth]{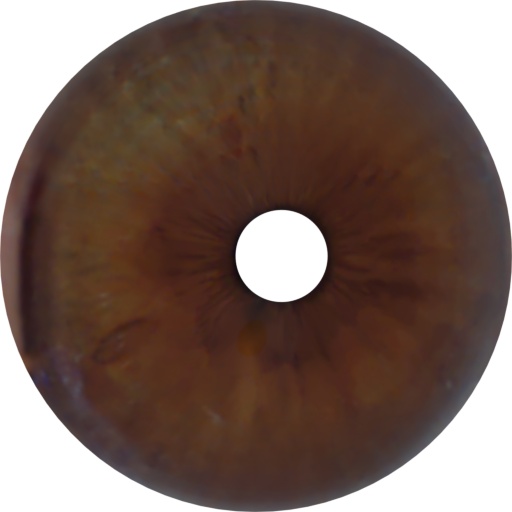}&
\includegraphics[width=0.25\columnwidth]{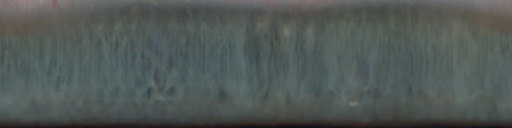}&
\includegraphics[width=0.062\columnwidth]{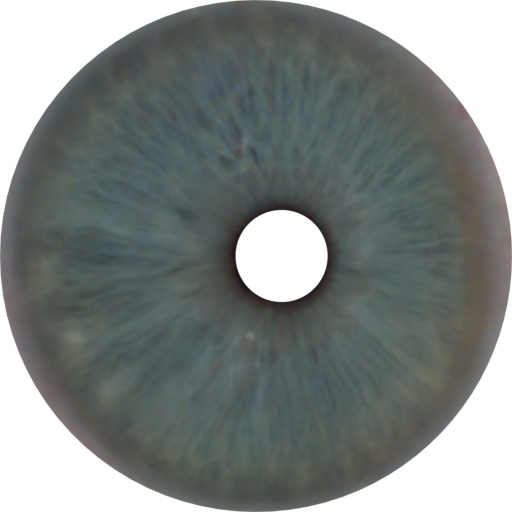}\\
\textbf{d} &
\includegraphics[width=0.25\columnwidth]{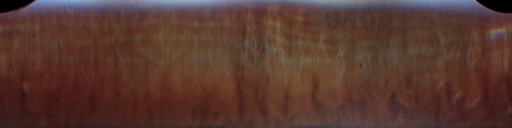}&
\includegraphics[width=0.062\columnwidth]{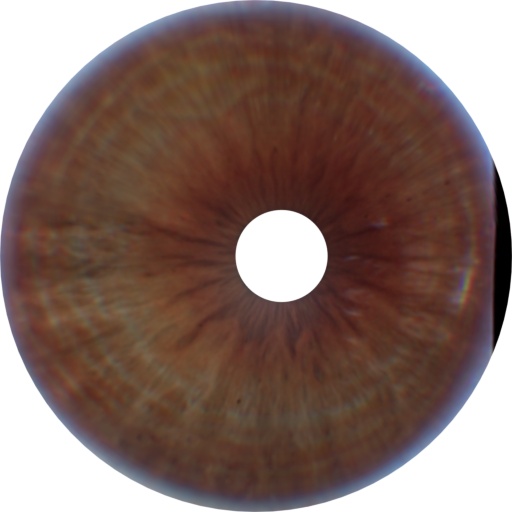}&
\includegraphics[width=0.25\columnwidth]{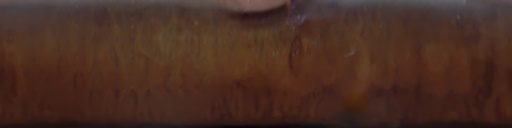}&
\includegraphics[width=0.062\columnwidth]{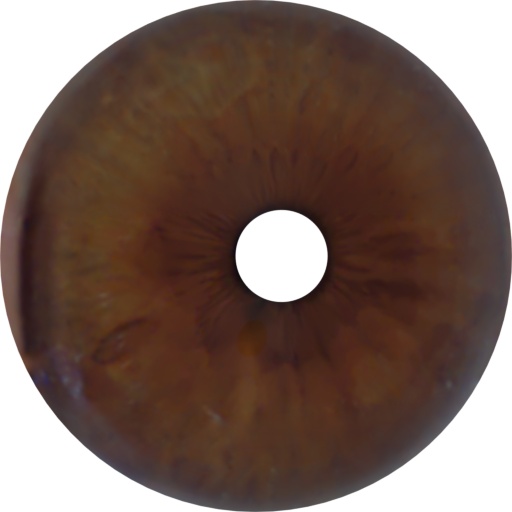}&
\includegraphics[width=0.25\columnwidth]{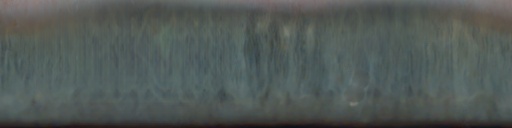}&
\includegraphics[width=0.062\columnwidth]{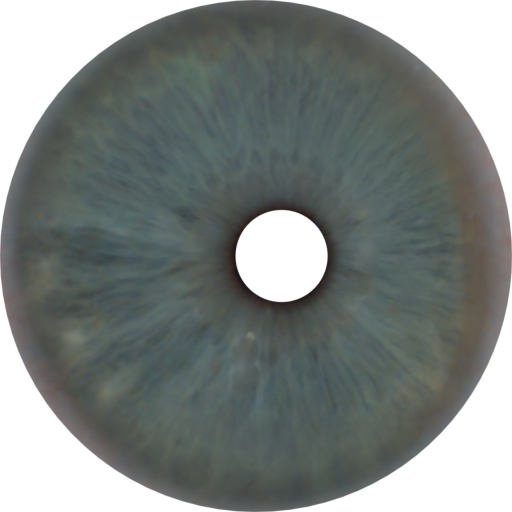}\\
\textbf{e} &
\includegraphics[width=0.25\columnwidth]{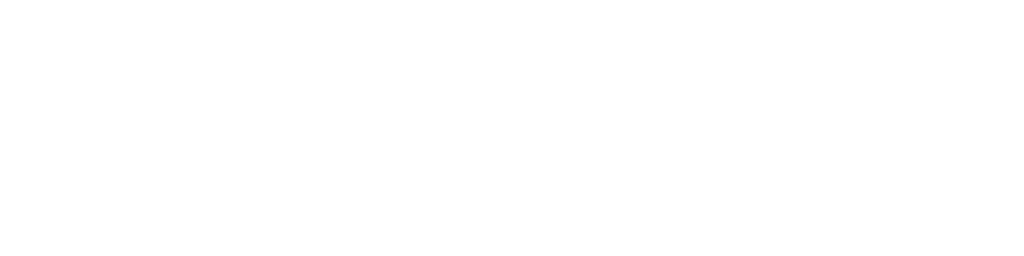}&
&
\includegraphics[width=0.25\columnwidth]{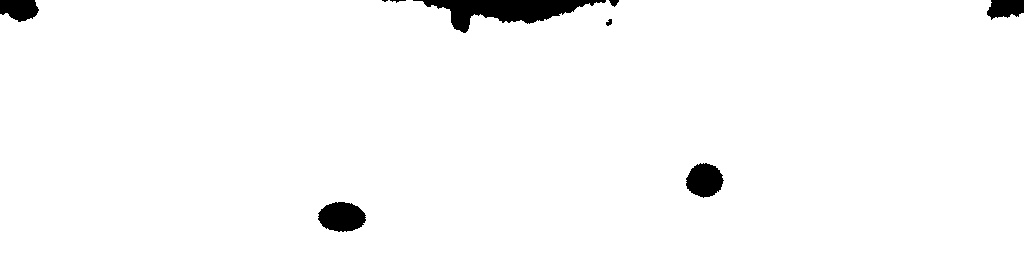}&
&
\includegraphics[width=0.25\columnwidth]{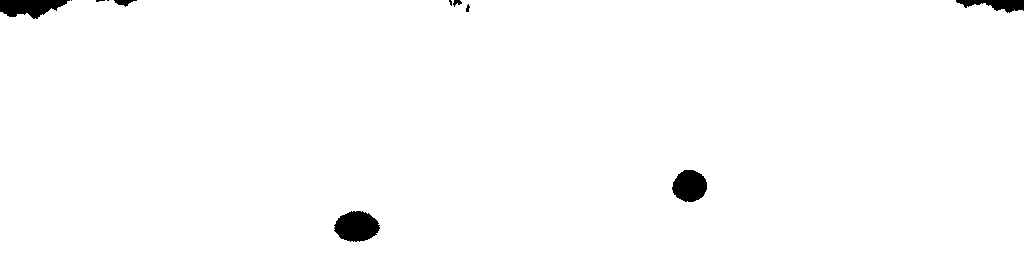}&
\\
\textbf{f} &
\includegraphics[width=0.25\columnwidth]{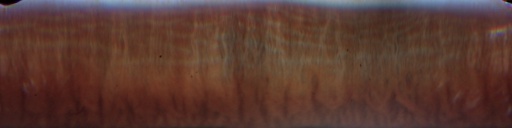}&
\includegraphics[width=0.062\columnwidth]{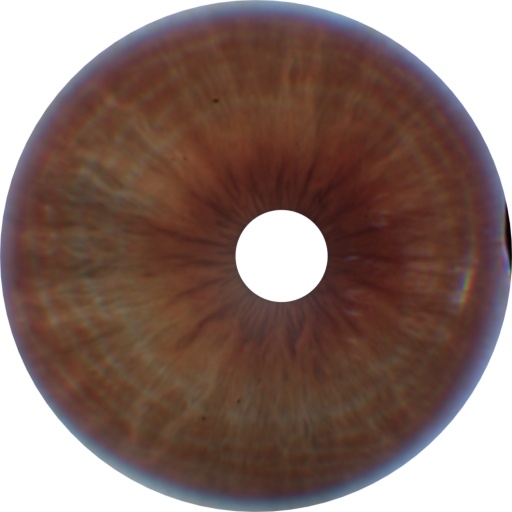}&
\includegraphics[width=0.25\columnwidth]{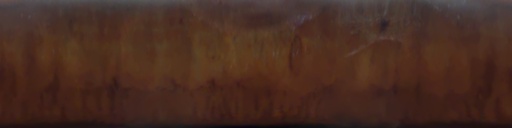}&
\includegraphics[width=0.062\columnwidth]{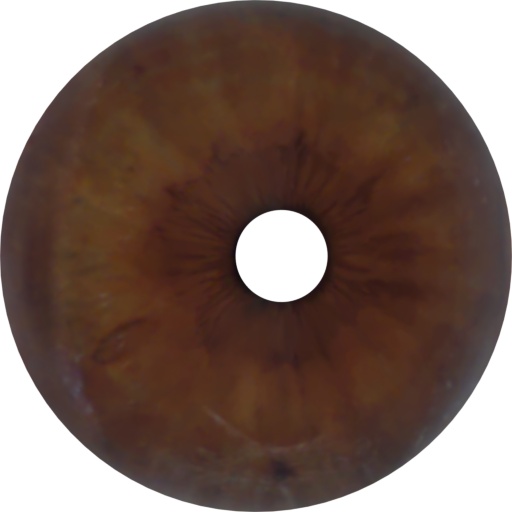}&
\includegraphics[width=0.25\columnwidth]{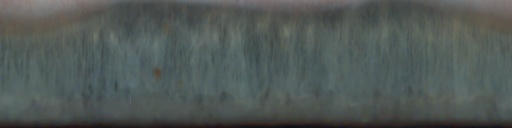}&
\includegraphics[width=0.062\columnwidth]{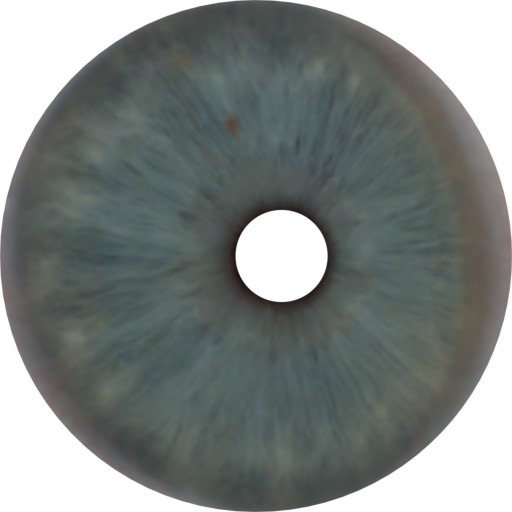}\\
\textbf{g} &
\includegraphics[width=0.25\columnwidth]{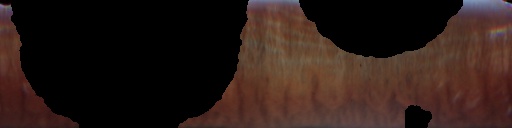}&
\includegraphics[width=0.062\columnwidth]{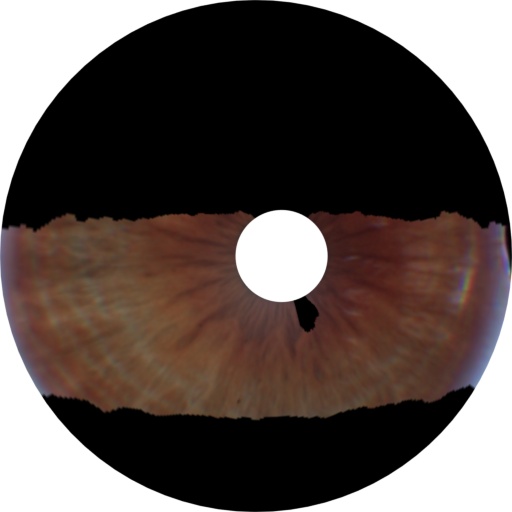}&
\includegraphics[width=0.25\columnwidth]{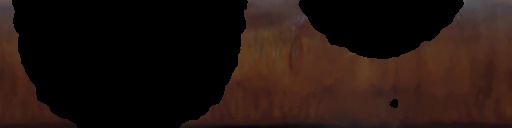}&
\includegraphics[width=0.062\columnwidth]{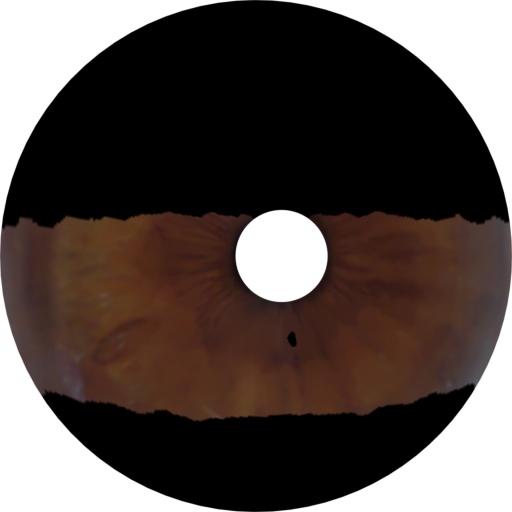}&
\includegraphics[width=0.25\columnwidth]{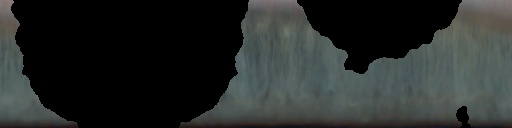}&
\includegraphics[width=0.062\columnwidth]{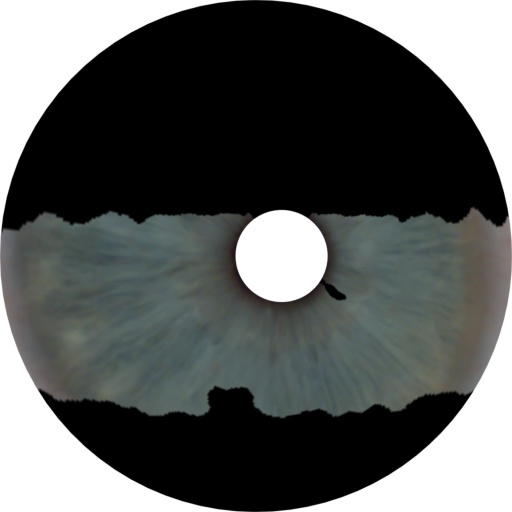}\\
\textbf{h} &
\includegraphics[width=0.25\columnwidth]{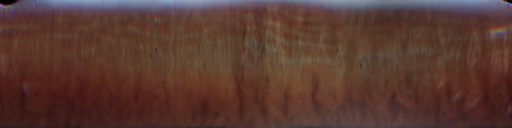}&
\includegraphics[width=0.062\columnwidth]{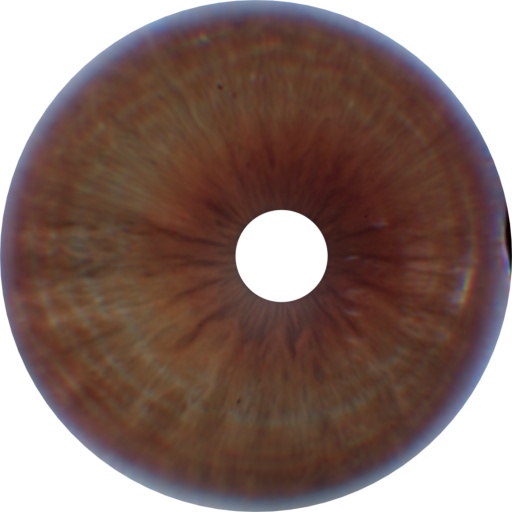}&
\includegraphics[width=0.25\columnwidth]{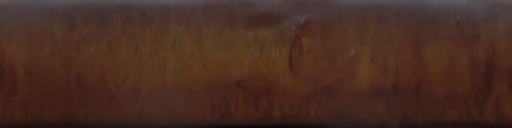}&
\includegraphics[width=0.062\columnwidth]{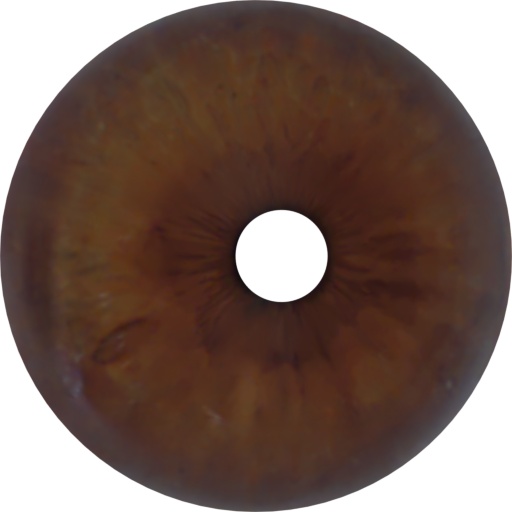}&
\includegraphics[width=0.25\columnwidth]{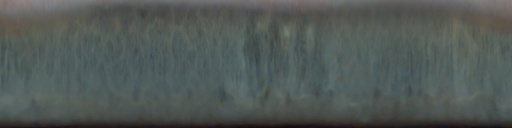}&
\includegraphics[width=0.062\columnwidth]{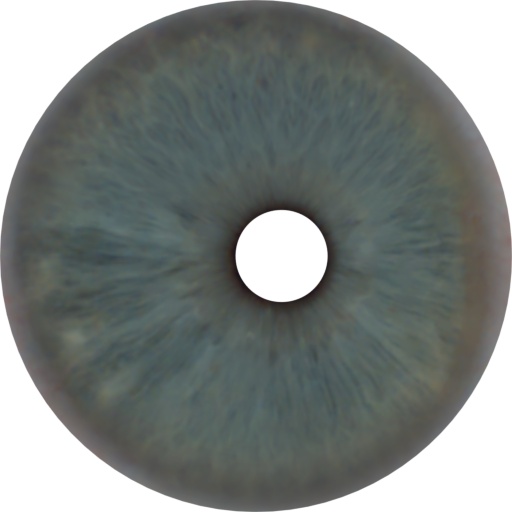}\\
\textbf{i} &
\includegraphics[width=0.25\columnwidth]{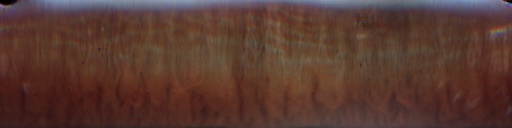}&
\includegraphics[width=0.062\columnwidth]{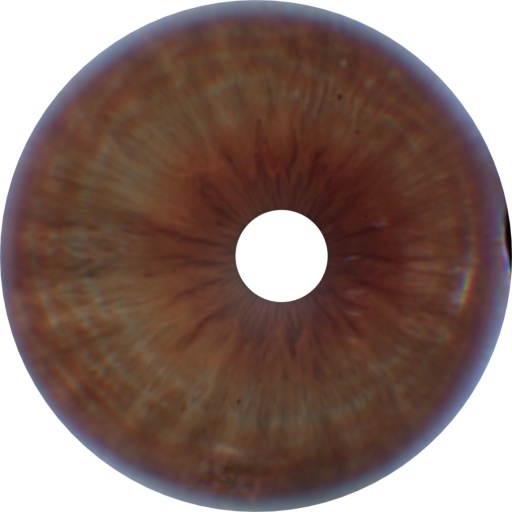}&
\includegraphics[width=0.25\columnwidth]{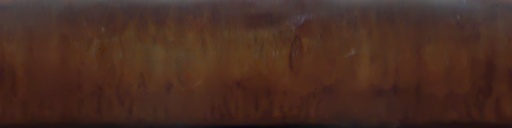}&
\includegraphics[width=0.062\columnwidth]{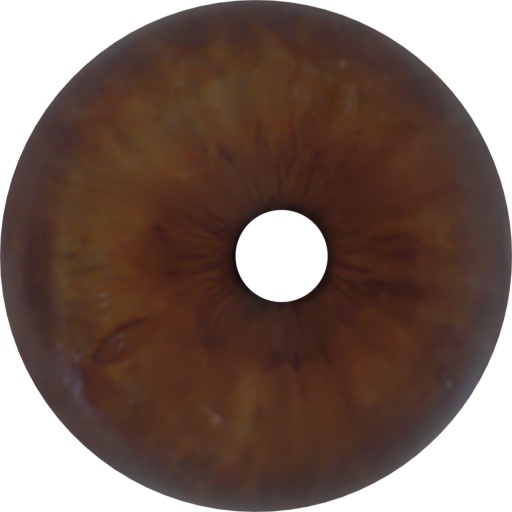}&
\includegraphics[width=0.25\columnwidth]{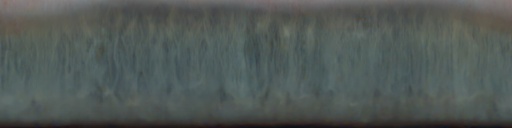}&
\includegraphics[width=0.062\columnwidth]{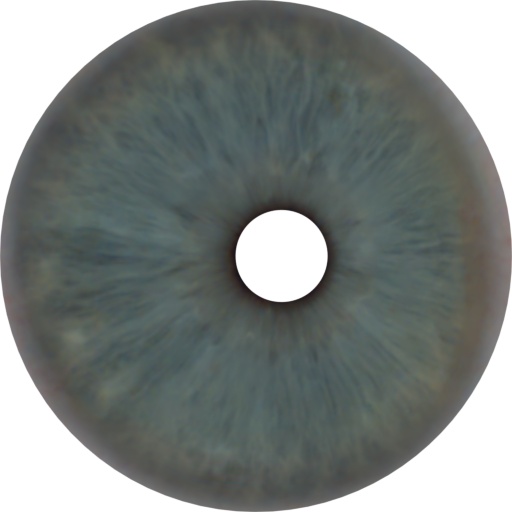}\\
\end{tabular}

\caption{Qualitative comparison for the influence of the loss terms and Retrain data set.
Top to bottom: \textbf{a} Ground truth of the original data set, note the black gaps in the corners of the textures (left), resulting from the iris reaching out of frame, and clearly visible eye lid (center).
\textbf{b} masked input and output for \textbf{c} Partial Convolution\cite{liu2018} and  \textbf{d} \Base\ show the improvement due to the $\LossSW$ loss term, note that both models learn to continue the gap in the left texture.
\textbf{e} valid mask $\MaskValid$ used to remove these artifacts and \textbf{f} ground truth of the Retrain data set, where e.g. the eye lid is almost entirely removed.
\textbf{g} masked input and outputs for the \OursA{} model \textbf{h} without and \textbf{i} with the GAN loss term $\LossGAN$ that adds larger, higher contrast structures.}
\label{fig:inpainting_retrain_gan}
\end{figure}

We want to verify whether the two-stage training and choice of loss terms have the desired benefit on the inpainting procedure.
Table \ref{table:inpainting_results} shows the quantitative impact of using the Retrain data set as well as using the $\LossSW$ and $\LossGAN$ loss terms, the visual impact is shown in Figure \ref{fig:inpainting_retrain_gan}. We can see that the samples of the Retrain data set contain fewer or less pronounced undesired features, without introducing new ones.

We assume that excluding the artifacts in the Retrain data set makes the models learn a distribution that is closer to the true distribution of the iris textures.
To verify this we used a model trained on the original data set to inpaint the validation data of the Retrain data set. The average loss is 0.312 which is only a marginal improvement compared to the average loss of 0.316 for inpainting the validation data of the original data set. The same model trained on the Retrain data set achieves an average loss of 0.293 on the validation data of the Retrain data set.

As also seen from Table \ref{table:inpainting_results} using the $\LossSW$ term decreases the FID score significantly but not the LPIPS results. Given the similarity in the computation of the $\LossSW$ term and the FID we want to validate that the better FID score corresponds to a better result. From the visual outputs shown in Figure \ref{fig:inpainting_retrain_gan} it becomes apparent that the model struggles to produce convincing structures deep inside the hole if trained with the Gram style loss term $\LossGram$, confirming the correlation between the improvement of the metric and the quality of the output.

Adding the $\LossGAN$ term does, as shown in Table \ref{table:inpainting_results}, again generally reduce the FID score but not the LPIPS metric. Results shown in Fig. \ref{fig:inpainting_retrain_gan} do however demonstrate the effect of $\LossGAN$ steering the network to create larger and higher contrast structures, which is a desirable improvement and justifies using $\LossGAN$.

\paragraph{Filters and fuse layer}

\begin{table}%
\caption{Evaluation of different filter numbers and ratios for encoder and decoder networks, and quantitative comparison of our fuse layer with a naive masking fuse layer. The loss mean and FID percentiles are computed over the last 40 epochs.}
\setlength\tabcolsep{0.5em}
\begin{tabular}{c c c c c c c}
\hline
Variant&
Loss$\downarrow$&
LPIPS$\downarrow$&
FID$\downarrow$&
FID$_2$$\downarrow$&
Param$\downarrow$&
Loss$\cdot$Param$\downarrow$\\
&
Mean&
$50\textsuperscript{th}$&
$50\textsuperscript{th}$&
$50\textsuperscript{th}$&
$10^6$&
\\
\hline
Base$_{32|64}$&
0.325&
0.129&
126.5&
0.317&
0.409&
0.133\\
Base$_{48|48}$&
0.327&
0.129&
121.9&
0.300&
0.457&
0.149\\
Base$_{64|32}$&
0.328&
0.129&
122.2&
0.304&
0.539&
0.177\\
Base$_{64|128}$&
0.310&
0.125&
117.2&
0.296&
1.621&
0.502\\
Base$_{96|96}$&
0.305&
0.124&
121.1&
0.293&
1.807&
0.552\\
\hline
Base$_{32|64}$ + Fuse&
0.320&
0.127&
125.9&
0.315&
0.415&
0.133\\
Base$_{32|64}$+ FN&
0.334&
0.128&
126.1&
0.323&
0.409&
0.136\\
\hline
\end{tabular}

\label{table:inpainting_filters}
\end{table}

To validate our assumptions for choice of filters in the network architecture we compared the output for different filter numbers and ratios.
Table \ref{table:inpainting_filters} shows that networks with a higher number of filters in the decoder are slightly more efficient, measured by a parameter normalized loss, than models that have symmetric or encoder biased filters with similar parameter count.
In order to validate the fuse layer design choice we trained a network with a naive fuse layer $\MatrixX{Y}{FN} = \Mask{0} \odot \X{0} + (\Matrix{1} - \Mask{0}) \odot \Y{0}$ which performed worse, even slightly increasing the loss compared to \BaseA{} without a fuse layer.

	
\section{Super-resolution of iris data}
\label{sec:excursion}

We briefly want to verify our findings by exploring another possible application.
The uniqueness of each iris has long been exploited for the purpose of identification. Because of this iris information is generally classified as biometric data, which often requires a higher level of protection due to regulatory requirements.
These requirements can complicate the data handling in a production workflow, in particular if multiple jurisdictions are involved.
CNNs might allow to anonymize or pseudonymize, and incidentally compress, iris data that is then approximately restored for use in the prosthesis design.

One approach is based on the concept of neural compression, which has already been proposed to encode faces \cite{wang2019scalable}, storing the latent space encoding of the iris. Only access to both the encoded data and the (decoder) model allows to retrieve the (approximated) iris texture. Drawbacks are that the latent space representation is model-specific, making it difficult to use a different, possibly better model, and cannot be visualized without decoding the image.

Another approach is inspired by the use of inpainting techniques for image super-resolution \cite{liu2018}. Here a model is trained with a regular grid mask to reproduce the original texture from effectively a decimated image.
One benefit is that this reduced representation allows a coarse visualization of the iris data without the need for decoding, in the context of the digital artificial eye it could still be used to judge the color match of the iris.
Another is that the data is mask-dependent but not model-specific; a stored decimated image can easily be processed with a newer, better model that was trained with the same mask.

To explore the viability of the second, for our application more useful, approach we created a new, fixed mask and used it to train our inpainting model.

\paragraph{Data, network, and training}

We use a fixed mask $\Mask{SR}$ of size $512 \times 128$ composed of $16 \times 16$ pixel tiles, with only the $2 \times 2$ pixel cores of each tile marked as valid. The idea for using this masking, instead of some other form of pooling like averaging, is to partially preserve the local high-frequency content. The input texture effectively becomes a low-resolution representation of $\TexColor$ with $64 \times 16$ instead of $512 \times 128$ pixels.

We again use the same augmentations, horizontal flip, horizontal roll, vertical skew, and color offset, before applying the mask.

Since the masked input contains far less information compared to the eyelid inpainting we choose a 1 to 4 ratio for the number of filters of the encoder and decoder and increased the number of filters in the decoder, using two configurations \Ours{32}{128} and \Ours{64}{256}.
We use again \Base{} network configurations as a baseline comparison, as well as the $\loss''$ with $\LossSW$ and $\LossGAN$ terms.

We train the models using the same curriculum, optimizers, and settings as for the inpainting, since the mask is static, the difficulty remains constant.

\paragraph{Results}

\begin{figure}%
\setlength\tabcolsep{0.1em}
\begin{tabular}{m{0.03\columnwidth} m{0.25\columnwidth} m{0.062\columnwidth} m{0.25\columnwidth} m{0.062\columnwidth} m{0.25\columnwidth} m{0.062\columnwidth}}
\textbf{a} &
\includegraphics[width=0.25\columnwidth]{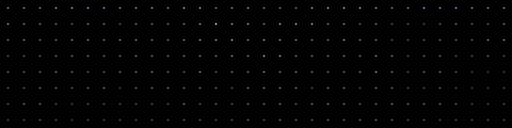}&
\includegraphics[width=0.062\columnwidth]{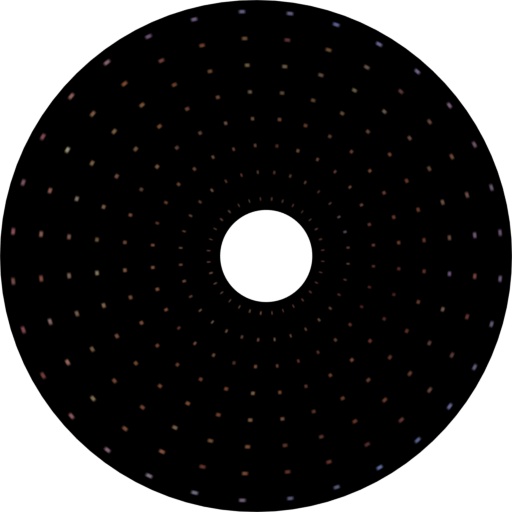}&
\includegraphics[width=0.25\columnwidth]{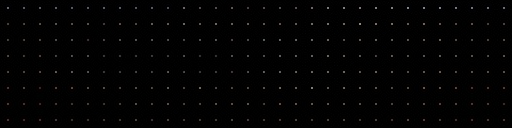}&
\includegraphics[width=0.062\columnwidth]{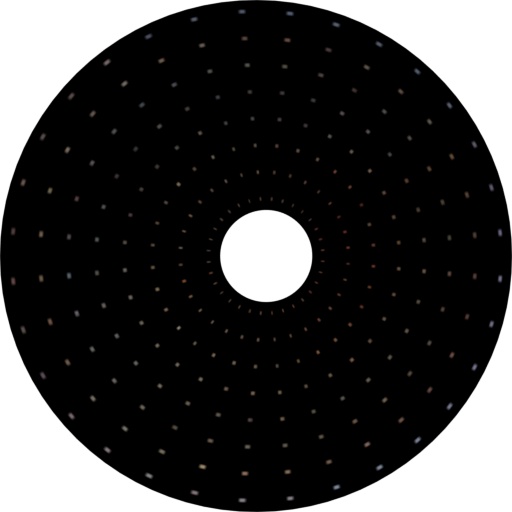}&
\includegraphics[width=0.25\columnwidth]{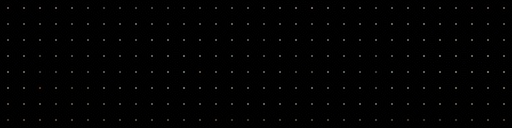}&
\includegraphics[width=0.062\columnwidth]{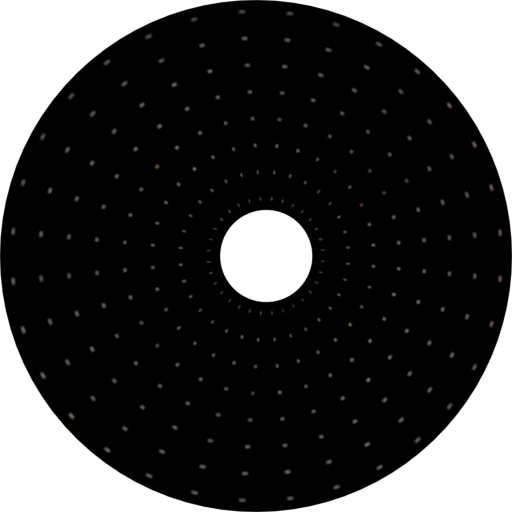}\\
\textbf{b} &
\includegraphics[width=0.25\columnwidth]{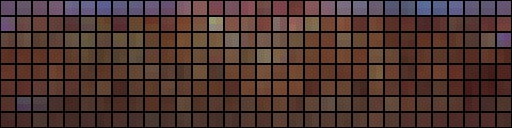}&
\includegraphics[width=0.062\columnwidth]{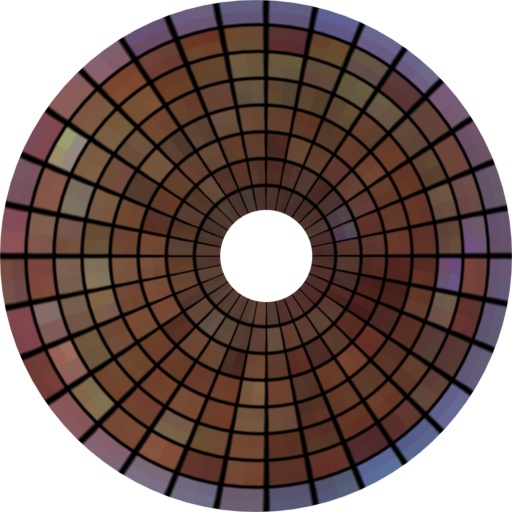}&
\includegraphics[width=0.25\columnwidth]{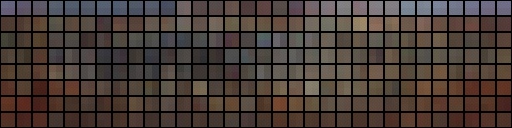}&
\includegraphics[width=0.062\columnwidth]{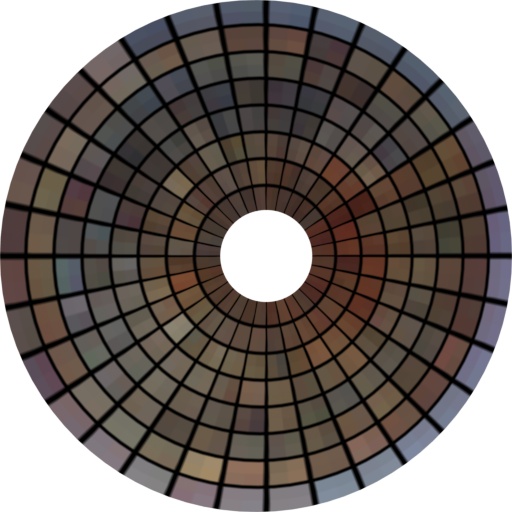}&
\includegraphics[width=0.25\columnwidth]{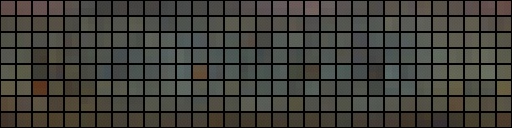}&
\includegraphics[width=0.062\columnwidth]{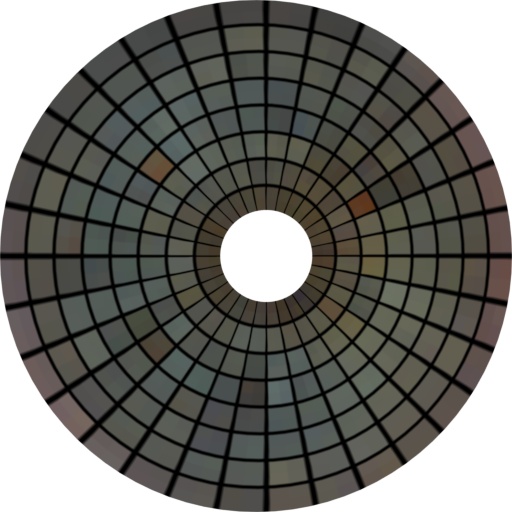}\\
\textbf{c} &
\includegraphics[width=0.25\columnwidth]{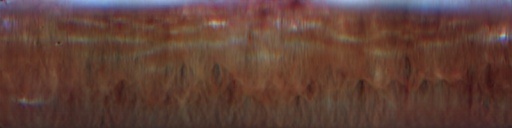}&
\includegraphics[width=0.062\columnwidth]{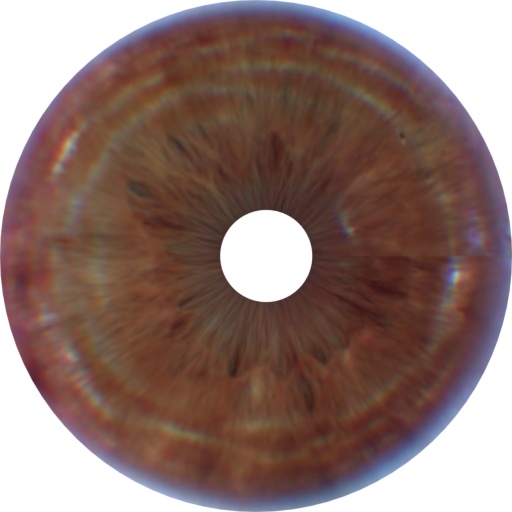}&
\includegraphics[width=0.25\columnwidth]{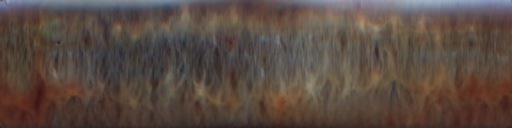}&
\includegraphics[width=0.062\columnwidth]{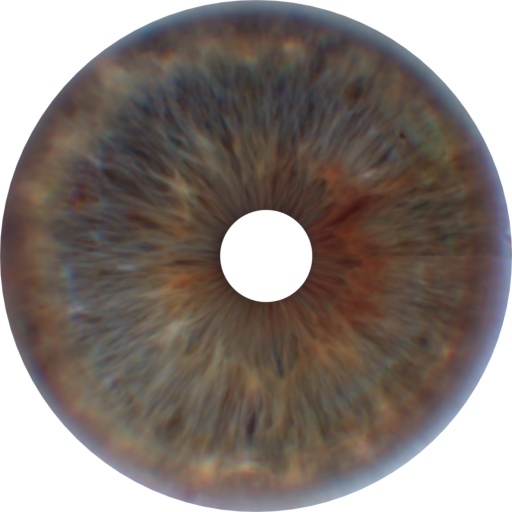}&
\includegraphics[width=0.25\columnwidth]{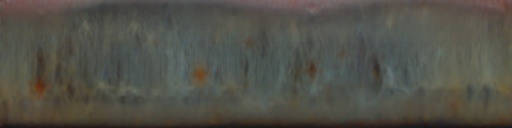}&
\includegraphics[width=0.062\columnwidth]{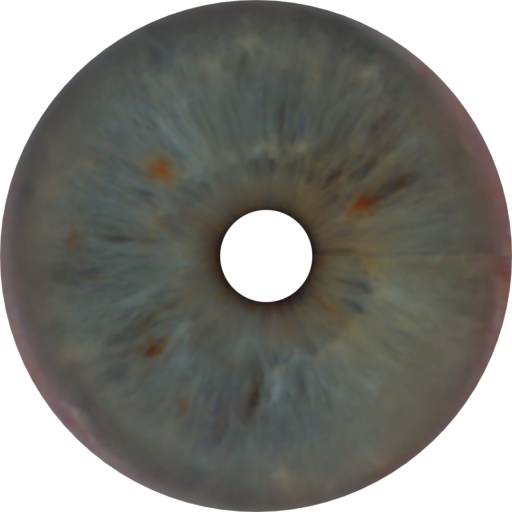}\\
\textbf{d} &
\includegraphics[width=0.25\columnwidth]{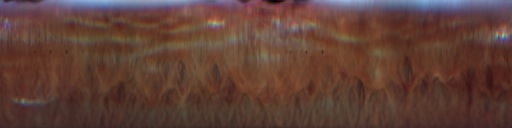}&
\includegraphics[width=0.062\columnwidth]{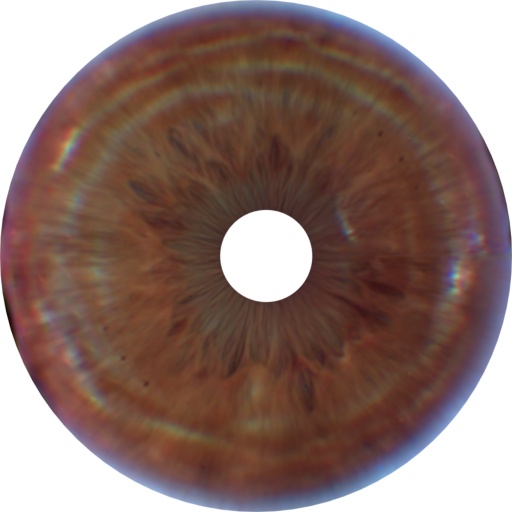}&
\includegraphics[width=0.25\columnwidth]{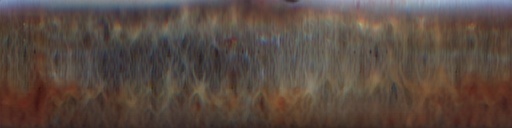}&
\includegraphics[width=0.062\columnwidth]{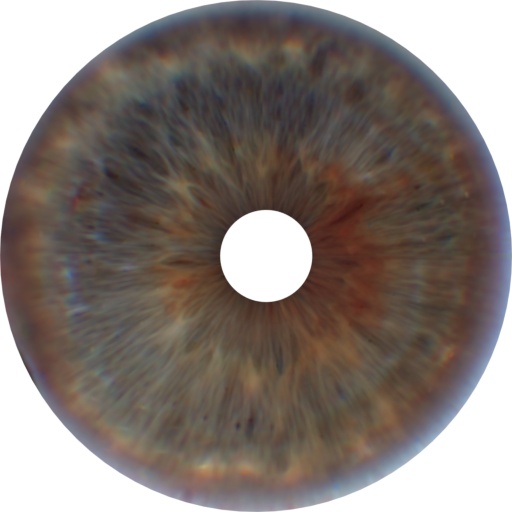}&
\includegraphics[width=0.25\columnwidth]{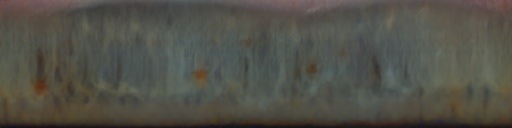}&
\includegraphics[width=0.062\columnwidth]{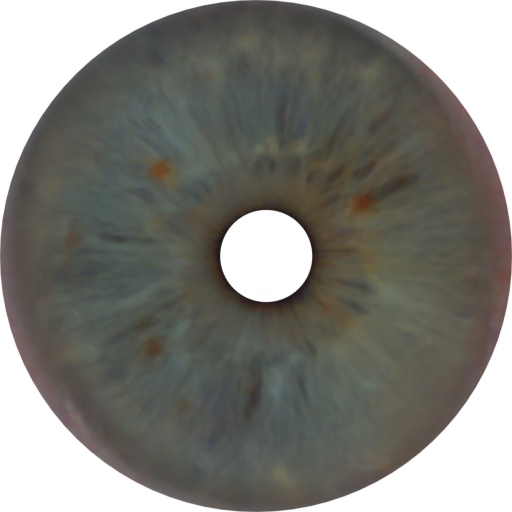}\\
\textbf{e} &
\includegraphics[width=0.25\columnwidth]{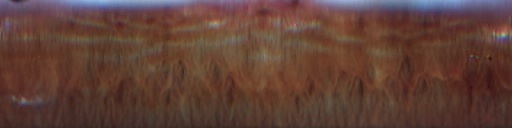}&
\includegraphics[width=0.062\columnwidth]{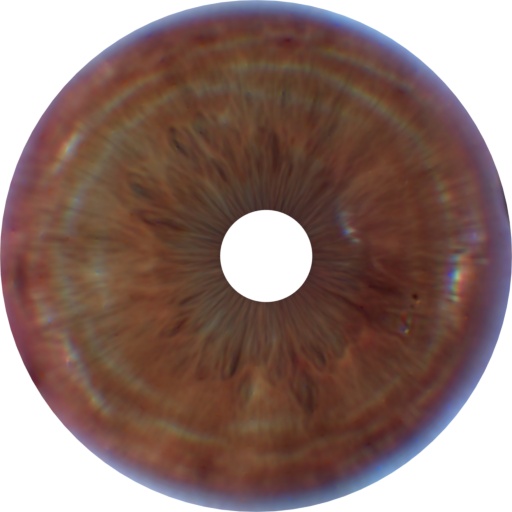}&
\includegraphics[width=0.25\columnwidth]{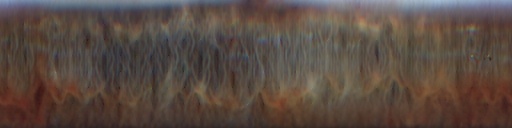}&
\includegraphics[width=0.062\columnwidth]{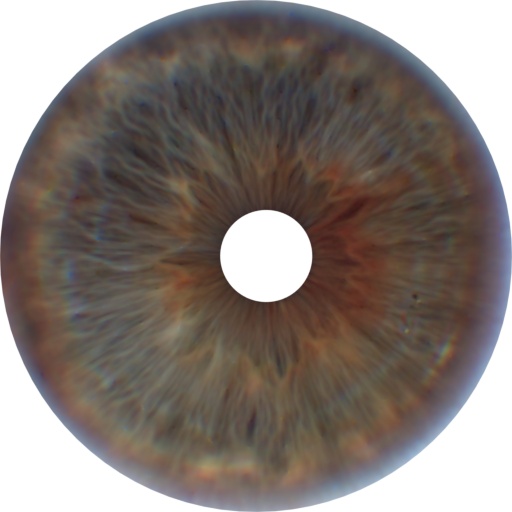}&
\includegraphics[width=0.25\columnwidth]{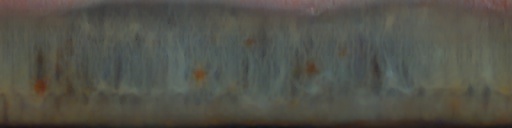}&
\includegraphics[width=0.062\columnwidth]{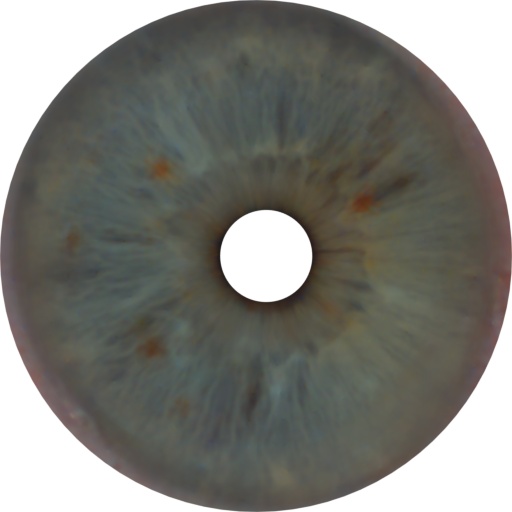}\\
\textbf{f} &
\includegraphics[width=0.25\columnwidth]{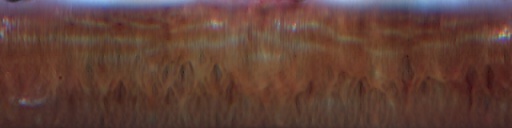}&
\includegraphics[width=0.062\columnwidth]{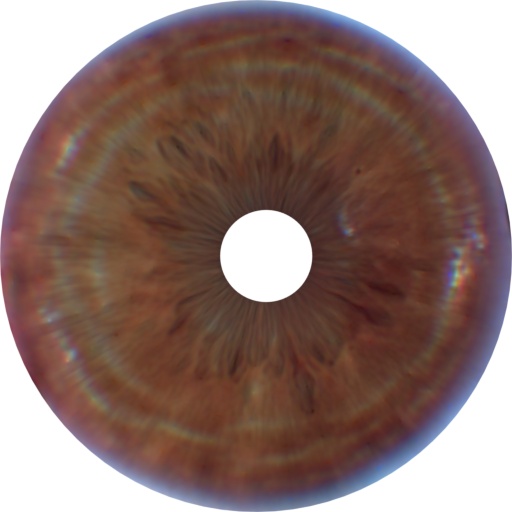}&
\includegraphics[width=0.25\columnwidth]{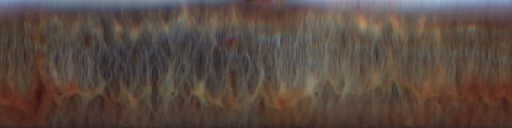}&
\includegraphics[width=0.062\columnwidth]{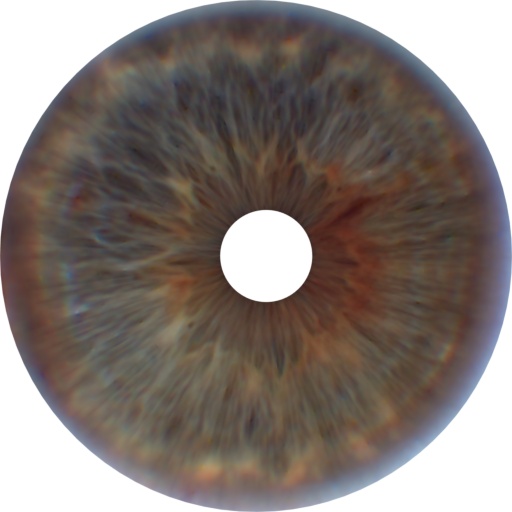}&
\includegraphics[width=0.25\columnwidth]{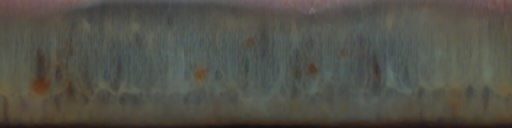}&
\includegraphics[width=0.062\columnwidth]{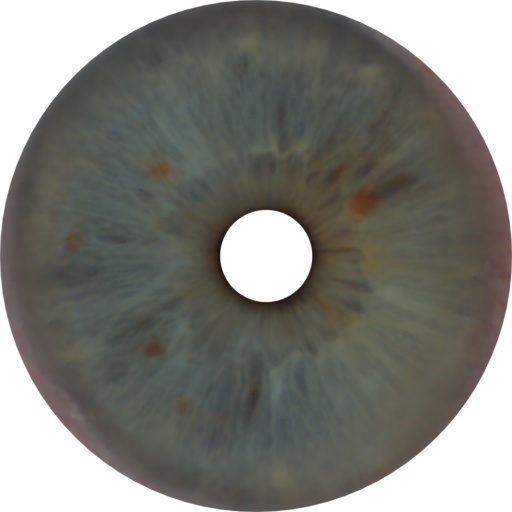}\\
\textbf{g} &
\includegraphics[width=0.25\columnwidth]{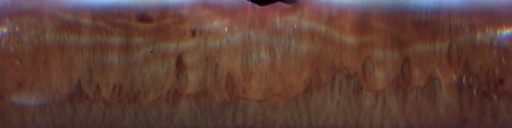}&
\includegraphics[width=0.062\columnwidth]{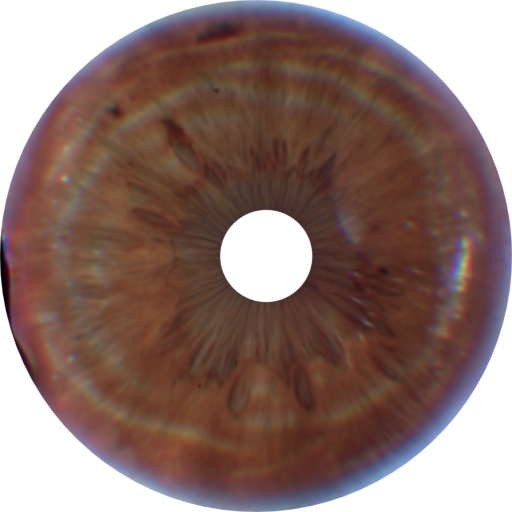}&
\includegraphics[width=0.25\columnwidth]{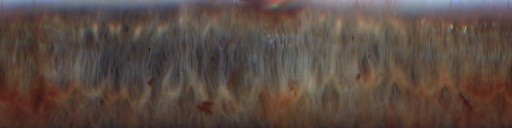}&
\includegraphics[width=0.062\columnwidth]{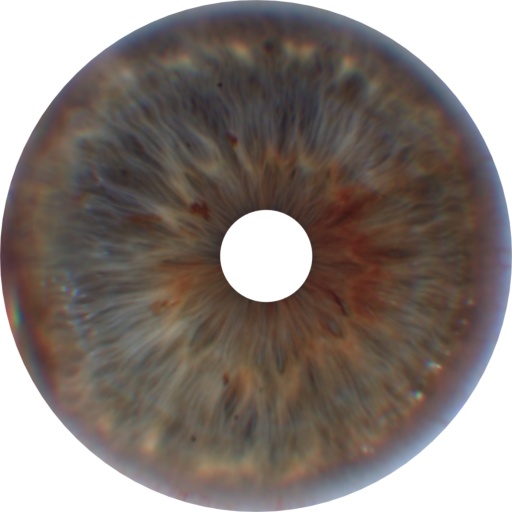}&
\includegraphics[width=0.25\columnwidth]{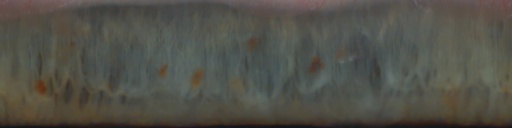}&
\includegraphics[width=0.062\columnwidth]{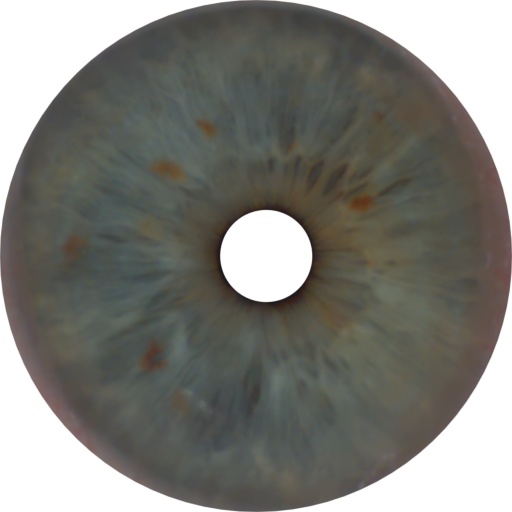}\\
\end{tabular}

\caption{Examples of results of the upsampling with top to bottom: $\textbf{a}$ The tile masked input image $\X{0}$, $\textbf{b}$ a magnified visualization (which was not used for training) of the cores of each tile, the output $\Y{0}$ of $\textbf{c}$ PConv \cite{liu2018}, $\textbf{d}$ \Base{}, $\textbf{e}$ \Ours{32}{128}, and $\textbf{f}$ \Ours{64}{256}, and $\textbf{g}$ ground truth $\TexColor$. Best viewed at a high magnification.}%
\label{fig:upsampling}%
\end{figure}

\begin{table}[tbp]%
\caption{Quantitative results of the upsampling approach. For this kind of mask models using our architecture require additional parameters, but still reach the performance of the \Base{} model using only 18.7\% of the parameters.}
\begin{tabular}{c c c c c c}
\hline
Variant&
Loss$\downarrow$&
LPIPS$\downarrow$&
FID$\downarrow$&
FID$_2$$\downarrow$&
Param$\downarrow$\\
&
Mean&
$50\textsuperscript{th}$&
$50\textsuperscript{th}$&
$50\textsuperscript{th}$&
$10^6$\\
\hline
PConv&
-&
0.284&
199.5&
0.614&
25.780\\
Base&
0.750&
0.279&
172.9&
0.505&
25.780\\
Base$_{64|256}$&
0.754&
0.284&
181.4&
0.557&
4.354\\
Ours$_{32|128}$&
0.742&
0.278&
175.5&
0.544&
1.276\\
Ours$_{64|256}$&
0.739&
0.275&
169.7&
0.523&
4.811\\
\hline
\hline
+$\LossGAN$\\
\hline
Base&
-&
0.278&
159.7&
0.489&
25.780\\
Base$_{64|256}$&
-&
0.281&
179.4&
0.537&
4.354\\
Ours$_{32|128}$&
-&
0.278&
182.2&
0.543&
1.276\\
Ours$_{64|256}$&
-&
0.275&
172.2&
0.510&
4.811\\
\hline
\end{tabular}

\label{table:upsampling}%
\end{table}

Qualitative results are shown in Figure \ref{fig:upsampling}, despite missing 98.4\% of the information the networks are able to restore the original texture with just minor differences. In the use case of the design of artificial eyes small differences might even be desired, as a mirrored carbon copy of the iris can appear unnatural.

A quantitative comparison of the different configurations is shown in Table \ref{table:upsampling}.
We again observe a reduction of the image metrics when using the Sliced Wasserstein loss $\LossSW$ term.
Moreover, our optimized network architecture again reduces the loss and metrics compared to the \Base{} architecture, this provides additional evidence for the improvements in our network architecture.
Note that for this type of mask the circular padding of the encoder does not have any effect, since pixels near texture border remain empty in the shallow layers.

In this case however, adding the adversarial loss $\LossGAN$ yields mixed results, while the FID is reduced for \Base{} and \BaseED{64}{256} it is slightly higher for \Ours{32}{128} and \Ours{64}{256}.


While these results affirm the improvements of our network architecture, the efficiency advantage shrinks due to the larger mask requiring a much larger model capacity.
Viewing this from the perspective of neural compression it creates a certain trade-off, where saving storage space for the data incurs a higher storage cost for the model.
Moreover, it remains to clarify whether this procedure reliably prevents the identification of a person or whether additional variations such as noise are necessary.

\section{Iris displacement texture synthesis}
\label{sec:displacement}

\begin{figure}%
\setlength\tabcolsep{0.1em}
\begin{tabular}{m{0.12\columnwidth} m{0.3\columnwidth} m{0.12\columnwidth} m{0.3\columnwidth} m{0.12\columnwidth}}
\includegraphics[width=0.12\columnwidth]{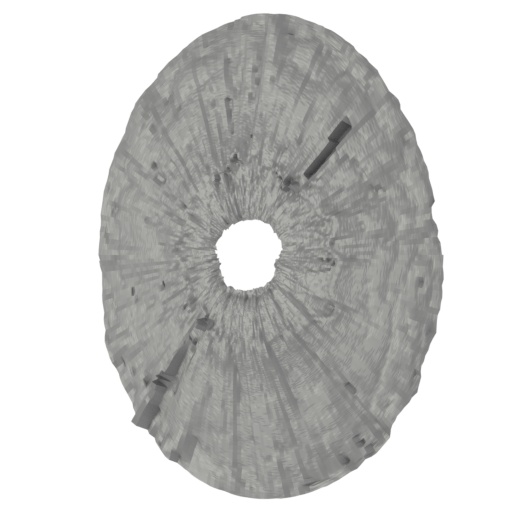}&
\includegraphics[width=0.3\columnwidth]{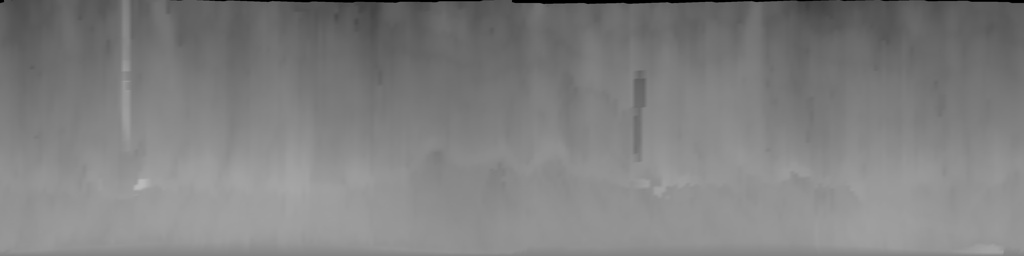}&
\includegraphics[width=0.12\columnwidth]{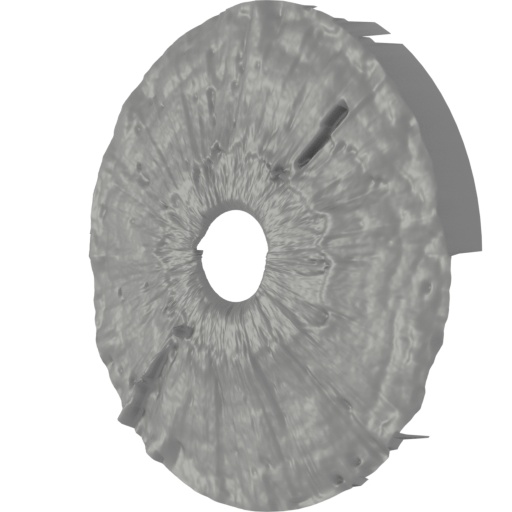}&
\includegraphics[width=0.3\columnwidth]{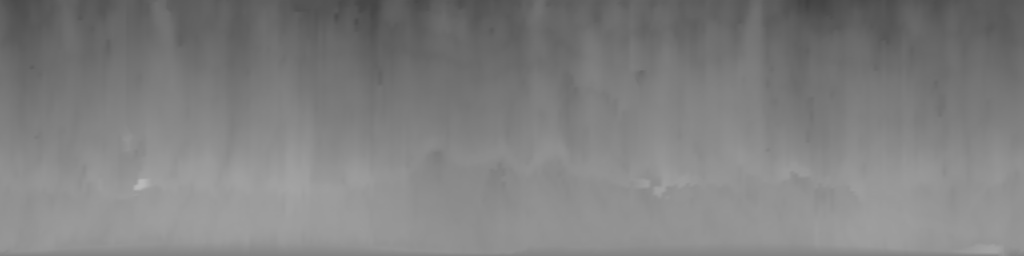}&
\includegraphics[width=0.12\columnwidth]{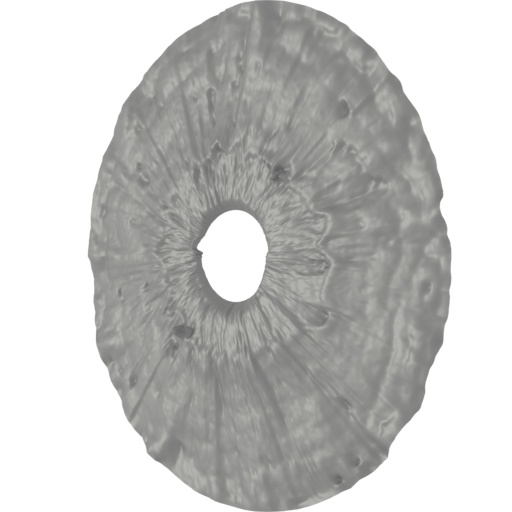}\\
\includegraphics[width=0.12\columnwidth]{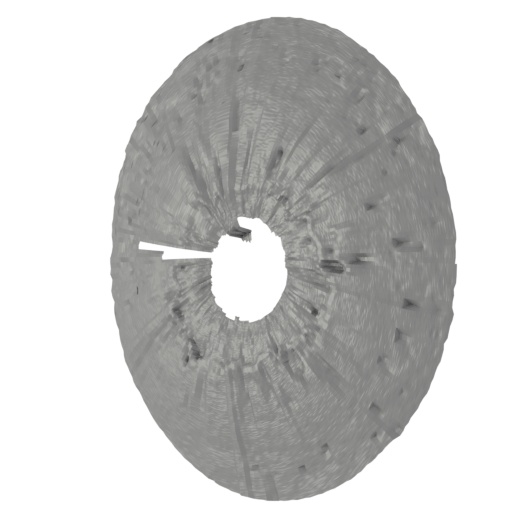}&
\includegraphics[width=0.3\columnwidth]{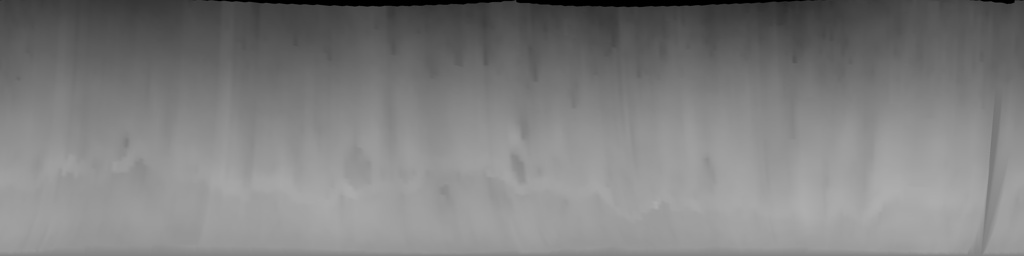}&
\includegraphics[width=0.12\columnwidth]{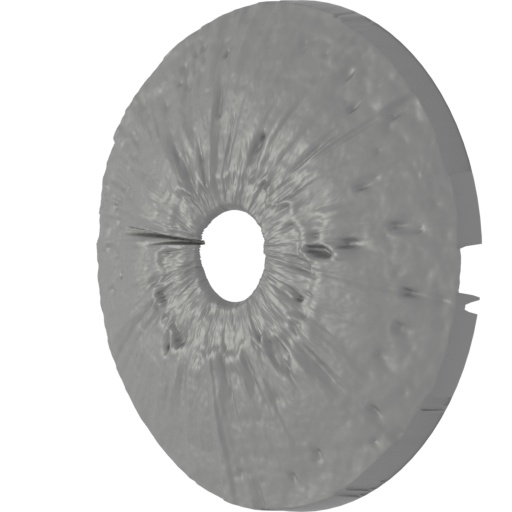}&
\includegraphics[width=0.3\columnwidth]{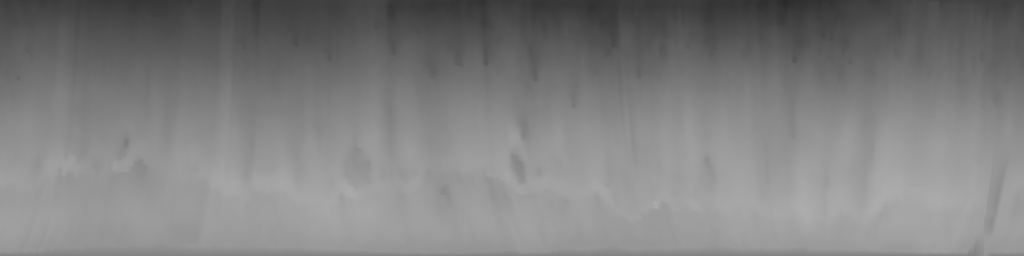}&
\includegraphics[width=0.12\columnwidth]{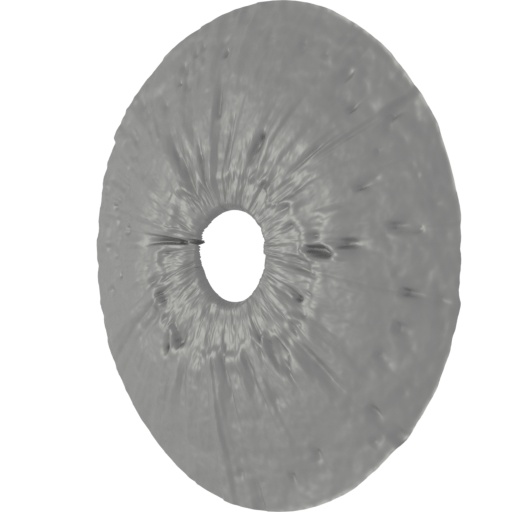}\\
\includegraphics[width=0.12\columnwidth]{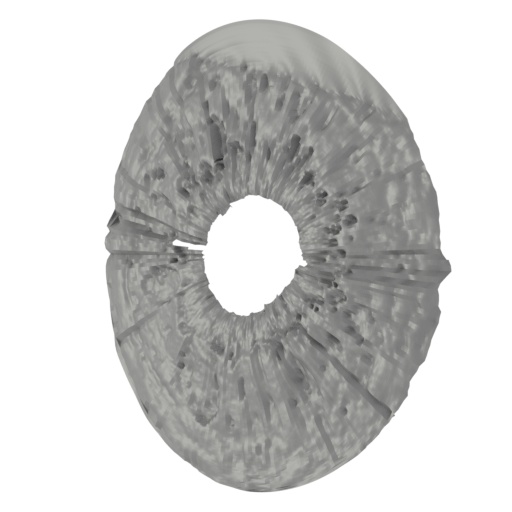}&
\includegraphics[width=0.3\columnwidth]{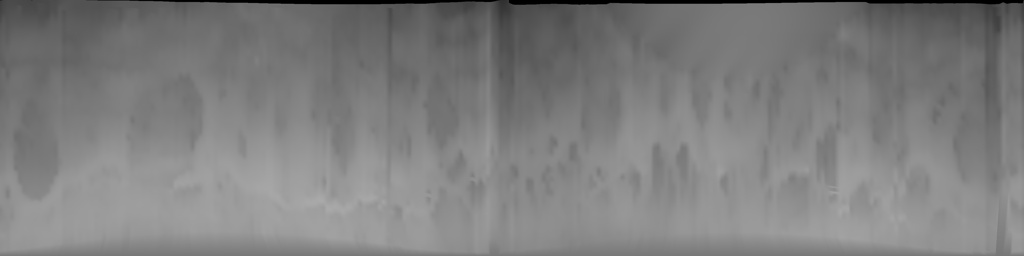}&
\includegraphics[width=0.12\columnwidth]{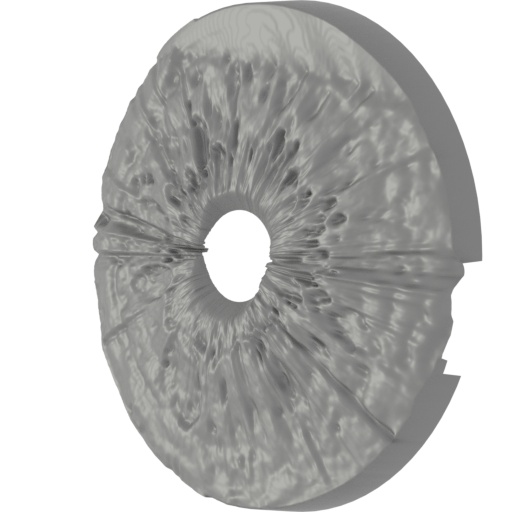}&
\includegraphics[width=0.3\columnwidth]{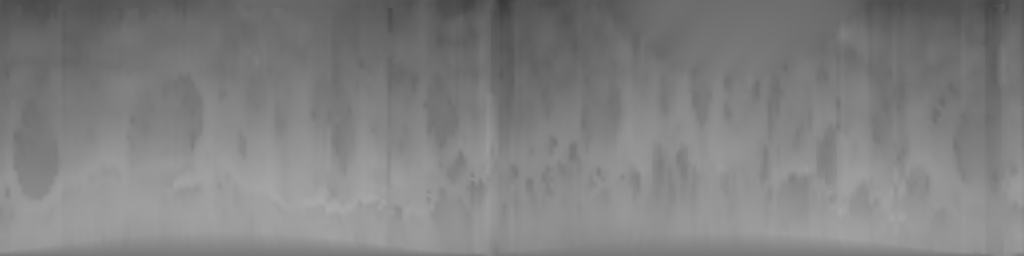}&
\includegraphics[width=0.12\columnwidth]{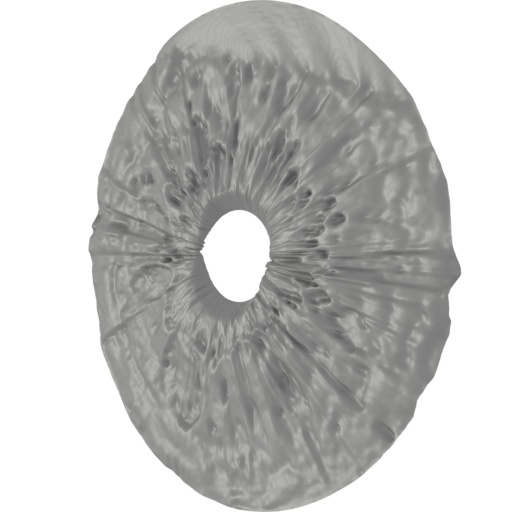}\\
\includegraphics[width=0.12\columnwidth]{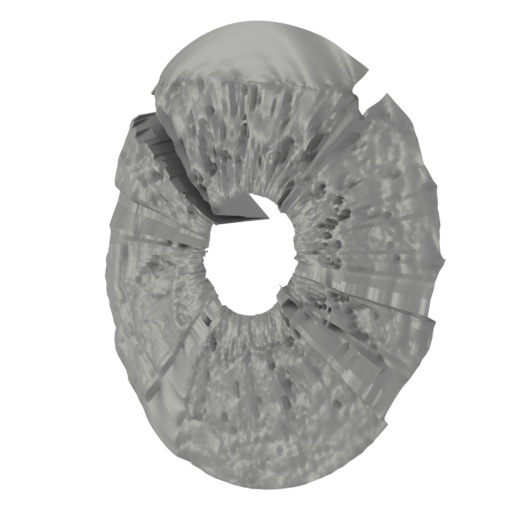}&
\includegraphics[width=0.3\columnwidth]{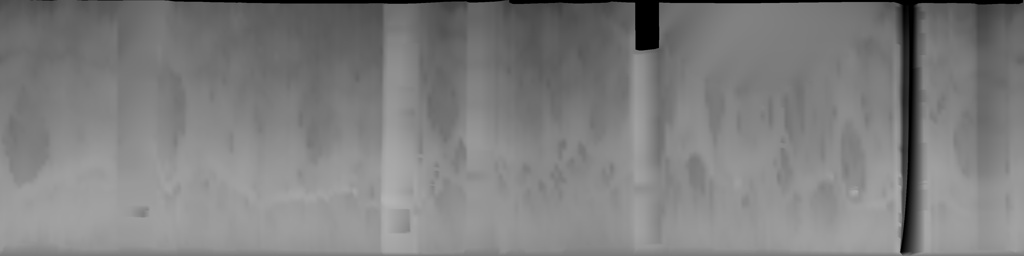}&
\includegraphics[width=0.12\columnwidth]{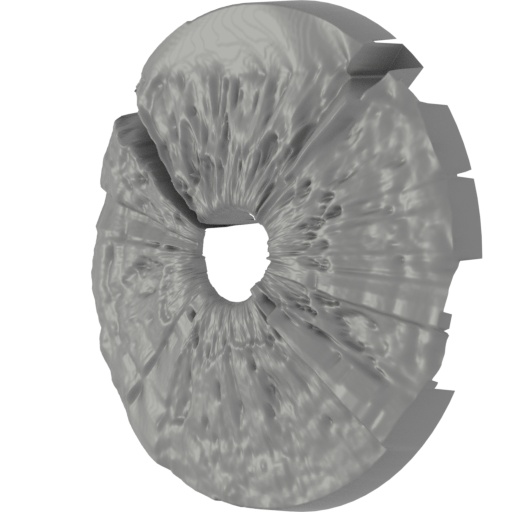}&
\includegraphics[width=0.3\columnwidth]{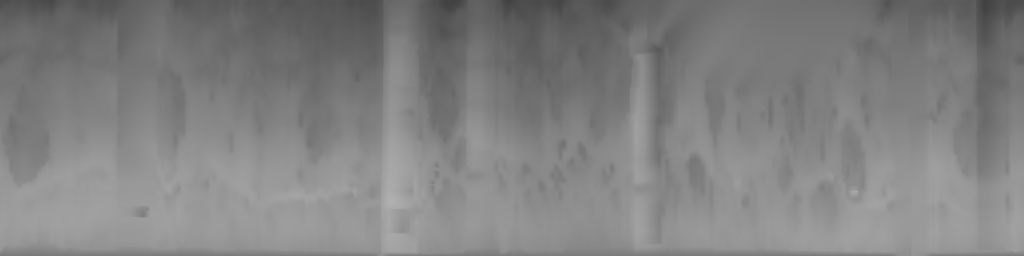}&
\includegraphics[width=0.12\columnwidth]{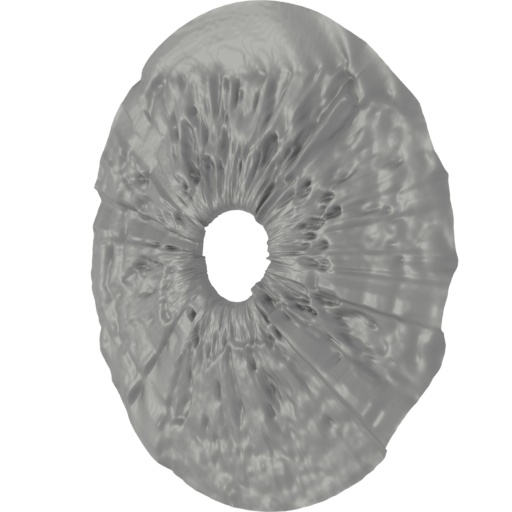}\\
\includegraphics[width=0.12\columnwidth]{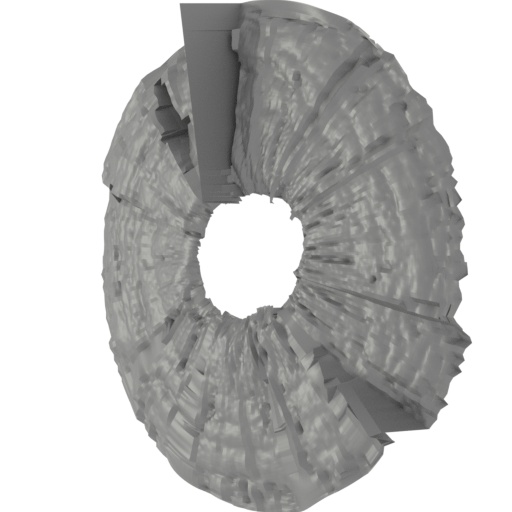}&
\includegraphics[width=0.3\columnwidth]{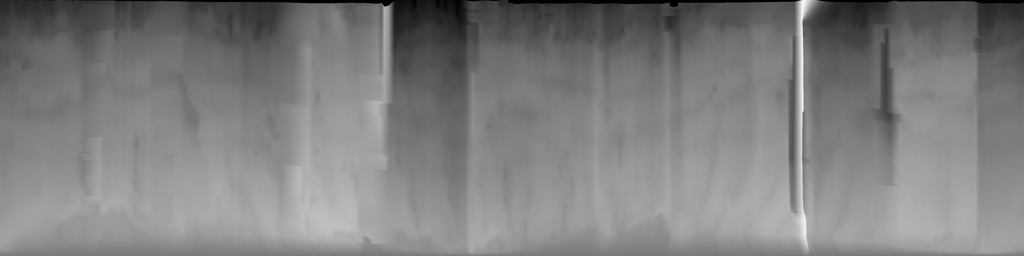}&
\includegraphics[width=0.12\columnwidth]{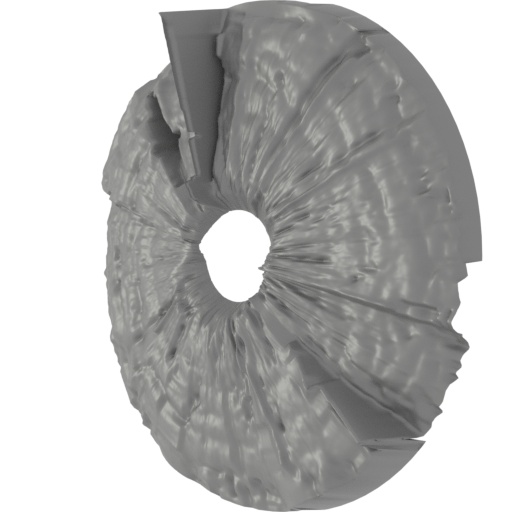}&
\includegraphics[width=0.3\columnwidth]{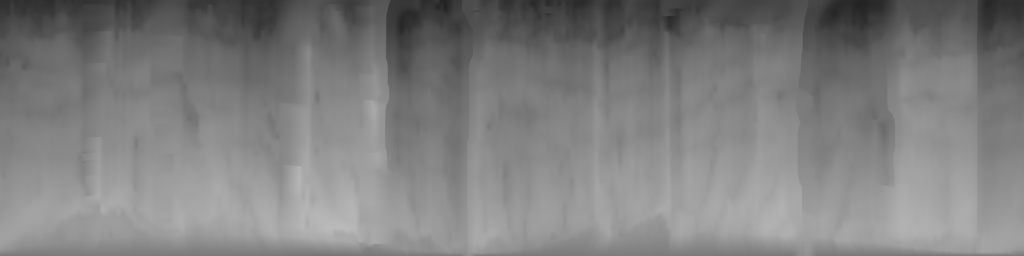}&
\includegraphics[width=0.12\columnwidth]{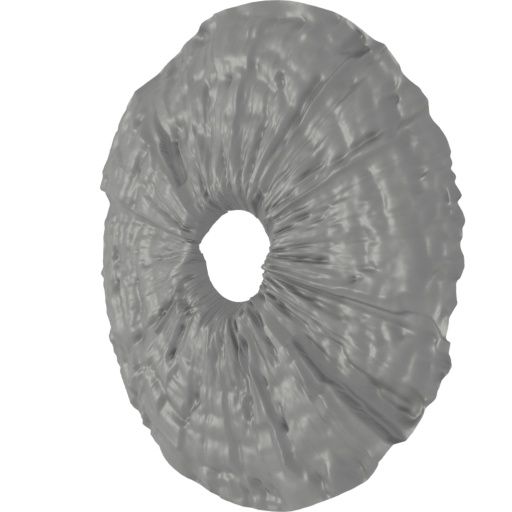}\\
\end{tabular}

\caption{Examples of input for the displacement map synthesis, with left to right: iris geometry from the OCT device, the resulting displacement map and visualization, cleaned displacement map $\TexDisp$ and visualization. Note that the displacement map is visualized on a generic iris mesh with a different pupil size and position. The examples exhibit structural artifacts in the input geometry that are removed or reduced in the cleaned displacement representation.}%
\label{fig:displacement_input}%
\end{figure}

Capturing the eye with conventional color cameras does not provide information about the surface topography of the iris, however the possibility to replicate these structures is a benefit of a 3D-printed prosthesis and helps to create a realistic appearance.
We want to synthetically generate a corresponding topography by training a texture synthesis model, that generates a displacement map $\TexDisp$ from the color texture data $\TexColor$, using the OCT data pairs.
Conceptually, the model has to learn two aspects: First, a low-frequency component that describes the common characteristics of an iris, in particular the ridge at the collarette and the fading out towards the pupil and limbus; second, a high-frequency component, that is determined by structures of the iris' fibers visible in the color images.

One challenge is that the iris geometry occasionally contains scan artifacts, some of these are shown in Fig. \ref{fig:displacement_input}, most of them can be detected and removed or at least reduced in the depth map extraction.

Another challenge, which cannot easily be corrected, is that the OCT data has intrinsic characteristics and limitations that can result in a poor spatial correspondence between the color and displacement data.
Capturing the iris topography data with the OCT device takes about 2.4 seconds, during which time the iris can slightly move or change due to adjusting the pupil size. This can result in a deformed pupil boundary and a misalignment of features between the iris geometry and the color image, which is captured at the end of the scan.
Another issue is that the OCT software approximates the iris as a circle instead of an ellipse, and even generates a disk for partially occluded eyelids. Together with differences in the cutoff behavior at the pupillary and limbal boundary, which is unknown and in practice not clearly defined, this can cause further misalignment of features.
Furthermore, the device focuses on the apex of the cornea rather than the iris or pupil center, and it computes several corrections for the optical path due to the refractive index, with unknown impact on the resulting data.

Despite these alignment and correspondence issues we attempted to train a displacement synthesis network, based on the assumption that a statistical model can learn systematic shifts or average out the differences if they follow a statistical pattern. Given our application we do not require the displacement map to exactly match the iris surface geometry provided by the OCT, some deviations are acceptable as long as the result appears to be a real iris.

\subsection{Data preprocessing and augmentation}
We use the Retrain data set from the inpainting as the input for the displacement training to reduce the effect of artifacts in the color images, we keep the valid mask $\MaskValid$ to indicate inpainted regions where the displacement ground truth is incorrect.

The displacement map needs to be scaled to a range that is meaningful for the style and perception loss, i.e. a linear scaling $[-1,1] \mapsto [0,1]$. We randomly augment the training data using horizontal mirroring and rolling, but avoid color adjustments since the correlation between color and displacement is unknown.

\subsection{Network and loss}
We use a modified variant of our inpainting model for the iris displacement texture synthesis model. Without the mask, standard convolution replaces the partial convolution and the fuse layer is omitted; instead, a final convolution merges the output to a single channel. We denote this network configuration with \Disp\ and the output as $\Y{0} = \OutDisp{} \in \R{w \times h}$, with two variants \DispA{} and \DispB{} using a different number of filters.

Our displacement loss $\LossDisp$ is also derived from the inpainting loss $\loss$, without the mask a simple $\LossL$ term replaces the terms $\LossHole$, $\LossValid$ and $\LossTV$. We again mask $\LossL$ with $\MaskValid$ to reduce the influence of artifacts such as specular highlights. We keep the perceptual $\LossPerc$ and Sliced Wasserstein $\LossSW$ terms, but reduce the weights based on empirical observations.

\begin{equation}
\LossDisp = \LossL + 0.05 \LossPerc + 10 \LossSW
\label{eq:lossDisplacement}
\end{equation}

As noted before, the VGG network might not be ideal for comparing the patterns of textures and even less so for gray-scale images.
Moreover the utility of the $\LossL$ term is limited due to the poor spatial alignment of the features in the color texture and displacement map, the difference is still meaningful to ensure that the model learns the low-frequency component but does not provide adequate feedback for the high-frequency component of the map.

This motivates including a GAN loss with a slightly more powerful discriminator $\DiscDisp$, which uses the same network as $\DiscLocal$ for the inpainting but has twice the filters. Since there is no mask involved we omit the upscaling, the discriminator predicts for each patch whether it's real or fake. For the discriminator loss and adversarial term we chose to use the LSGAN least-squares formulation, based on similarity to our terms for the inpainting GAN, which also compute the squared difference. Therefore the displacement loss $\LossDisp'$ becomes

\begin{equation*}
\LossDisp' = \LossDisp + 0.5 \frac{1}{N} \sum{(\DiscDisp(\OutDisp{}) - 1)^2}
\end{equation*}
		
with $N$ the number of predictions produced by $\DiscDisp$.

\subsection{Training and post-processing}

We split the 429 samples of the Retrain OCT data set using a 90:10 training to validation split, for a number of 386 training and 43 validation samples. We use the same batch size and training schedule as for the inpainting, i.e. 11 phases of 80 epochs with the learning rate decreasing from $2 \cdot 10^{-4}$ to $4 \cdot 10^{-5}$ after the 5$^\mathrm{th}$ phase, but without the final 40 epochs phase.
We also use the same optimizers, with the same settings, and only train the discriminator from the second phase onwards.

The trained model can synthesize displacement textures that do not wrap correctly and may contain noise and other small artifacts. As a post-processing step of the inference output we apply the texture synthesis several times on a horizontally rolled or shifted copies of the input. We then undo the rolling on the synthesized displacement textures and compute the pixel-wise median of the resulting image stack.

\subsection{Results}

\begin{figure}%
\setlength\tabcolsep{0.04em}
\begin{tabular}{c c c c c c c c c c c}
\includegraphics[width=0.216\columnwidth]{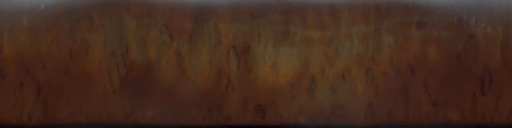}&
&
\includegraphics[width=0.054\columnwidth]{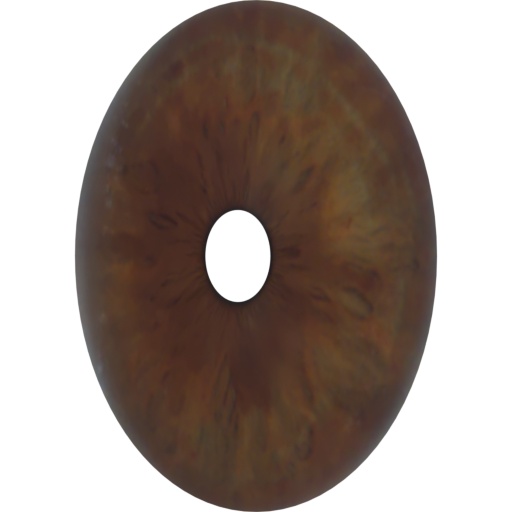}&
&
\includegraphics[width=0.216\columnwidth]{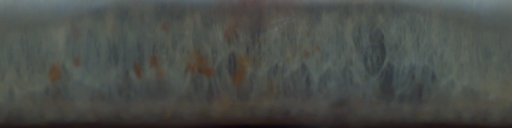}&
&
\includegraphics[width=0.054\columnwidth]{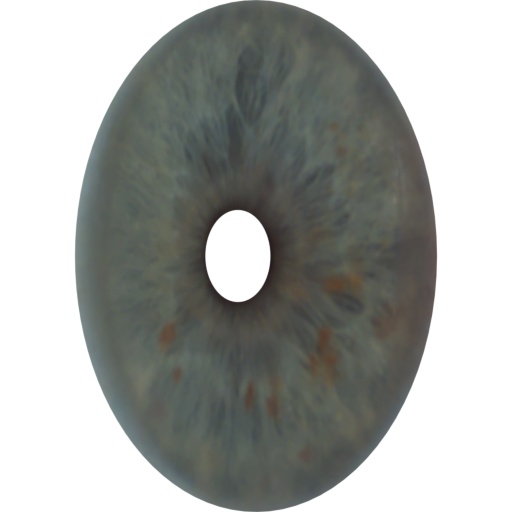}&
&
\includegraphics[width=0.216\columnwidth]{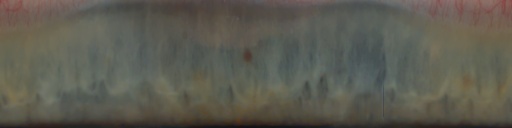}&
&
\includegraphics[width=0.054\columnwidth]{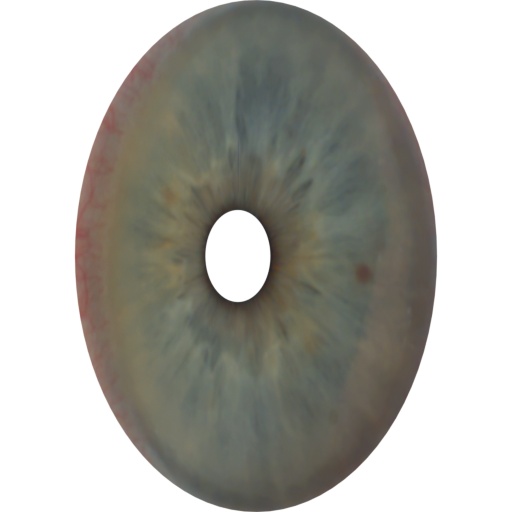}\\
\includegraphics[width=0.216\columnwidth]{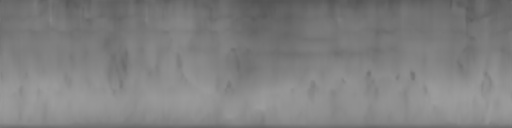}&
\includegraphics[width=0.054\columnwidth]{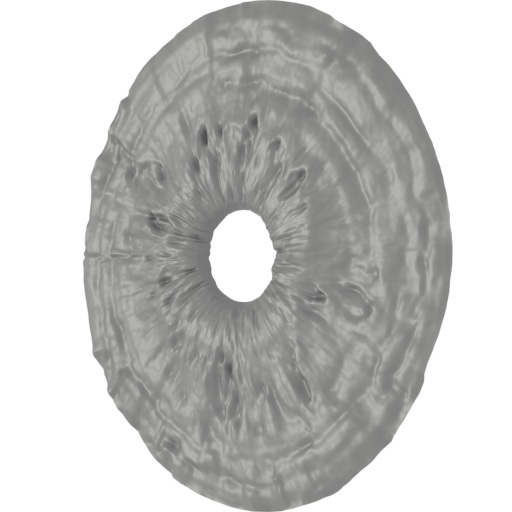}&
\includegraphics[width=0.054\columnwidth]{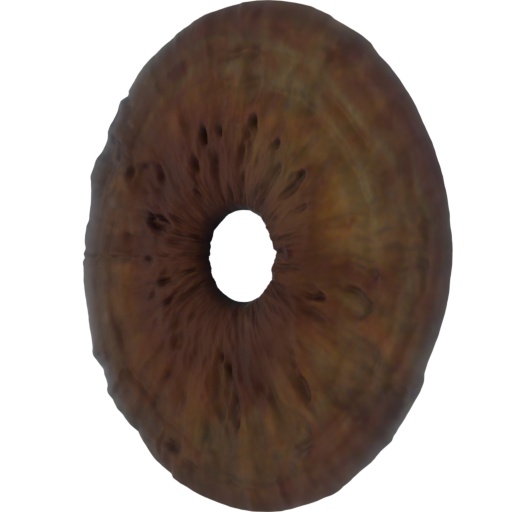}&
&
\includegraphics[width=0.216\columnwidth]{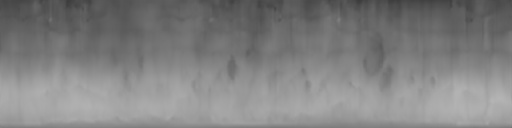}&
\includegraphics[width=0.054\columnwidth]{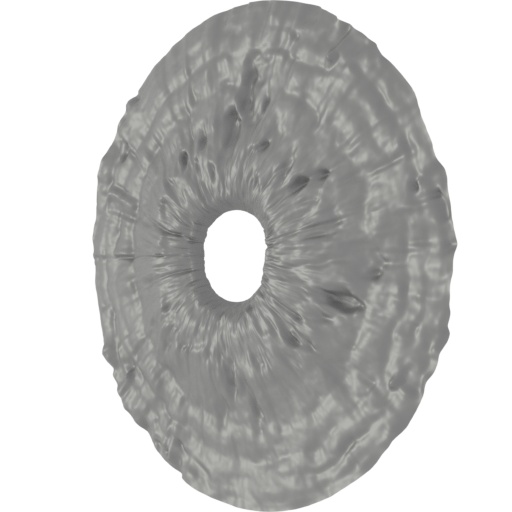}&
\includegraphics[width=0.054\columnwidth]{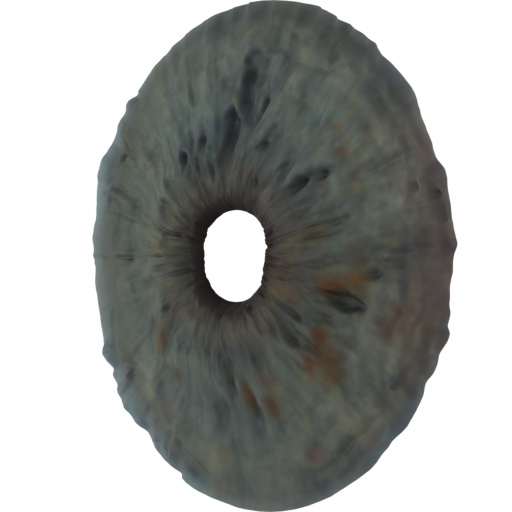}&
&
\includegraphics[width=0.216\columnwidth]{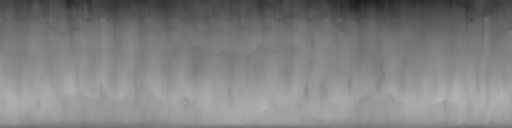}&
\includegraphics[width=0.054\columnwidth]{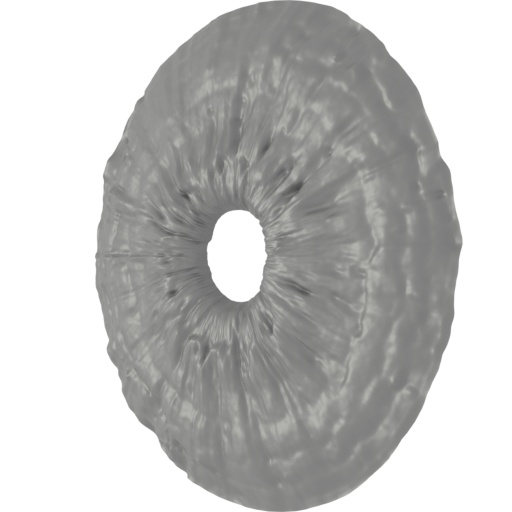}&
\includegraphics[width=0.054\columnwidth]{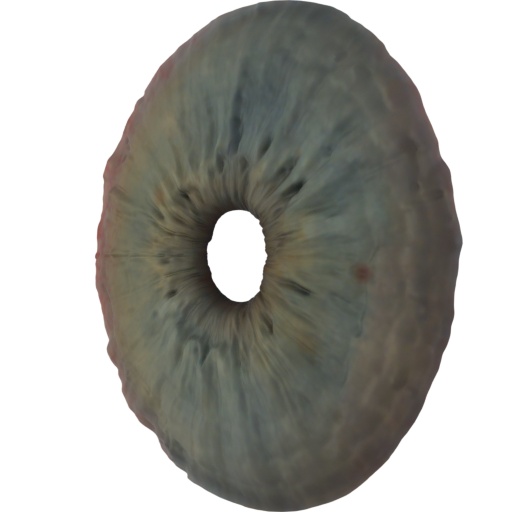}\\
\includegraphics[width=0.216\columnwidth]{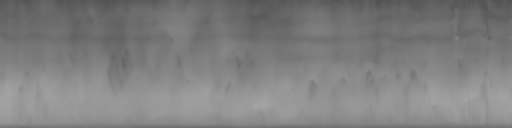}&
\includegraphics[width=0.054\columnwidth]{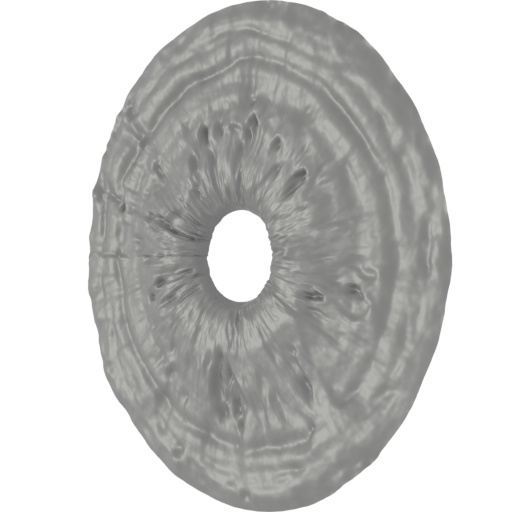}&
\includegraphics[width=0.054\columnwidth]{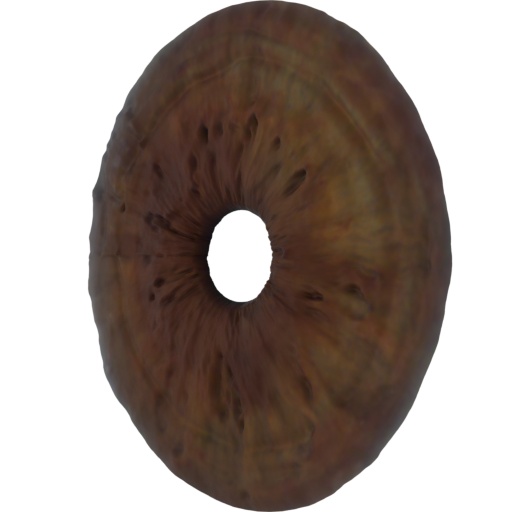}&
&
\includegraphics[width=0.216\columnwidth]{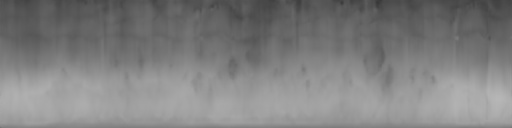}&
\includegraphics[width=0.054\columnwidth]{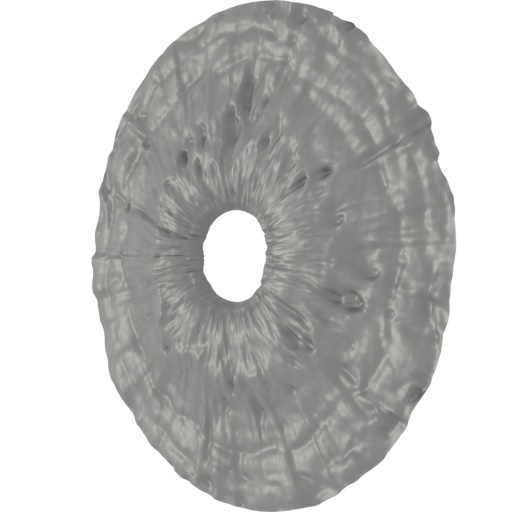}&
\includegraphics[width=0.054\columnwidth]{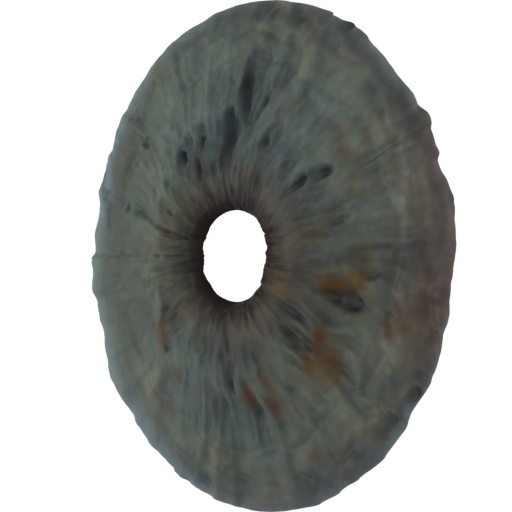}&
&
\includegraphics[width=0.216\columnwidth]{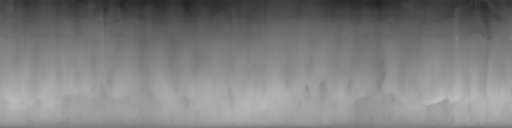}&
\includegraphics[width=0.054\columnwidth]{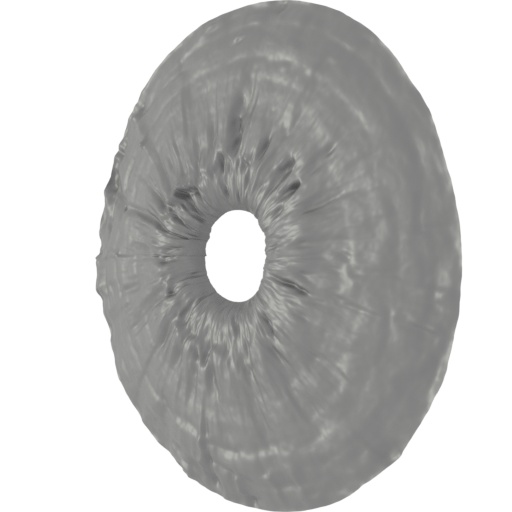}&
\includegraphics[width=0.054\columnwidth]{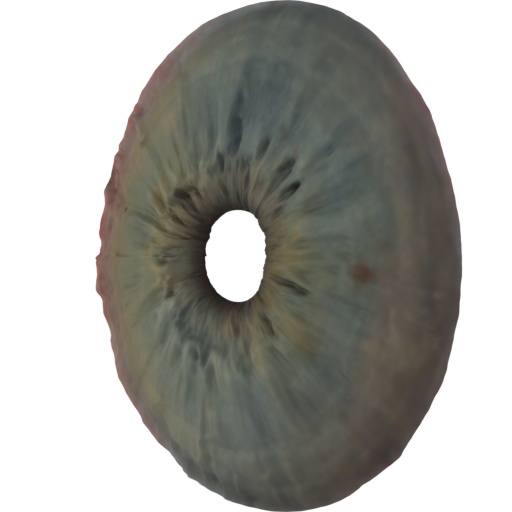}\\
\includegraphics[width=0.216\columnwidth]{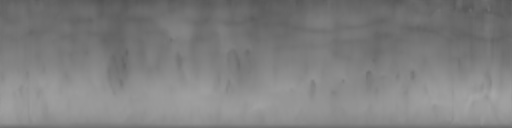}&
\includegraphics[width=0.054\columnwidth]{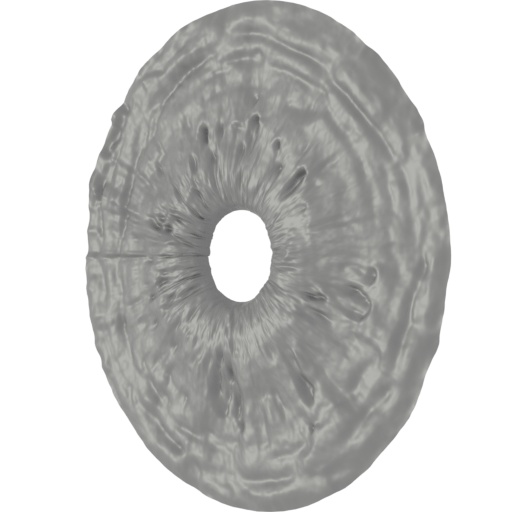}&
\includegraphics[width=0.054\columnwidth]{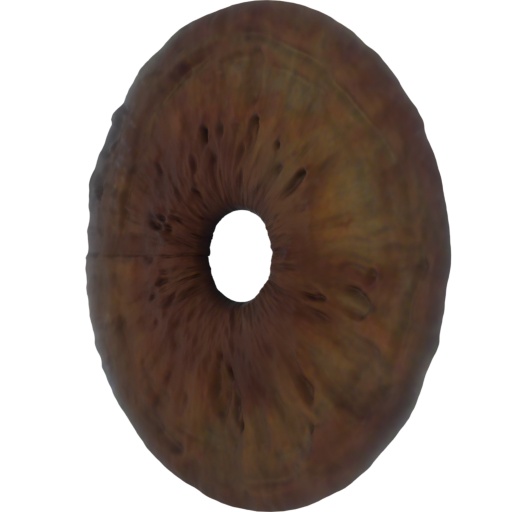}&
&
\includegraphics[width=0.216\columnwidth]{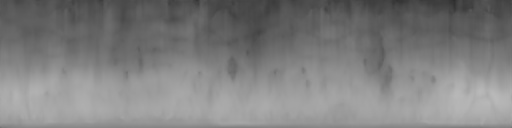}&
\includegraphics[width=0.054\columnwidth]{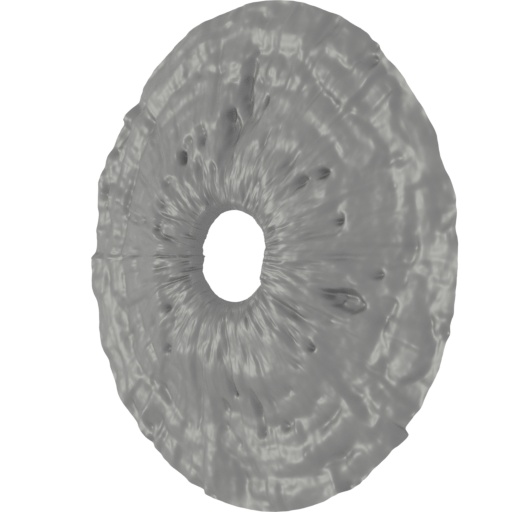}&
\includegraphics[width=0.054\columnwidth]{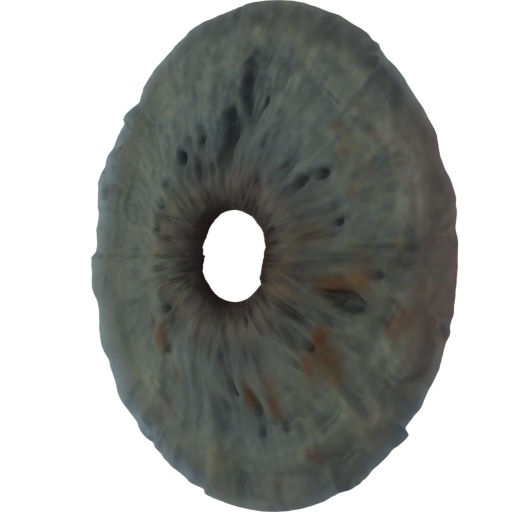}&
&
\includegraphics[width=0.216\columnwidth]{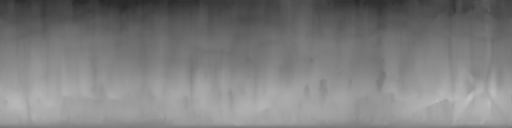}&
\includegraphics[width=0.054\columnwidth]{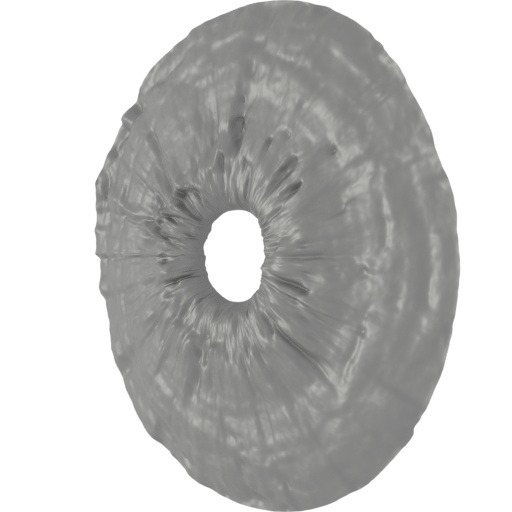}&
\includegraphics[width=0.054\columnwidth]{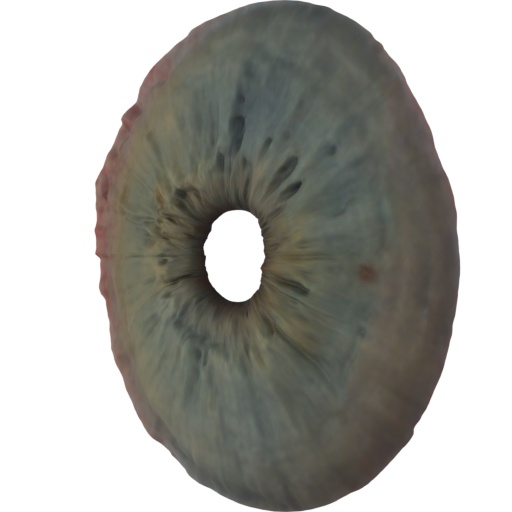}\\
\includegraphics[width=0.216\columnwidth]{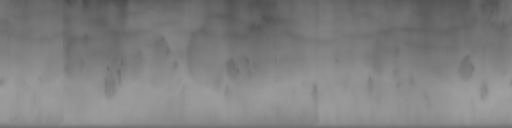}&
\includegraphics[width=0.054\columnwidth]{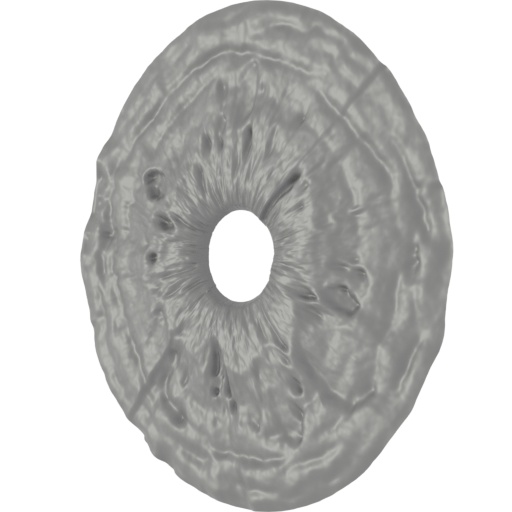}&
\includegraphics[width=0.054\columnwidth]{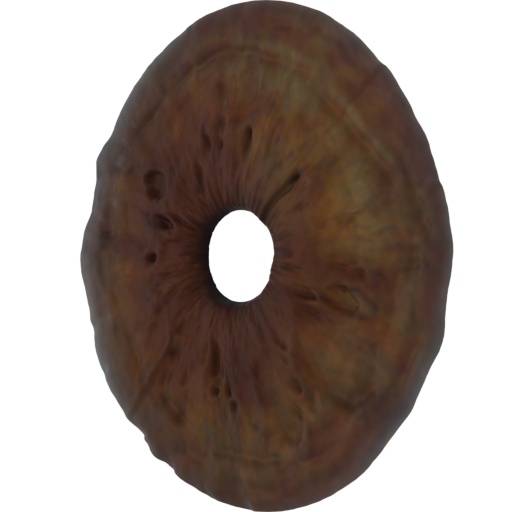}&
&
\includegraphics[width=0.216\columnwidth]{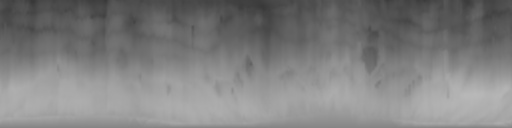}&
\includegraphics[width=0.054\columnwidth]{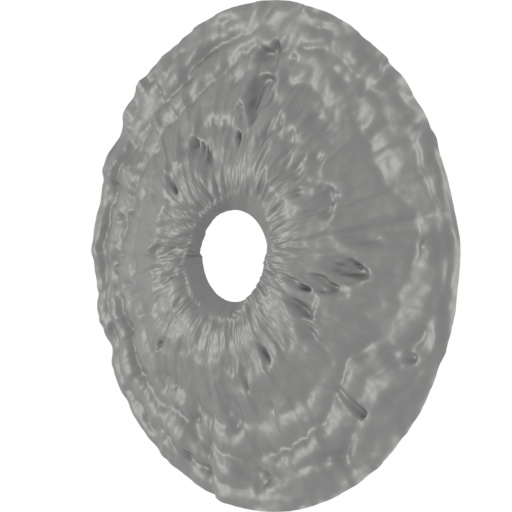}&
\includegraphics[width=0.054\columnwidth]{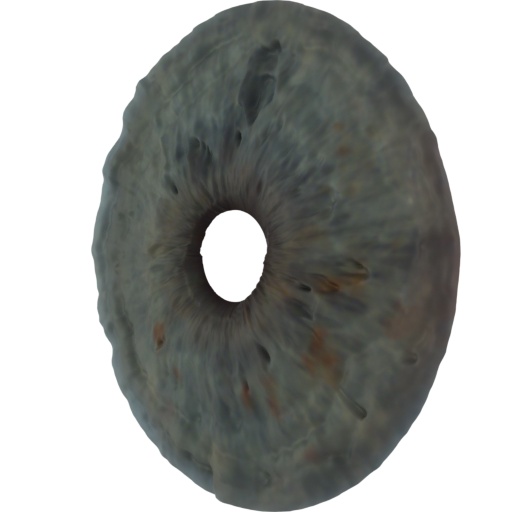}&
&
\includegraphics[width=0.216\columnwidth]{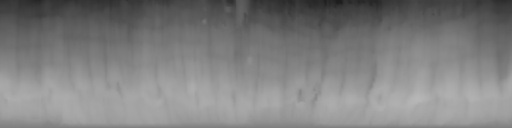}&
\includegraphics[width=0.054\columnwidth]{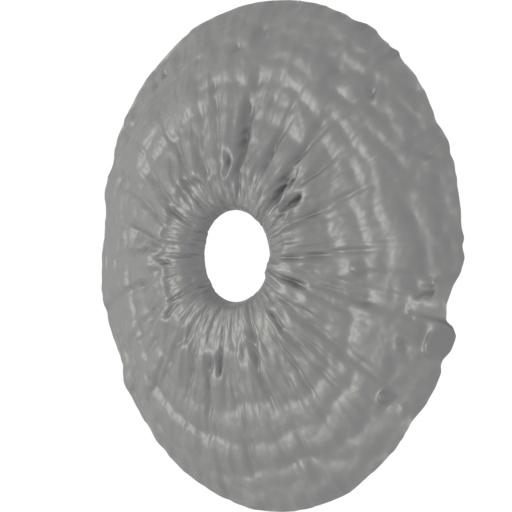}&
\includegraphics[width=0.054\columnwidth]{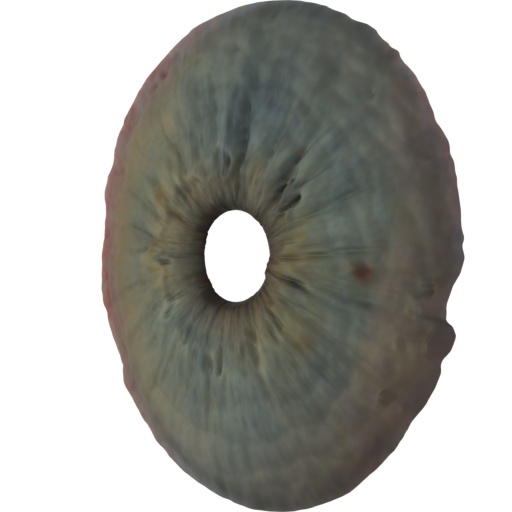}\\
\includegraphics[width=0.216\columnwidth]{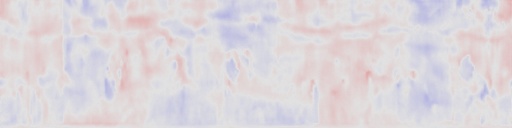}&
&
&
&
\includegraphics[width=0.216\columnwidth]{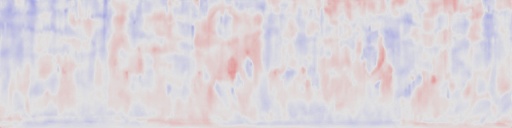}&
&
&
&
\includegraphics[width=0.216\columnwidth]{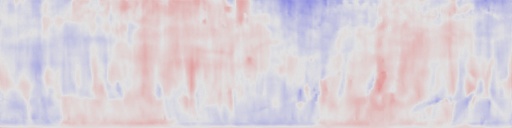}&
&
\\
\end{tabular}

\caption{Example results of the displacement map synthesis, with each column top to bottom: Input color texture $\TexColor$, predicted outputs $\OutDisp{}$ of \DispA{}, \DispB{}, \DispB{} + $\LossGAN$, ground truth $\TexDisp$, and color coded difference to \DispB{} + $\LossGAN$. A simulation without and with the color texture is rendered at a slant 45 degrees angle, to highlight the impact of the displacement on the appearance the texture $\TexColor$ is also rendered on a flat disk (top).
Best viewed at a high magnification.}%
\label{fig:displacement_output}%
\end{figure}

\begin{table}%
\caption{Quantitative results for the displacement synthesis networks, loss values and metrics are averaged over the last 40 epochs. The mean difference is twice the $\LossL$ loss, since the displacement map is linearly scaled with $[-1,1] \mapsto [0,1]$.}
\setlength\tabcolsep{0.5em}
\begin{tabular}{c c c c c c c}
\hline
Variant&
Loss$\downarrow$&
$\LossSW$$\downarrow$&
$\LossL$$\downarrow$&
Error$\downarrow$&
SSIM$\uparrow$&
Params$\downarrow$\\
&
&
&
&
mm&
&
$10^6$\\
\hline
Disp$_{32|64}$&
0.291&
0.203&
0.030&
0.060&
0.645&
0.470\\
Disp$_{64|128}$&
0.267&
0.181&
0.027&
0.055&
0.653&
1.847\\
\hline
\hline
+$\LossGAN$\\
\hline
Disp$_{32|64}$&
-&
0.167&
0.028&
0.056&
0.649&
0.470\\
Disp$_{64|128}$&
-&
0.174&
0.028&
0.057&
0.653&
1.847\\
\hline
\end{tabular}

\label{table:displacement_results}		
\end{table}

Examples of the resulting displacement textures are visualized in Fig. \ref{fig:displacement_output}; for visualization they are mapped on an annulus (flat disk with a hole) of uniform size and rendered from a slanted perspective.
They show that the synthesis models are able to reproduce most of the features, in particular the coarse features such as the circular contraction furrows at the outer boundary of the iris.
Some of the finer and pronounced features are not fully reconstructed or located at a slightly different position but this is expected given the aforementioned intrinsic misalignment between the color textures and corresponding iris geometries. Comparing the textures one can observe that the synthesized features exhibit a better spatial correspondence to the color texture, effectively improving the appearance of the iris.

One notable detail in the appearance of the iris structure is that the OCT device uses two LEDs that are placed to either side of the camera, which can create shadows in the iris color image causing a fake depth that however does not match the real illumination.

The quantitative analysis in Table \ref{table:displacement_results} provides the results for loss, $\LossL$ and $\LossSW$ loss terms, and SSIM metric. While additional filters improve the output without, using the $\LossGAN$ term reduces the gap between \DispA{} and \DispB{} thus allowing us to use the smaller model to achieve a similar performance at a quarter of the parameters.
It also shows that the average error for the difference is about 55 \textmu m. Note that this is the absolute per-pixel mean difference and thus influenced by misaligned structures, computing the mean absolute error of the unsigned average over each horizontal row, which is less sensitive to the misalignment, yields a deviation of around 35 \textmu m.
This corresponds to about 3 or 2 voxels in the highest resolution of a PolyJet 3D printer, compared to the median displacement range of 767 \textmu m the relative error is 7.2\% or 4.6\% respectively.
Since we are more interested in a similar appearance, that matches the coarse structure but can differ in fine structures, we consider this deviation acceptable.


\section{Conclusion}

In our work we presented an application of convolutional inpainting networks for a specific type of texture, namely textures of irides, for the digital design of ocular prostheses.
We have shown that such networks can be used for the purpose of inpainting parts of the iris color texture occluded by the eyelids, to synthesize an iris topography from the color texture, and also as a form of super-resolution with the intention of protecting the patient's identity.

We proposed several general and domain-specific optimizations (in particular of the decoder) of the Partial Convolution \cite{liu2018} network and loss functions, where we put particular emphasis on the design of a lightweight yet capable network.
This allows us to significantly reduce the number of parameters while achieving a similar or slightly better performance, which we have also verified by comparison with similar approaches.

\paragraph{Inpainting}

\begin{figure}%
\setlength\tabcolsep{0.1em}
\begin{tabular}{c c c c c c c c}
\includegraphics[width=0.16\columnwidth]{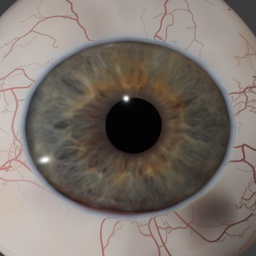}&
\includegraphics[width=0.16\columnwidth]{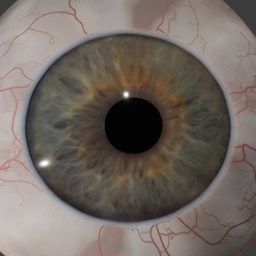}&
&
\includegraphics[width=0.16\columnwidth]{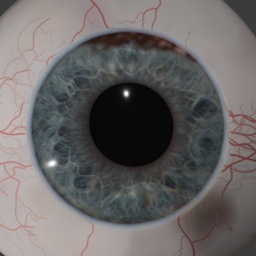}&
\includegraphics[width=0.16\columnwidth]{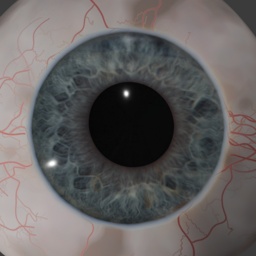}&
&
\includegraphics[width=0.16\columnwidth]{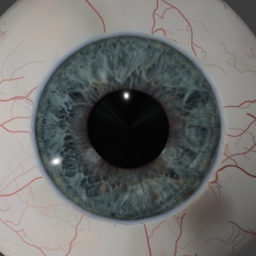}&
\includegraphics[width=0.16\columnwidth]{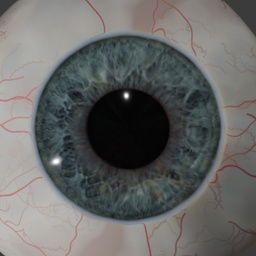}\\
\includegraphics[width=0.16\columnwidth]{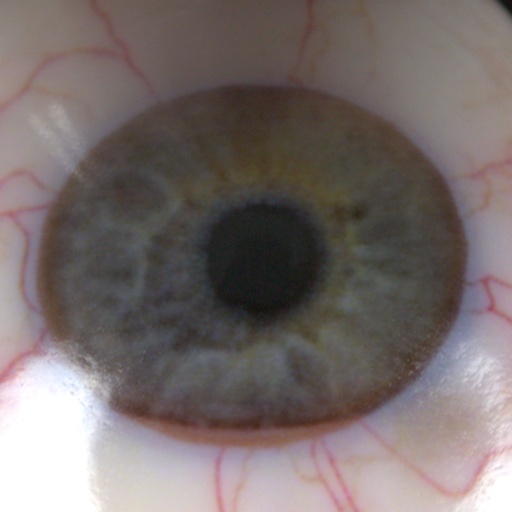}&
\includegraphics[width=0.16\columnwidth]{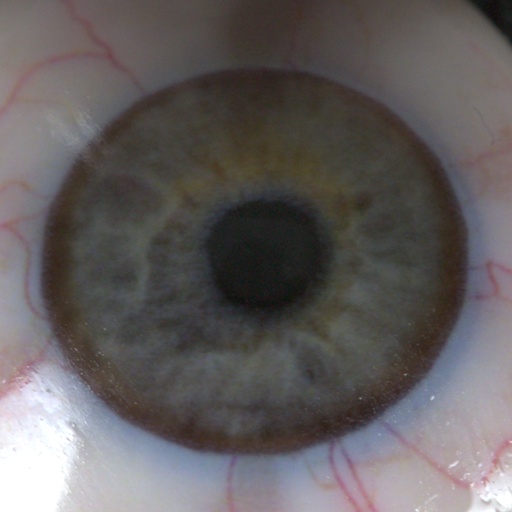}&
&
\includegraphics[width=0.16\columnwidth]{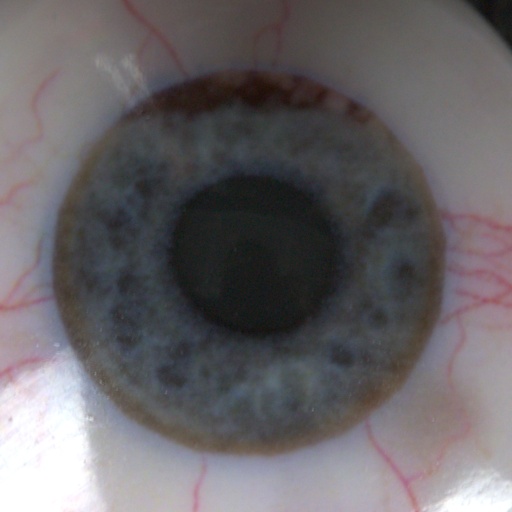}&
\includegraphics[width=0.16\columnwidth]{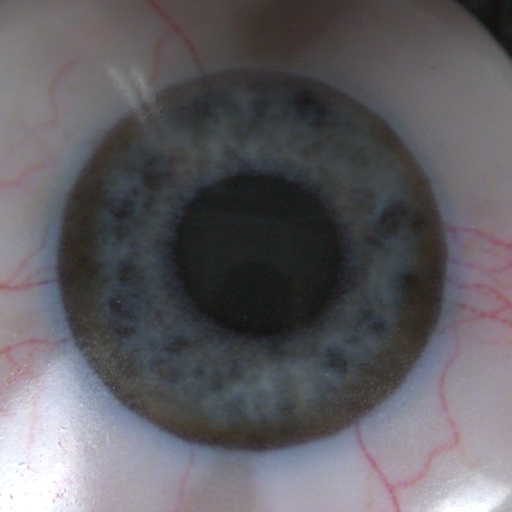}&
&
\includegraphics[width=0.16\columnwidth]{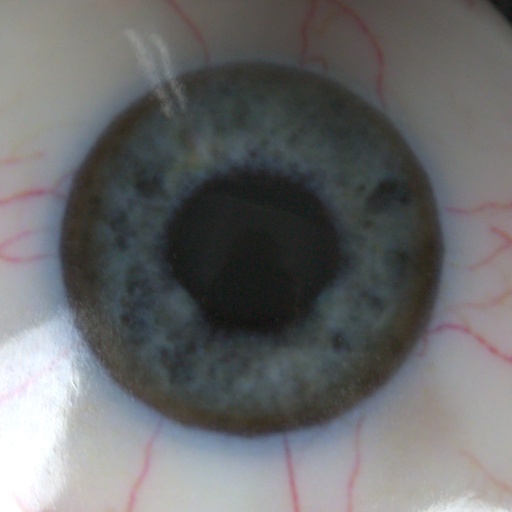}&
\includegraphics[width=0.16\columnwidth]{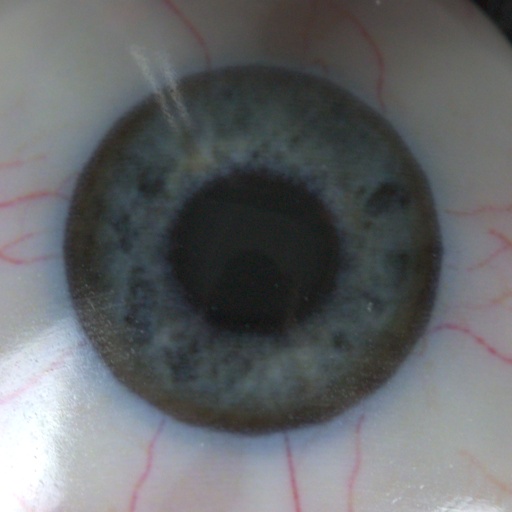}\\
\end{tabular}

\caption{Renderings (top) and 3D prints (bottom) of artificial eyes, for each pair without (left) and with inpainting (right). Left and center pairs show eyelids and eyelashes being removed, the occlusion in the left example is more prominent in the print due to the translucency of the material. Right pair shows remnants of specular highlights near the pupil boundary (caused by the two LEDs of the OCT device) being removed. Note that the digital models were created using different versions of the design software, which results in a slightly different sclera and limbus appearance, and that parts of one iris were modified using the super-resolution approach.}%
\label{fig:inpainting_prints}%
\end{figure}	

We demonstrated that our trained inpainting model is able to convincingly complete images where large, continuous areas, that mimic occlusion by eyelids and cover up to half of the image, are missing.
This is despite the limited data sets with just 840 samples, we use data augmentations and a two-stage training to compensate for the small number of training samples that oftentimes contain artifacts.

Our results show that optimizations to the network architecture and loss functions improve, based on evaluations using FID and LPIPS image metrics as approximations of perceptual metrics, the output for inpainting of iris color textures.
A comparison shows that our approach yields results comparable to or better than similar models with a higher parameter count.

We observed that using pretrained networks as feature extractors of loss functions, such as the Sliced Wasserstein loss, can effectively guide the training and allows a more reliable and faster training compared to pure GAN-based approaches.
We instead augmented the loss function with a simple GAN term and found that this incentivizes the model to create larger structures instead of small-scale patterns.

Our proposed method allows us to automatically and efficiently design artificial eyes with a matching iris even for patients that struggle to open their eyes wide enough, but can also be used to remove undesired features, such as specular highlights or holes due to coloboma.
Fig. \ref{fig:inpainting_prints} show real examples for artificial eyes that benefit from the inpainting, oftentimes even a minor occlusion in the image can cause the appearance of the prosthesis to deteriorate.

\paragraph{Super-resolution for identity protection}

We briefly explored another application of the inpainting model for de-identification of (biometric) iris data, our evaluation shows that an inpainting network can be used to recreate an iris texture from a very low-resolution representation.
While the reconstructed iris textures look similar to the original texture they differ in details, potentially preventing an iris recognition system from identifying the patient.
In the context of the design of artificial eyes a slight variation of the iris can even be desired, even though some of the details are lost due to the limited printer resolution and material properties in any case.

\paragraph{Displacement}

\begin{figure}%
\setlength\tabcolsep{0.0em}
\begin{tabular}{c c c c c c c c}
\includegraphics[width=0.156\columnwidth]{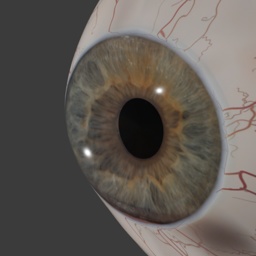}&
\includegraphics[width=0.156\columnwidth]{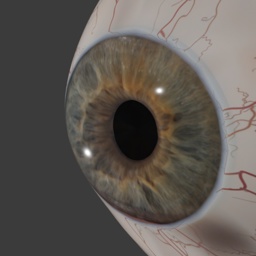}&
$\quad$&
\includegraphics[width=0.156\columnwidth]{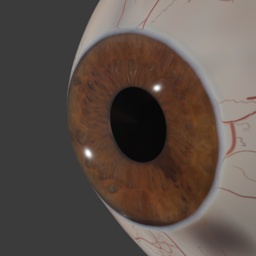}&
\includegraphics[width=0.156\columnwidth]{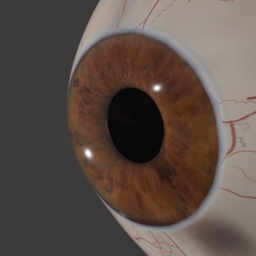}&
$\quad$&
\includegraphics[width=0.156\columnwidth]{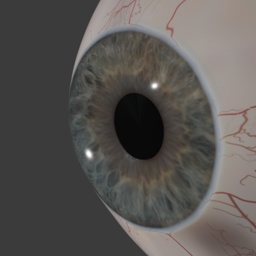}&
\includegraphics[width=0.156\columnwidth]{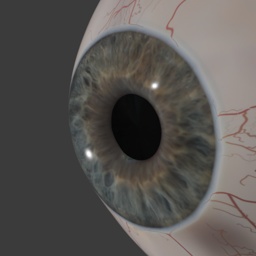}\\
\includegraphics[width=0.156\columnwidth]{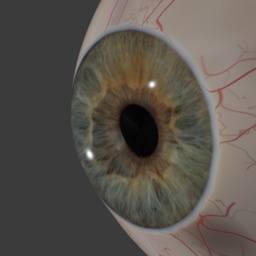}&
\includegraphics[width=0.156\columnwidth]{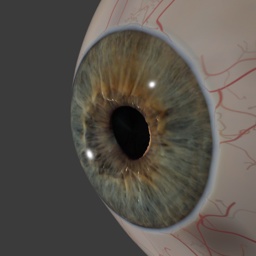}&
$\quad$&
\includegraphics[width=0.156\columnwidth]{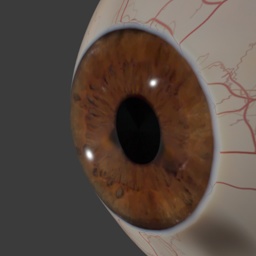}&
\includegraphics[width=0.156\columnwidth]{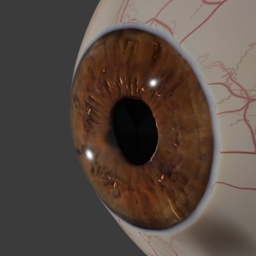}&
$\quad$&
\includegraphics[width=0.156\columnwidth]{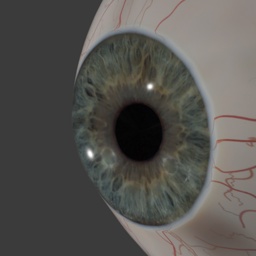}&
\includegraphics[width=0.156\columnwidth]{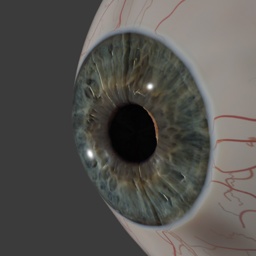}\\
\includegraphics[width=0.156\columnwidth]{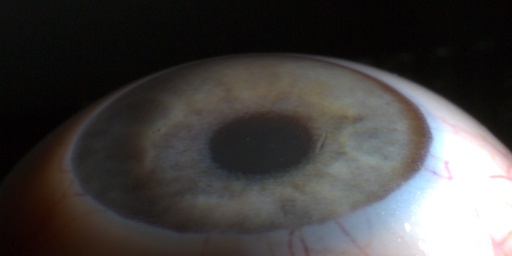}&
\includegraphics[width=0.156\columnwidth]{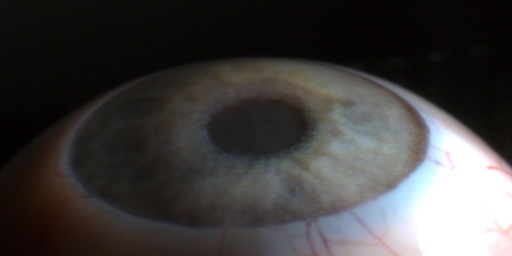}&
$\quad$&
\includegraphics[width=0.156\columnwidth]{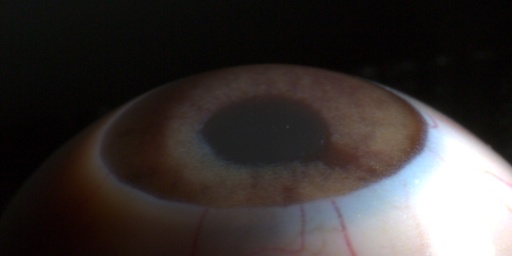}&
\includegraphics[width=0.156\columnwidth]{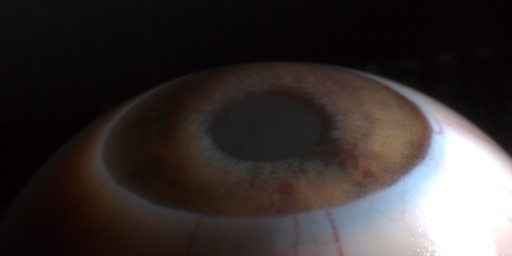}&
$\quad$&
\includegraphics[width=0.156\columnwidth]{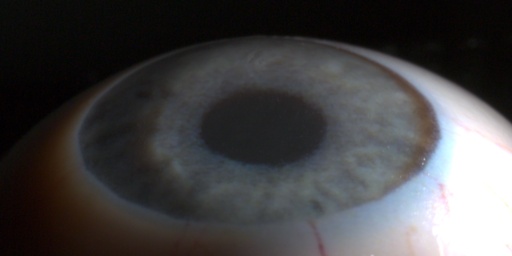}&
\includegraphics[width=0.156\columnwidth]{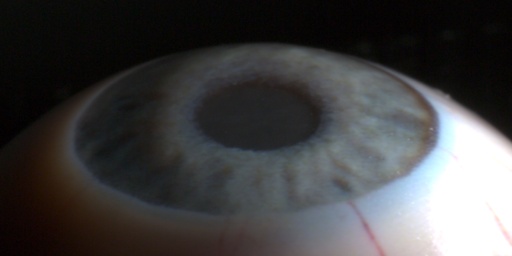}\\
\includegraphics[width=0.156\columnwidth]{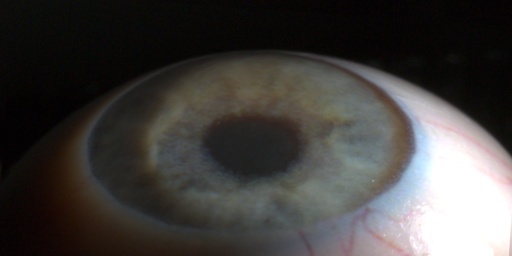}&
\includegraphics[width=0.156\columnwidth]{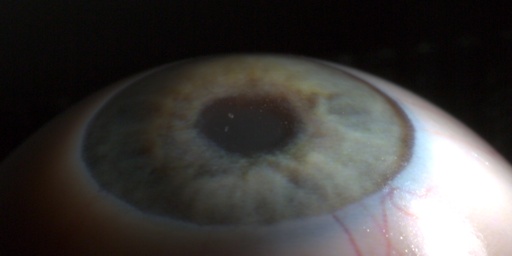}&
$\quad$&
\includegraphics[width=0.156\columnwidth]{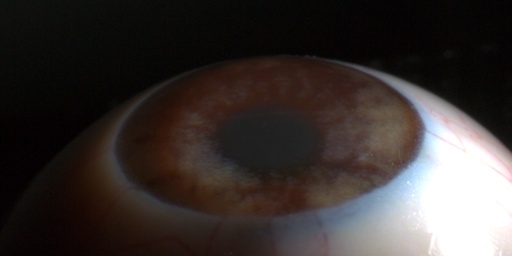}&
\includegraphics[width=0.156\columnwidth]{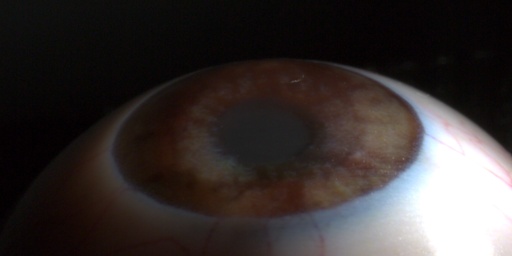}&
$\quad$&
\includegraphics[width=0.156\columnwidth]{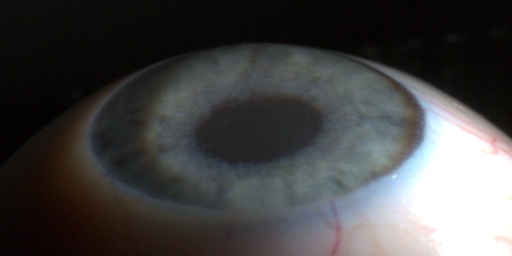}&
\includegraphics[width=0.156\columnwidth]{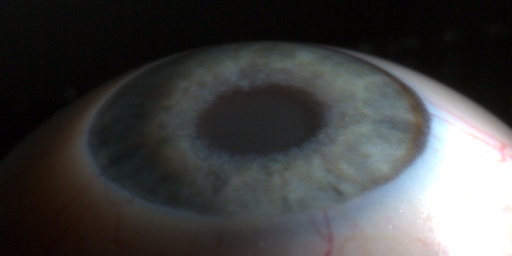}\\
\end{tabular}

\caption{Renderings (top) and pictures of prints (bottom) of artificial eyes, generated with the help of the presented algorithms.
Each quadruplet shows an eye generated using data of the same eye captured with both the custom imaging system (top) and OCT (bottom), without (left) and with (right) the iris topography.
The iris topography captured by the OCT can contain artifacts and can exhibit poor spatial alignment with the color texture.
Note that the OCT uses two LEDs that cast visible shadows, creating the illusion of depth even for the flat iris, while the custom imaging system uses only a single LED.
Best viewed at a high magnification.}%
\label{fig:prints_disp}%
\end{figure}

We demonstrated that a similar model can be used to synthesize depth or displacement maps, encoding the iris topography, from color textures.
Despite several intrinsic alignment issues in our training data set containing less than 400 pairs, the networks create plausible surface topographies with an, for our use case of fabrication, acceptable deviation from the imperfect reference geometries.
Even a small network with less than 500,000 parameters yields an average error of 7.2\% to 4.6\% of the median iris topography range, or about 2 to 3 voxels, which is acceptable for our use case of 3D-printing where the printing process effectively represents a low-pass filter.

Pictures of printed artificial eyes in Fig. \ref{fig:prints_disp}, with and without the iris topography, show that the fine-scale structures are barely visible while the low-frequency components create a noticeable change in the appearance of the iris.
Being able to create a realistic iris topography from the color data allows us to capture and process the data for a digital prosthesis using simpler and cheaper imaging systems that only capture 2-dimensional color data.

\subsection{Limitations}
The limited data set most certainly lacks irides with certain features, for example eyes with multiple colors due to (sectoral) heterochromia, which the model will likely struggle to process or reproduce. Whether some of these features should be reproduced at all is however a question with a highly subjective answer.

Due to their stochastic nature, CNN models are usually biased towards generating the most common features, meaning that rare features such as colored or dark spots are less likely to be reproduced.
We do observe that the model tends to produce small-scale patterns, which matches this expectation. Similarly, the generated displacement maps appear to be smoother than the true iris topography, but given the artifacts in the OCT data this is difficult to determine.

The very limited data set and the poor spatial correspondence of color and displacement pairs also limit the performance of displacement map synthesis. This can to some extent be overcome by perceptual or GAN loss terms, which however do not necessarily represent the underlying physical and anatomical concepts.

A possible limitation of the loss terms and metrics is their reliance on the VGG-16 and Inception v3 models. While a study \cite{zhang2018unreasonable} has shown that they can be a quite effective perceptual metric they were trained on the ImageNet-1K data set for object classification and might not be optimal for judging the similarity of colors, patterns, or structures within the iris.

\subsection{Future work}
The proposed methods have been integrated into a digital workflow for the design and manufacture of artificial eyes \cite{reinhard2024}, for further evaluation in a clinical environment.
Given the small data set and poor correspondence of the color with the displacement data, capturing more data is a logical step to improve our method.

The partial intrinsic alignment issues and artifacts of the iris geometry might also motivate to use the synthesized displacement map instead of the iris geometry provided by the OCT in the first place, as it might be easier to synthesize a convincing topography than to compute the correct alignment and to remove all artifacts.

Moreover it could be interesting to capture images at different brightness levels to replicate pupil dilation, which can have some impact on the iris structure \cite{berard2016lightweight}. Having a data set that contains color images and iris geometry of the same eye at different illuminations, and thus pupil dilation, could allow to learn the impact on the structure of the iris, which can have effects on the general appearance.


\backmatter


\bmhead{Acknowledgments}
We thank all patients and volunteers that participated in the data collection and in particular agreed to be shown in the publication.
We thank Stephen Bell and Lea Viard for their help to capture data for the OCT and Custom data set respectively.
We thank Alan Brunton for reviewing the manuscript.
We thank Christopher König for printing the prostheses.

\section*{Declarations}

\paragraph{Funding}
This project has received funding from the Fraunhofer-Zukunftsstiftung under the project UkraineEye and from the European Union’s Horizon 2020 Eurostars program under project E!113240 C2PAE.

\paragraph{Competing interests}
The authors declare no competing interests.

\paragraph{Ethics approval and consent to participate}
Informed consent was obtained from all participants of non-public data set. Ethics approval was not deemed necessary; no patients were diagnosed, treated, or supplied with a prosthesis as part of this work.

\paragraph{Consent for publication}
Consent for publication was obtained from all participants of non-public data sets.

\paragraph{Data availability}
The UPOL data set is available at \cite{UPOL}. The OCT and Custom data sets are not publicly available due to data protection reasons, example data is available upon reasonable request from the authors.


\paragraph{Code availability}
The source code for the proposed networks is available under https://gitlab.com/jreinhard3dt/iris-texture-inpainting-synthesis

\paragraph{Author contribution}

J.R. was responsible for conceptualization, implementation, analysis, and drafting the manuscript. A.K. revised it. All authors approved the version to be published.


\begin{appendices}





\section{Notation table}

\begin{table}[h]%
\caption{Notation table}
\begin{tabular}{cl}
$\TexColor$ & Color texture \\
$\TexDisp$ & Displacement texture \\
$\MaskValid$ & Mask indicating valid data \\
$\Mask{0}$ $\Mask{i}$ & Initial inpainting mask and mask at the i-th encoder \\
$\Mask{SR}$ & Fixed mask for super-resolution \\
$\X{0}$ $\X{i}$ & Initial masked input and output of the i-th encoder \\
$\Y{i}$ $\Y{0}$ & Input of the i-th decoder and output of the final decoder \\
$\Y{F}$ & Fused output \\
$\OutDisp{}$ & Output of the last decoder of the displacement synthesis networks \\
\end{tabular}
\label{}
\end{table}

\section{Mask generation}

For the mask generation we consider the iris to be a 2-dimensional unit circle at the origin $(0,0)$.
Given the mask parameter $P = (p_r, p_o, p_u, p_l, p_b) \in [0,1]^5$ we first convert $p_r$ to a pupil radius $r_p$ and $p_o$ to a pupil center $c_p$.

We represent the pupil radius $r_p$ as fraction of iris radius that should be in range $[0.1, 0.5]$, i.e. $r_p = 0.1 + 0.4 p_r$.
The pupil center $c_p$ is offset by a fraction of the iris radius in range $[-0.1, 0.3]$ (since all iris images are normalized to right eyes), i.e. $c_p = (0.4 p_o - 0.1, 0)$.

We want $p_u$ and $p_l$ to represent a coverage ratio, e.g. a mask with $p_u = 0.5$ should cover approximately 50\% of the upper half iris' area.
For this we determine intersection points of a horizontal line with the unit circle, with $y_i = (1 - p_u)^2$, $x_1 = \sqrt{1 - y_i^2}$, and $x_2 = -x_1$.
Next we determine the parabola $a x^2 + b = y$ going through the intersection points and $(-2,0)$ and $(2,0)$, then sample the parabola at equidistant positions between the intersections.
For each point we compute the distance to the pupil boundary and corresponding angle from the pupil center, as well as the distance between the intersection points of a line, that originates from the pupil center through the point, with the pupil and iris circle. The angle then determines the x position in the unwrapped texture space while the ratios of the distances determines the y position.
Drawing a polygon with the points in the unwrapped texture space yields the occlusion mask, this procedure is done both for $p_u$ and $p_l$.

Additionally we place two circular dots, with a radius randomly chosen between 0 and 15 pixel, on the left and right half of the texture, to mimic specular highlights.

\end{appendices}


\bibliography{document}

\end{document}